\documentclass[11pt]{article}
\pdfoutput=1
\usepackage{jheppubme}
\renewcommand{\afterTocRuleSpace}{\clearpage}
\let\origtableofcontents\tableofcontents
\renewcommand{\tableofcontents}{\begingroup\renewcommand{\baselinestretch}{1.15}\selectfont\origtableofcontents\endgroup}
\usepackage[table]{xcolor}
\usepackage{graphicx, psfrag, dsfont}
\usepackage[above]{placeins}
\usepackage{tikz-cd}
\usepackage{tikz}
\usetikzlibrary{matrix,positioning}
\usetikzlibrary{arrows.meta,positioning,calc,decorations.markings,shapes.multipart}
\usetikzlibrary{decorations.pathmorphing}   
\tikzset{
 tlfermion/.style={thick,postaction={decorate},decoration={markings,mark=at position .55 with {\arrow{Stealth[length=5pt,width=4pt]}}}},
 tlscalar/.style={thick,dash pattern=on 3.2pt off 2.2pt,postaction={decorate},decoration={markings,mark=at position .55 with {\arrow[solid]{Stealth[length=5pt,width=4pt]}}}},
 tlfline/.style={thick},
 tlphoton/.style={thick,decorate,decoration={snake,amplitude=1.3pt,segment length=5.2pt,pre length=1pt,post length=1pt}},
 tlvtx/.style={circle,fill=black,inner sep=1.25pt},
 tlsg/.style={circle,fill=black,inner sep=1.9pt},
 tllab/.style={font=\footnotesize},
}
\newcommand{\tlmins}[1]{\node[fill=white,inner sep=0pt] at (#1) {\large$\otimes$};}

\usepackage[colorlinks=true,linkcolor=blue]{hyperref}

\providecommand{\bigO}{O}
 \newlength{\centralchargerowwidth}

\definecolor{softblue}{RGB}{226,238,252}
\definecolor{softgreen}{RGB}{226,246,232}
\definecolor{softorange}{RGB}{255,239,219}
\definecolor{softpurple}{RGB}{241,232,255}
\definecolor{softgray}{RGB}{245,245,245}
\definecolor{darkblue}{RGB}{47,86,151}
\definecolor{darkgreen}{RGB}{55,118,71}
\definecolor{darkorange}{RGB}{190,110,25}
\definecolor{darkpurple}{RGB}{105,70,150}

\usepackage{afterpage}

\usepackage{float}
\usepackage{caption, comment}
\usepackage[mathscr]{euscript}
\usepackage{dynkin-diagrams}
\usepackage{appendix}
\usepackage{coolstr}
\usepackage{bbold}
\usepackage{hyperref}
\usepackage{slashed}
\usepackage{adjustbox}
\usepackage[normalem]{ulem}
\hypersetup{
 pdftitle={3d CFT Bootstrap with Parity Violation},
 pdfauthor={Naveen Balaji Umasankar, Matthew S. Mitchell, David Poland}
}
\usepackage{color}
\usepackage{booktabs,caption}
\usepackage{lscape}
\definecolor{Mygrey}{gray}{0.8}
\definecolor{Mywhite}{gray}{1.0}
\renewcommand{\baselinestretch}{1.5}
\newcommand{\be}{\begin{equation}}
\newcommand{\ee}{\end{equation}}
\newcommand{\bea}{\begin{eqnarray}}
\newcommand{\eea}{\end{eqnarray}}
\usepackage{amsmath,amssymb,epsfig}
\usepackage{multirow,longtable,enumerate,bm}
\usepackage[flushleft]{threeparttable}

\usepackage{tcolorbox}
\tcbuselibrary{skins}

\newcommand\bi{\begin{itemize}}
\newcommand\ei{\end{itemize}}

\newcommand\tr{{\rm tr}}

\newcommand{\cO}{{\cal O}}

\newcommand\bfI{\mathbf{I}}

\newcommand\ZZ{\hbox{Z\kern-.4emZ}}
\newcommand\sZZ{\hbox{\sevenfont Z\kern-.4emZ}}

\newcommand{\Comment}[1]{{}}

\newcommand{\Spin}{\mathrm{Spin}}

\definecolor{Mygrey}{gray}{0.8}
\definecolor{Mywhite}{gray}{1.0}

\colorlet{dred}{red!70!black!100!}

\def\IB{\relax{\rm I\kern-.18em B}}

\def\ID{\relax{\rm I\kern-.18em D}}
\def\IE{\relax{\rm I\kern-.18em E}}
\def\IF{\relax{\rm I\kern-.18em F}}
\def\II{\relax{\rm I\kern-.18em I}}

\def\Id{\relax{1\kern-.32em 1}}
\def\IG{\relax\hbox{$\inbar\kern-.3em{\rm G}$}}
\def\IR{\relax{\rm I\kern-.18em R}}

\definecolor{claudecolor}{RGB}{196,82,0}

\usetikzlibrary{calc}

\newcommand{\schannel}{%
  \tikz[baseline=-0.6ex, x=1ex, y=1ex,
        line width=0.12ex, line cap=round, line join=round]{
    \coordinate (L) at (-0.42,0);
    \coordinate (R) at ( 0.42,0);
    \draw (-1.25, 0.85) -- (L);
    \draw (-1.25,-0.85) -- (L);
    \draw (L) -- (-0.10,0);
    \draw ( 0.10,0) -- (R);
    \draw (R) -- ( 1.25, 0.85);
    \draw (R) -- ( 1.25,-0.85);
    \fill (L) circle (0.10);
    \fill (R) circle (0.10);
    \draw[fill=white] (0,0) circle (0.14);
  }%
}

\newcommand{\tchannel}{%
  \tikz[baseline=-0.6ex, x=1ex, y=1ex,
        line width=0.12ex, line cap=round, line join=round]{
    \coordinate (T) at (0, 0.42);
    \coordinate (B) at (0,-0.42);
    \draw (-0.85, 1.25) -- (T);
    \draw ( 0.85, 1.25) -- (T);
    \draw (0,0.10) -- (T);
    \draw (0,-0.10) -- (B);
    \draw (B) -- (-0.85,-1.25);
    \draw (B) -- ( 0.85,-1.25);
    \fill (T) circle (0.10);
    \fill (B) circle (0.10);
    \draw[fill=white] (0,0) circle (0.14);
  }%
}

\title{3d CFT Bootstrap with Parity Violation} 

\author[\schannel]{Naveen Balaji Umasankar,}
\author[\tchannel]{Matthew S. Mitchell,}
\author[\schannel]{David Poland} 
\affiliation[\schannel]{Department of Physics, Yale University, 217 Prospect St, New Haven, CT 06511}
\affiliation[\tchannel]{Department of Physics, University of Pisa and INFN, Largo Pontecorvo 3, I-56127 Pisa,
Italy}

\emailAdd{naveen.umasankar@yale.edu}
\emailAdd{matthew.mitchell@df.unipi.it}
\emailAdd{david.poland@yale.edu}

\abstract{We study the conformal bootstrap of four conserved currents in three-dimensional CFTs without parity symmetry. After classifying the three-point structures, we derive the independent correlator data and crossing equations allowed by conservation. The resulting numerical bounds constrain the stress-tensor central charge and operator gaps throughout the conformal-collider disk. To compare with Chern--Simons--matter theories, we compute the large-level collider coordinates and stress-tensor central charge for a single Dirac fermion coupled to an Abelian gauge field, and determine its singlet dimension through four loops. Matching these expansions to the dual Wilson--Fisher endpoint gives Pad\'e estimates for finite-level theories, including the $\mathrm{U}(1)_2$ CFT. We compare these estimates to our bootstrap bounds and find that some are close to saturation after mild physical input.}

\begin{document}

\maketitle

\section{Introduction}
The conformal bootstrap constrains conformal field theories (CFTs) through crossing symmetry and unitarity of their correlation functions~\cite{Rattazzi:2008pe,Simmons-Duffin:2016gjk,Poland:2018epd}. Conserved currents provide a natural set of external operators in any unitary CFT with a continuous global symmetry. Their four-point functions probe the spectrum in the current operator product expansion (OPE) and the tensor structures of its three-point couplings. In three dimensions, these include parity-odd couplings that cannot be accessed through four-point functions of scalars alone. We study the four-current bootstrap without assuming parity symmetry.

The bootstrap of a single Abelian current in parity-preserving three-dimensional CFTs was developed in~\cite{Dymarsky:2017xzb}, which obtained bounds on the stress-tensor central charge $C_T$, scalar dimensions, and the $\langle JJT\rangle$ coupling. Mixed correlators of a current and a charged scalar subsequently constrained the $\mathrm O(2)$ Wilson--Fisher CFT's $\langle JJT\rangle$ and $\langle JJS\rangle$ coefficients, where $S$ is the leading singlet scalar~\cite{Reehorst:2019pzi}. Non-Abelian current correlators give additional flavor channels and have been used to isolate large-flavor QED$_3$ under spectral assumptions~\cite{He:2023ewx}. Bounds from the current bootstrap have also been applied to boundary QED~\cite{Bartlett-Tisdall:2023ghh}.

The stress-tensor bootstrap gives bounds on local parity-preserving CFTs without requiring a global symmetry~\cite{Dymarsky:2017yzx,Erramilli:2026ykj}. Mixed scalar--stress-tensor correlators have also determined new OPE data in the three-dimensional Ising CFT~\cite{Chang:2024whx}. More recently, the mixed current--stress-tensor bootstrap has constrained the $\langle JJT\rangle$ and $\langle TTT\rangle$ couplings in the $\mathrm O(2)$ model~\cite{Dommes:2026bzg}. These numerical studies impose parity symmetry.

Parity violation allows additional tensor structures in current correlators. These structures occur, for example, in Chern--Simons--matter theories, where their coefficients depend on the Chern--Simons coupling~\cite{Giombi:2011rz,Maldacena:2012sf,Aharony:2012nh}. The three-point function of two currents and the stress-tensor has two parity-even structures and one parity-odd structure. A stress-tensor Ward identity fixes one even combination in terms of the current two-point coefficient $C_J$. The two remaining coefficients, divided by $C_J$, can be measured by the angular distribution of energy in a state created by the current~\cite{Hofman:2008ar,Chowdhury:2017vel}. We denote them by $(p_+,p_-)$, with energy positivity requiring
\begin{equation}\label{eq:intro_disc}
 p_+^2+p_-^2\leq1.
\end{equation}
The free complex scalar and free Dirac fermion lie at $(1,0)$ and $(-1,0)$, respectively. Parity-preserving theories lie on $p_-=0$, and planar Chern--Simons vector models lie on the boundary circle. The planar four-current correlator in Chern--Simons fermion theories has been computed for collinear external momenta~\cite{Kalloor:2019}. The disk bound has also been derived from the lightcone limit of parity-violating mixed scalar--current crossing equations~\cite{Chowdhury:2018uyv}. Here we formulate the full four-current crossing system and use it to constrain spectra throughout the disk. An exchanged operator can then couple through both even and odd tensor structures.

Current conservation relates the coefficient functions of the four-point tensor structures, so constructing the bootstrap equations requires identifying the independent data. At generic four-point configurations, kinematic permutation symmetry leaves $17$ parity-even and $10$ parity-odd tensor structures. Conservation reduces their two-variable functional freedom to five even and two odd functions, as follows from the effective-representation count of~\cite{Kravchuk:2016qvl}. Integrating the conservation equations requires additional data. In the Taylor parametrization used here, these consist of two functions of one variable in each parity sector and one integration constant in the odd sector. The independent crossing conditions consist of five even and two odd bulk equations, together with two line equations in each sector. There is no additional point equation. We derive these statements by expanding the conservation equations at the collinear locus and keeping the frame-restoring transformations in the permutation action. We also obtain the conserved and crossing counts for four stress tensors and for four $\mathrm{SO}(3)$ adjoint currents.

The three-point analysis fixes the normalization of the $\langle JJ\mathcal O\rangle$ structures and relates the stress-tensor coefficients to the collider coordinates. For flavor currents, $\mathcal N=1$ supersymmetry fixes $(p_+,p_-)=(0,0)$ by uniqueness of the superspace correlator and comparison with a free multiplet~\cite{Buchbinder:2021gwu}. The $\mathcal N=2$ superconformal $R$ current has the same collider coordinates~\cite{Buchbinder:2015qsa}. These supersymmetric constraints hold at separated points even in parity-violating theories.

Our numerical analysis gives lower bounds on $C_T$ and bounds on scalar and spin-two gaps as functions of $(p_+,p_-)$. To compare these bounds with candidate theories, we study Chern--Simons--matter data in large-rank, large-flavor, and large-level expansions. We also consider interpolations between the large-level Abelian fermion theory and its dual Wilson--Fisher endpoint. The resulting finite-level estimates can be compared directly with the bounds. At every physical level from $|k^\psi|=3/2$ to $19/2$, the estimated dimension of the lowest singlet scalar lies slightly ($0.05$ to $0.07$) below our upper bound for $C_T\leq C_T^{\rm free}$ (Section~\ref{sec:pade_bounds}).

Section~\ref{sec:spinning_correlators} describes the two- and three-point data. Section~\ref{sec:four_point_function} constructs the four-point structures and derives the correlator and crossing counts. Section~\ref{sec:CSM} discusses Chern--Simons--matter theories, Section~\ref{sec:numerics} presents the  numerical results, and Section~\ref{sec:discussion} concludes. Appendix~\ref{appendix_Toolkit} gives our embedding-space conventions and Appendix~\ref{appendix_susy_JJT} the supersymmetric current correlators. Appendices~\ref{appendix_orbits} and~\ref{appendix_pointfdofs} contain the polarization counts and the conservation and crossing calculations. Appendix~\ref{app:twoloop} derives the singlet dimensions at large level, and Appendix~\ref{app:fixedflavor} the collider coordinates and stress-tensor data.

\section{Two- and three-point functions}\label{sec:spinning_correlators}
We work at separated points in three dimensions, with $\Delta_J=2$ and $\Delta_T=3$. A spin-$\ell$ symmetric traceless primary is encoded as
\begin{equation}\label{eq:polarization_encoding}
\mathcal O(x,z)=\mathcal O_{\mu_1\cdots\mu_\ell}(x)
 z^{\mu_1}\cdots z^{\mu_\ell},\qquad z^2=0.
\end{equation}
Our embedding-space invariants $V_{i,jk}$, $H_{ij}$, and $\varepsilon_{ij}$ follow~\cite{Costa:2011mg,Giombi:2011rz} and are defined in Appendix~\ref{appendix_Toolkit} and \eqref{eq:eps_ij_def}. Their parity labels refer to the tensor structures and apply whether or not parity is a symmetry of the CFT.

\subsection{Normalizations and collider coordinates}\label{sec:normalizations}
For a single current, our two-point conventions are
\begin{equation}\label{eq:JJ_TT}
\begin{aligned}
 \langle J_\mu(x)J_\nu(0)\rangle&=C_J\frac{I_{\mu\nu}(x)}{|x|^4},\\
 \langle T_{\mu\nu}(x)T_{\rho\sigma}(0)\rangle
 &=C_T\frac{I_{\mu\nu,\rho\sigma}(x)}{|x|^6},
\end{aligned}
\end{equation}
where
\begin{equation}\label{I_munu,rhosigma_structure}
\begin{aligned}
I_{\mu\nu}(x)&=\delta_{\mu\nu}-2\frac{x_\mu x_\nu}{x^2},\\
 I_{\mu\nu,\rho\sigma}(x)
 &=\frac12\big(I_{\mu\rho}I_{\nu\sigma}+I_{\mu\sigma}I_{\nu\rho}\big)
 -\frac13\delta_{\mu\nu}\delta_{\rho\sigma}.
\end{aligned}
\end{equation}
For a simple non-Abelian symmetry factor, we choose an orthonormal flavor basis, so the current two-point function has an additional $\delta^{ab}$. In conventions that include a factor $S_3^{-2}=(4\pi)^{-2}$ in the two-point functions, the corresponding central charges are $\widetilde C_J=16\pi^2 C_J$ and $\widetilde C_T=16\pi^2 C_T$.

\begin{figure}[tp]
 \centering
 \begin{tikzpicture}[scale=2.8, font=\small, >={Stealth[length=4pt]}]
  \fill[black!4] (0,0) circle (1);
  \draw (0,0) circle (1);
  \draw[->,gray] (-1.4,0) -- (1.4,0) node[right,black] {$p_+$};
  \draw[->,gray] (0,-1.18) -- (0,1.25) node[above,black] {$p_-$};
  \fill (-1,0) circle (0.018) node[below left=3pt] {free fermion};
  \fill (1,0) circle (0.018) node[below right=3pt] {free scalar};
  \fill (0,0) circle (0.018) node[below right=3pt] {SUSY};
  \node[anchor=south west] at (0.65,0.80) {$p_+^2+p_-^2=1$};
\end{tikzpicture}
 \caption{The conformal-collider disk. Energy positivity requires $p_+^2+p_-^2\leq1$. A free complex scalar and a free Dirac fermion sit at two points $(p_{+}, p_{-}) = (1,0)$ and $(-1,0)$ while the supersymmetric flavor currents and the $\mathcal N=2$ $R$ current lie at the center $(0,0)$ (see Section~\ref{sec:susy_JJT}).}
 \label{fig:ccbCircle}
\end{figure}
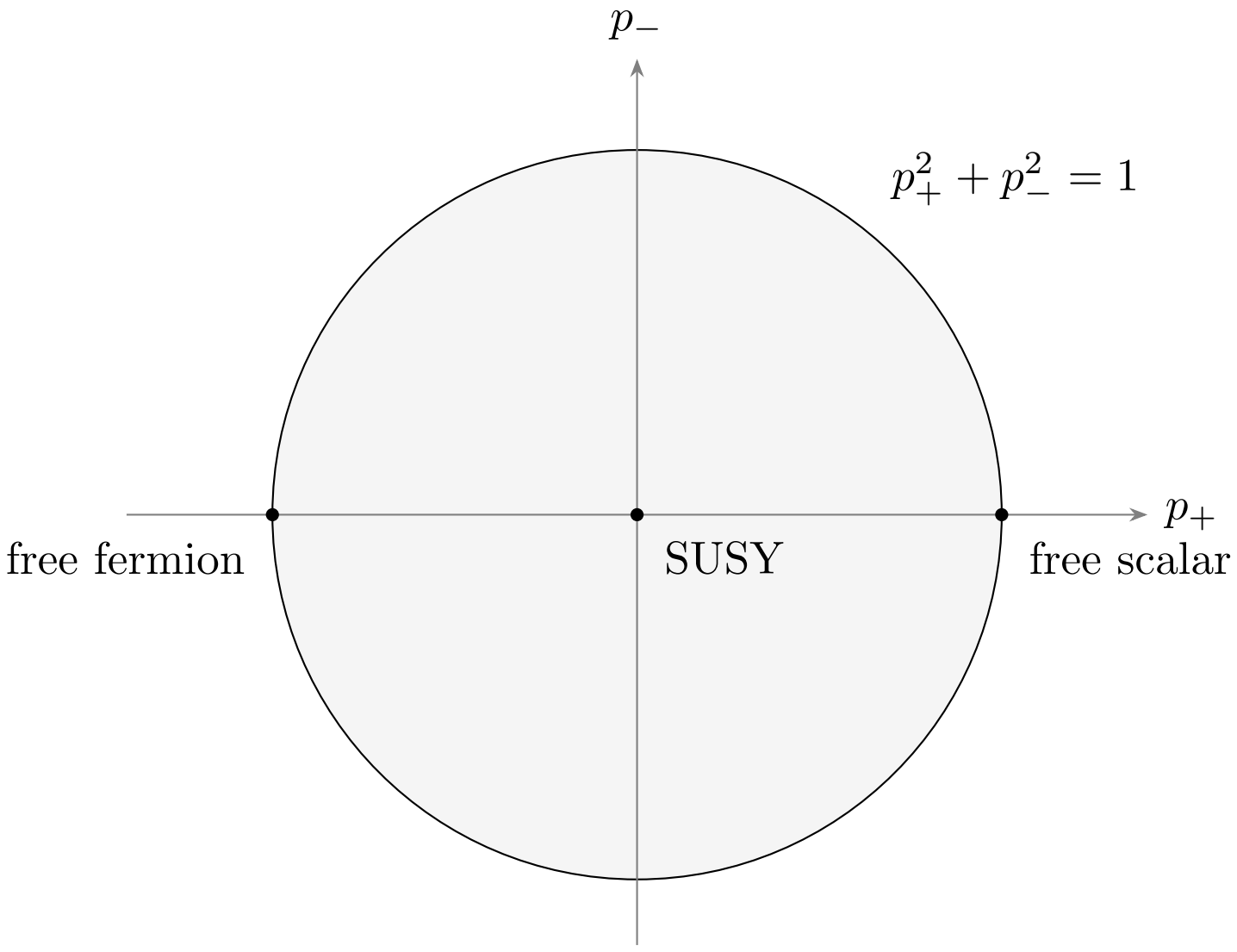

We write the conserved three-point function in the free-field basis~\cite{Osborn:1993cr,Giombi:2011rz},
\begin{equation}\label{eq:free-field_basis}
\langle JJT\rangle=n_s^J G_{\rm s}+n_f^J G_{\rm f}+p_J G_{\rm odd}.
\end{equation}
Here $G_{\rm s}$ and $G_{\rm f}$ are the free-complex-scalar and free-Dirac-fermion correlators divided by their current two-point coefficient $C_J^{\rm free}=1/(8\pi^2)$. This coefficient, like the stress-tensor coefficient $C_T^{\rm free}=3/(16\pi^2)$, is the same for one free complex scalar and one free two-component Dirac fermion, so we use a single label for both. Thus each basis tensor has unit Ward normalization. The stress-tensor Ward identity gives
\begin{equation}\label{C_J}
n_s^J+n_f^J=C_J.
\end{equation}
We fix the odd tensor by its energy-flux matrix element and define the collider coordinates
\begin{align}
 p_+&=\frac{n_s^J-n_f^J}{C_J},\label{eq:p_plus_def}\\
 p_-&=\frac{\pi^2p_J}{8C_J}.\label{p_-}
\end{align}
For a detector along the spatial unit vector $n$, take current polarizations $e_2=n$ and $e_1$ obtained by rotating $n$ by $\pi/2$ from the second spatial axis toward the first, as in~\cite{Chowdhury:2017vel}. In this basis, and with their normalization, the dimensionless energy matrix is
\begin{equation}\label{eq:energy_matrix}
M_J=\frac{4\pi}{E}\widehat E(J)=
 \begin{pmatrix}1-p_+&p_-\\p_-&1+p_+\end{pmatrix}.
\end{equation}
Here $p_+$ measures the difference between the two diagonal polarization channels, while $p_-$ mixes them. The entry $\widehat E(J)_{ij}$ is the energy flux into the detector in the states created by $e_i\cdot J$ and $e_j\cdot J$ at rest with total energy $E$. Summed over the two polarizations the flux is isotropic, so energy conservation fixes the trace of the matrix. We normalize every energy matrix in this paper, including $M_T$ below and the cut expressions of Appendix~\ref{app:fixedflavor}, so that this trace is two. The off-diagonal entry fixes the scale and orientation sign of $G_{\rm odd}$. With this orientation, Chern--Simons--fermion theories with positive level $k^\psi$ (Section~\ref{sec:conventions}) have $p_->0$ at weak coupling, as does the stress-tensor coordinate $p_-^T$ defined below.\footnote{In the bases of~\cite{Chowdhury:2017vel}, $p_-=\alpha_J/2$ and $p_-^T=-\alpha_T/4$, so our weak-coupling signs require $\alpha_J$ and $\alpha_T$ of opposite sign. Their published values have the same sign, so we suspect a sign error in their analysis.} The planar values \eqref{eq:(p+,p-)} use their $\alpha_J$ with their level set to $\widehat k$ of \eqref{eq:|hatted_k|}. The averaged null energy condition requires this matrix to be positive semidefinite~\cite{Hartman:2016lgu}. Its eigenvalues are $1\pm\sqrt{p_+^2+p_-^2}$, giving \eqref{eq:intro_disc} (Figure~\ref{fig:ccbCircle}). The free scalar has $p_+=1$, the free fermion has $p_+=-1$, and both have $p_-=0$. The parity-even parameter used in~\cite{Dymarsky:2017xzb} is
\begin{equation}\label{eq:gamma_def}
\gamma=-\frac{p_+}{12}.
\end{equation}
Table~\ref{tab:3ptNorm} collects the conversions used below.

The stress-tensor three-point function likewise has two parity-even structures and one parity-odd structure. After fixing its Ward normalization by $C_T$, we define $p_+^T=t_4/4$ and $p_-^T=-\alpha_T/4$~\cite{Chowdhury:2017vel,Cordova:2017zej}. For the same detector and $e_1$, order the unit polarizations as $\epsilon_0=(nn^\top-e_1e_1^\top)/\sqrt2$ and $\epsilon_1=(ne_1^\top+e_1n^\top)/\sqrt2$. For $n$ along the first spatial axis, $\epsilon_0=\operatorname{diag}(1,-1)/\sqrt2$ and $\epsilon_1$ has off-diagonal entries $-1/\sqrt2$. With the same normalization, the energy matrix is
\begin{equation}\label{eq:T_collider}
M_T=\begin{pmatrix}1+p_+^T&p_-^T\\p_-^T&1-p_+^T\end{pmatrix}\succeq0,
 \qquad (p_+^T)^2+(p_-^T)^2\leq1.
\end{equation}
The free scalar and free fermion again lie at $(1,0)$ and $(-1,0)$, respectively. The orientation of $\epsilon_1$ relative to $\epsilon_0$ fixes the sign of $p_-^T$. The bases of~\cite{Chowdhury:2017vel,Cordova:2017zej} have the opposite relative sign, which is the origin of the minus sign in $p_-^T=-\alpha_T/4$.

\begin{table}[tp]
\centering
\renewcommand{\arraystretch}{1.25}
\begin{tabular}{lc}
\toprule
Parameter & In terms of $(C_J,p_+,p_-)$\\
\midrule
$n_s^J$ in \eqref{eq:free-field_basis} & $C_J(1+p_+)/2$\\
$n_f^J$ in \eqref{eq:free-field_basis} & $C_J(1-p_+)/2$\\
$p_J$ in \eqref{eq:free-field_basis} & $8C_Jp_-/\pi^2$\\
$a_2$ in~\cite{Chowdhury:2017vel} & $2p_+$\\
$\alpha_J$ in~\cite{Chowdhury:2017vel} & $2p_-$\\
$\gamma$ in~\cite{Dymarsky:2017xzb} & $-p_+/12$\\
\bottomrule
\end{tabular}
\caption{Three-point conventions. The free-field tensors in \eqref{eq:free-field_basis} have unit Ward normalization, so $n_s^J+n_f^J=C_J$. The embedding coefficients are given in \eqref{eq:embedding_collider_conversion}.}
\label{tab:3ptNorm}
\end{table}

The bootstrap uses unit-normalized operators,
\begin{equation}\label{hatted}
\widehat J=\frac{J}{\sqrt{C_J}},\qquad
 \widehat T=\frac{T}{\sqrt{C_T}}.
\end{equation}
Their three-point function is therefore
\begin{equation}\label{JJT_hatted}
\langle\widehat J\widehat J\widehat T\rangle
 =\frac{1}{\sqrt{C_T}}\left[
 \frac{1+p_+}{2}G_{\rm s}+\frac{1-p_+}{2}G_{\rm f}
 +\frac{8p_-}{\pi^2}G_{\rm odd}\right].
\end{equation}
This also fixes the stress-tensor contribution to $\widehat J\times\widehat J$. For unhatted operators, its OPE coefficient is proportional to $C_J/C_T$, since the contraction with $\langle TT\rangle$ must reproduce $\langle JJT\rangle\propto C_J$.

\subsection{\texorpdfstring{$\langle JJ\mathcal O\rangle$}{JJO}}\label{sec:JJO}
Let $\mathcal O$ have dimension $\Delta$ and integer spin $\ell$. With $V_1=V_{1,23}$, $V_2=V_{2,31}$, and $V_3=V_{3,12}$, the correlator has the form
\begin{equation}\label{eq:G_JJO_general}
\langle J(P_1,Z_1)J(P_2,Z_2)\mathcal O(P_3,Z_3)\rangle
 =\frac{Q_++Q_-}{P_{12}^{3-(\Delta+\ell)/2}
 P_{13}^{(\Delta+\ell)/2}P_{23}^{(\Delta+\ell)/2}}.
\end{equation}
For $\ell\geq2$, a parity-even basis before exchange symmetry is
\begin{equation}\label{eq:JJO_even_structures}
\begin{aligned}
 S_1&=V_1V_2V_3^\ell,& S_2&=H_{12}V_3^\ell,\\
 S_3&=H_{13}V_2V_3^{\ell-1},& S_4&=H_{23}V_1V_3^{\ell-1},\\
 S_5&=H_{13}H_{23}V_3^{\ell-2}.
\end{aligned}
\end{equation}
Exchanging the currents sends $(V_1,V_2,V_3)$ to $(-V_2,-V_1,-V_3)$ and interchanges $H_{13}$ with $H_{23}$. Hence Bose symmetry requires
\begin{equation}\label{eq:JJO_even_numerator}
Q_+=\begin{cases}
 c_1 S_1+c_2 S_2+c_3(S_3+S_4)+c_4 S_5,&\ell\text{ even},\\
 c_3(S_3-S_4),&\ell\text{ odd}.
 \end{cases}
\end{equation}
At $\ell=0$, only $S_1$ and $S_2$ occur, and at $\ell=1$, the $S_5$ structure is absent.

In the parity-odd sector we use
\begin{equation}\label{eq:eps_ij_def}
\varepsilon_{ij}=\frac{P_{ij}}{\sqrt{P_{12}P_{13}P_{23}}}
 \varepsilon(P_1,P_2,P_3,Z_i,Z_j),\qquad i<j.
\end{equation}
For $\ell\geq2$, the Schouten identity \eqref{eq:schouten_JJO_reduction} eliminates $\varepsilon_{12}V_3^\ell$, leaving
\begin{equation}\label{eq:JJO_odd_structures}
\begin{aligned}
\widehat S_1&=\varepsilon_{13}V_2V_3^{\ell-1},&
 \widehat S_2&=\varepsilon_{23}V_1V_3^{\ell-1},\\
 \widehat S_3&=\varepsilon_{13}H_{23}V_3^{\ell-2},&
 \widehat S_4&=\varepsilon_{23}H_{13}V_3^{\ell-2}.
\end{aligned}
\end{equation}
Under exchange, $\varepsilon_{12}$ is invariant and $\varepsilon_{13}\mapsto-\varepsilon_{23}$. The Bose-symmetric numerator is therefore
\begin{equation}\label{eq:JJO_odd_numerator}
Q_-=\begin{cases}
 \widetilde c_1(\widehat S_1-\widehat S_2)
 +\widetilde c_2(\widehat S_3-\widehat S_4),&\ell\text{ even},\\
 \widetilde c_1(\widehat S_1+\widehat S_2)
 +\widetilde c_2(\widehat S_3+\widehat S_4),&\ell\text{ odd}.
 \end{cases}
\end{equation}
The low-spin candidates are $\varepsilon_{12}$ for $\ell=0$ and $\varepsilon_{13}V_2+\varepsilon_{23}V_1$ for $\ell=1$.

Current conservation supplies the remaining constraints. For even $\ell\geq2$, applying the divergence at either current to \eqref{eq:JJO_even_numerator} gives
\begin{equation}\label{eq:JJO_even_conservation}
\begin{aligned}
2(\Delta-2)c_1+(\Delta+\ell)c_2
 +(\Delta-\ell-4)c_3&=0,\\
 -2\ell c_2+2(\Delta-1)c_3
 +(\Delta-\ell-2)c_4&=0.
\end{aligned}
\end{equation}
For odd $\ell$, the even candidate obeys both $(\Delta-\ell-4)c_3=0$ and $(\Delta-3)c_3=0$, so it vanishes. In the parity-odd sector, the single condition is
\begin{equation}\label{eq:JJO_odd_conservation}
\begin{aligned}
2(\Delta-3)\widetilde c_1+(\Delta-\ell-3)\widetilde c_2&=0,
 &&\ell\geq2\text{ even},\\
 2(\Delta-1)\widetilde c_1+(\Delta-\ell-3)\widetilde c_2&=0,
 &&\ell\geq3\text{ odd}.
\end{aligned}
\end{equation}
These equations can be obtained directly by placing the first current at infinity, the second at $x$, and $\mathcal O$ at the origin. The physical divergence acts on the distance prefactor as well as the numerator. At $\ell=0$, the even equation is $2(\Delta-2)c_1+\Delta c_2=0$, and the odd structure is conserved without a further constraint. At $\ell=1$, conservation of the odd candidate requires $(\Delta-1)\widetilde c_1=0$, which excludes it for a unitary spin-one primary.

Table~\ref{tab:JJO_counts} lists the resulting multiplicities~\cite{Dymarsky:2017xzb}.
\begin{table}[tp]
\centering
\begin{tabular}{lcc}
\toprule
Exchanged spin & Parity-even structures & Parity-odd structures\\
\midrule
$0$ & 1 & 1\\
$1$ & 0 & 0\\
even $\ell\geq2$ & 2 & 1\\
odd $\ell\geq3$ & 0 & 1\\
\bottomrule
\end{tabular}
\caption{Conserved $\langle JJ\mathcal O\rangle$ structures for identical currents and a nonidentity unitary primary $\mathcal O$. The identity has only the current two-point structure. Null-state constraints at the exchanged insertion must also be imposed when $\mathcal O$ saturates a unitarity bound.}
\label{tab:JJO_counts}
\end{table}

In a parity-violating theory, a single exchanged operator can couple through both even and odd structures. Scalar exchange therefore has two couplings, while generic even-spin exchange has three. The conformal blocks carry a three-point structure label at each end. Products of two even couplings or two odd couplings contribute to the parity-even four-point function, while mixed products contribute to its parity-odd part. Both sectors thus constrain the same operator spectrum and OPE coefficients.

\subsection{\texorpdfstring{$\langle JJT\rangle$}{JJT}}\label{sec:JJT}
For stress-tensor exchange, $\Delta=3$ and $\ell=2$, so the even numerator becomes
\begin{equation}\label{eq:SJJTplus_general}
Q_+=c_1V_1V_2V_3^2+c_2H_{12}V_3^2
 +c_3(H_{13}V_2+H_{23}V_1)V_3+c_4H_{13}H_{23}.
\end{equation}
With the coefficients of \eqref{eq:JJO_even_numerator}, the conservation conditions \eqref{eq:JJO_even_conservation} become
\begin{equation}\label{eq:a_b_JJT}
2c_1+5c_2-3c_3=0,\qquad
 4c_3-4c_2-c_4=0.
\end{equation}
A basis of solutions is
\begin{equation}\label{eq:S12plus}
\begin{aligned}
S_1^{(+)}&=-3V_1V_2V_3^2-2(H_{13}V_2+H_{23}V_1)V_3-8H_{13}H_{23},\\
 S_2^{(+)}&=5V_1V_2V_3^2-2H_{12}V_3^2+8H_{13}H_{23}.
\end{aligned}
\end{equation}
In the parity-odd sector, \eqref{eq:JJO_odd_conservation} sets $\widetilde c_2=0$, leaving
\begin{equation}\label{eq:SJJTminus_def}
S_1^{(-)}=(\varepsilon_{13}V_2-\varepsilon_{23}V_1)V_3.
\end{equation}
All three structures also obey conservation at the stress-tensor insertion. Thus
\begin{equation}\label{eq:JJT_final}
\langle JJT\rangle=
 \frac{\lambda_1^{(+)}S_1^{(+)}+\lambda_2^{(+)}S_2^{(+)}
 +\lambda_1^{(-)}S_1^{(-)}}{P_{12}^{1/2}P_{13}^{5/2}P_{23}^{5/2}}.
\end{equation}
The conversion to the collider coordinates is
\begin{equation}\label{eq:embedding_collider_conversion}
\begin{aligned}
 \lambda_1^{(+)}&=\frac{3C_J}{16\pi}(p_+-3),&
 \lambda_2^{(+)}&=\frac{3C_J}{32\pi}(3p_+-5),\\
 \lambda_1^{(-)}&=-\frac{iC_J}{\pi^2}p_-.
\end{aligned}
\end{equation}
With $\varepsilon_{+-123}=1$ and $(x^1,x^2,x^3)=(it,x,y)$, the Euclidean epsilon contraction continues to $i$ times the real Lorentzian contraction with $\varepsilon_{+-txy}=1$. Thus the real Lorentzian coefficient $\lambda_{1,L}^{(-)}=p_J/8=C_Jp_-/\pi^2$ acquires a factor $-i$ in the Euclidean basis.

The even conversion follows from the free-field tensors with unit Ward normalization, whose numerators are
\begin{equation}\label{eq:free_embedding_numerators}
\begin{aligned}
 Q_{G_{\rm s}}&=\frac{3}{16\pi}(-2S_1^{(+)}-S_2^{(+)}),\\
 Q_{G_{\rm f}}&=\frac{3}{16\pi}(-4S_1^{(+)}-4S_2^{(+)}).
\end{aligned}
\end{equation}
They follow from the physical tensors in \eqref{eq:free_tensor_calibration_app}. The odd normalization is checked in Appendix~\ref{appendix_Toolkit}.

The stress-tensor Ward identity fixes one even coefficient. With the surface normal pointing out of a small ball about $x_i$, the charge convention is
\begin{equation}\label{eq:T_Ward_sphere}
\lim_{\epsilon\to0}\oint_{S_\epsilon(x_i)}dS_\mu\,v_\nu(x)
 \langle\mathcal O_1\cdots\mathcal O_n T^{\mu\nu}(x)\rangle
 =-\langle\mathcal O_1\cdots(\delta_v\mathcal O_i)\cdots\mathcal O_n\rangle.
\end{equation}
For a dilation centered at $x_i$, $\delta_v\mathcal O_i=\Delta_i\mathcal O_i$. To evaluate this flux, write the physical-space correlator as a conformal prefactor times a tensor $t_{ab,cd}(n)$ of the unit vector $n\propto x_{13}/x_{13}^2-x_{23}/x_{23}^2$, as in \eqref{eq:JJT_covariant_form_app}, and expand $t=aA+bB+cC+dD$ in the dimensionless tensors of \eqref{eq:ABCD_susy_app}. The embedding coefficients in \eqref{eq:SJJTplus_general} give
\begin{equation}\label{eq:a_b_general}
\begin{gathered}
 (a,b,c,d)=\left(-\frac{c_2}2,c_1+c_2,\frac{c_4}4,\frac{c_3}2\right),\\
 a=\frac c2-d,\qquad b=\frac32c.
\end{gathered}
\end{equation}
The second line is the conservation condition \eqref{eq:a_b_JJT} in these variables. For one current at infinity, the angular flux is
\begin{equation}\label{eq:TJJ_Ward_translation}
\int d\Omega\,n_cn_d I_{jb}(n)t_{ib,cd}(n)
 =-\frac{8\pi}{3}(c+d)\delta_{ij}=-2C_J\delta_{ij}.
\end{equation}
The first equality uses the second line of \eqref{eq:a_b_general}, and the second is the Ward identity \eqref{eq:T_Ward_sphere} for a dilation. It follows that
\begin{equation}\label{eq:Ward_linear_relation}
-4\pi\lambda_1^{(+)}+\frac{8\pi}{3}\lambda_2^{(+)}=C_J.
\end{equation}
The odd tensor has zero charge flux. In the free-field basis the Ward identity reduces to \eqref{C_J}, leaving the even ratio and odd coefficient as dynamical data.

\subsection{\texorpdfstring{$\langle JJJ\rangle$}{JJJ}}\label{sec:JJJ}
Before permutation symmetry, three spin-one primaries in three dimensions have four parity-even and three parity-odd structures. An even basis consists of $V_1V_2V_3$ and the three cyclic permutations of $H_{12}V_3$. An odd basis consists of $\varepsilon_{12}V_3$, $\varepsilon_{13}V_2$, and $\varepsilon_{23}V_1$. Relabeling the points in these expressions gives the $S_3$ characters
\begin{equation}\label{eq:JJJ_characters}
\chi_+=(4,-2,1),\qquad \chi_-=(3,-1,0)
\end{equation}
on the classes $(e,(12),(123))$, of sizes $1$, $3$, and $2$. The symmetric and antisymmetric multiplicities are
\begin{equation}\label{eq:JJJ_multiplicities}
\begin{aligned}
n_{\rm sym}&=\frac{\chi(e)+3\chi((12))+2\chi((123))}{6},\\
 n_{\rm asym}&=\frac{\chi(e)-3\chi((12))+2\chi((123))}{6}.
\end{aligned}
\end{equation}
Thus $n_{\rm sym}=0$ in both parity sectors, while $n_{\rm asym}=2$ in the even sector and $1$ in the odd sector. For one Abelian current, Bose symmetry therefore requires
\begin{equation}\label{eq:JJJ_abelian_zero}
\langle JJJ\rangle=0\qquad\text{at separated points}.
\end{equation}
This also follows from the spin-one selection rule in Table~\ref{tab:JJO_counts}.

For a simple non-Abelian factor, the antisymmetric flavor tensor $f^{abc}$ can multiply the sign representation of the spacetime structures. Its two even and one odd structures survive conservation at $\Delta_J=2$~\cite{Giombi:2011rz}. One even linear combination is fixed by the non-Abelian current Ward identity and $C_J$. A symmetric cubic invariant $d^{abc}$, when present, would require a permutation-invariant spacetime structure and therefore gives no separated-point contribution. Contact terms require a separate treatment.

\subsection{Supersymmetric currents}\label{sec:susy_JJT}
Let $J$ be a flavor current in a three-dimensional superconformal field theory with $\mathcal N\geq1$ supersymmetry. For $\mathcal N=1$, the correlator $\langle\mathcal L\mathcal L\mathcal J\rangle$ of two flavor-current multiplets and the supercurrent multiplet has one separated-point structure~\cite{Buchbinder:2021gwu}. Its bosonic $JJT$ component can therefore be determined using two free real $\mathcal N=1$ scalar multiplets with an $\mathrm{SO}(2)$ flavor symmetry. Their fields form a complex scalar and a Dirac fermion with equal flavor charges and equal current two-point coefficients. Uniqueness and the Ward identity therefore give
\begin{equation}\label{eq:susy_collider}
\langle JJT\rangle=\frac{C_J}{2}(G_{\rm s}+G_{\rm f}),
 \qquad (p_+,p_-)=(0,0).
\end{equation}
Appendix~\ref{appendix_susy_JJT} gives the normalization and the corresponding bosonic tensor.

For $\mathcal N=2$, the superconformal $R$ current belongs to the $\mathcal N=2$ supercurrent multiplet, which we also call $\mathcal J$. Its $JJT$ component is fixed by the unique $\langle\mathcal J\mathcal J\mathcal J\rangle$ structure~\cite{Buchbinder:2015qsa}. In a free chiral multiplet the scalar and fermion have $R$ charges $1/2$ and $-1/2$, whose squares again give equal weights. Thus \eqref{eq:susy_collider} also holds for the superconformal $R$ current, as detailed in Appendix~\ref{appendix_susy_JJT}. There is no continuous superconformal $R$ symmetry for $\mathcal N=1$. Parity-odd contact terms can occur independently of these separated-point constraints~\cite{Closset:2012vp}.

\subsection{From embedding space to the conformal frame}\label{sec:SO3r_projection}
The numerical implementation specifies the three-point structures in a conformal frame, where they become polynomials in polarization spinors. To express the structures of this section in that form, we choose
\begin{equation}\label{eq:conf_frame_points}
x_{1}=(0,0,0),\qquad
    x_{2}=(0,0,1),\qquad
    x_{3}=(0,0,\infty).
\end{equation}
The operator at infinity includes both the compensating rescaling and the usual inversion on its tensor indices. We also introduce polarization spinors
\begin{equation}
s_{i}=\begin{pmatrix}\xi_{i}\\ \eta_{i}\end{pmatrix}.
\end{equation}
The corresponding Euclidean null polarization is
\begin{equation}
z(s)=\frac1{\sqrt2}(\xi^2-\eta^2,\ i(\xi^2+\eta^2),\ 2\xi\eta),
 \qquad z(s)^2=0.
\end{equation}
In lightcone coordinates $(P^+,P^-,P^1,P^2,P^3)$, choose
\begin{equation}\label{eq:frame_embedding_vectors}
P_1=(1,0,0,0,0),\qquad
 P_2=(1,1,0,0,1),\qquad
 P_3=(0,1,0,0,0),
\end{equation}
and
\begin{equation}\label{eq:frame_polarizations}
Z_1=(0,0,z_1),\qquad
 Z_2=(0,2x_2\cdot z_2,z_2),\qquad
 Z_3=(0,0,z_3).
\end{equation}
Then $P_i^2=P_i\cdot Z_i=Z_i^2=0$ and $P_{ij}=1$. Writing $u_i=\xi_i\eta_i$, $A_{ij}=\eta_i\xi_j+\xi_i\eta_j$, and $B_{ij}=\eta_i\xi_j-\xi_i\eta_j$, one finds
\begin{equation}\label{eq:ViHi_spinors}
\begin{aligned}
V_1&=\sqrt2u_1,&V_2&=\sqrt2u_2,&V_3&=-\sqrt2u_3,\\
 H_{12}&=\tfrac12A_{12}^2,&H_{13}&=\tfrac12B_{13}^2,&
 H_{23}&=\tfrac12B_{23}^2.
\end{aligned}
\end{equation}
With $\varepsilon_{+-123}=1$, the odd invariants are the determinants
\begin{equation}
\varepsilon_{ij}=\det(P_1,P_2,P_3,Z_i,Z_j).
\end{equation}
They evaluate to
\begin{equation}
\varepsilon_{12}=iB_{12}A_{12},\qquad
 \varepsilon_{13}=iB_{13}A_{13},\qquad
 \varepsilon_{23}=iB_{23}A_{23}.
\end{equation}
Since $P_{ij}=1$, the conformal prefactor also becomes unity after taking the operator at infinity, 
\begin{equation}\label{eq:prefactor_to_1}
\frac{1}{
    (P_{12})^{\,3-\frac{\Delta+\ell}{2}}
    (P_{13})^{\,\frac{\Delta+\ell}{2}}
    (P_{23})^{\,\frac{\Delta+\ell}{2}}
    }\ \mapsto\ 1.
\end{equation}
Thus the three-point function reduces to its numerator evaluated with \eqref{eq:ViHi_spinors}. In particular, the conserved $JJT$ tensors become
\begin{equation}\label{eq:S12plus_spinor}
\begin{aligned}
S_1^{(+)}&=-12u_1u_2u_3^2
 +2u_3(B_{13}^2u_2+B_{23}^2u_1)-2B_{13}^2B_{23}^2,\\
 S_2^{(+)}&=20u_1u_2u_3^2-2A_{12}^2u_3^2+2B_{13}^2B_{23}^2,
\end{aligned}
\end{equation}
and
\begin{equation}\label{eq:S1minus_spinor}
S_1^{(-)}=-2i\,u_3B_{12}
 (\eta_1\eta_2\xi_3^2+\xi_1\xi_2\eta_3^2).
\end{equation}
Their coefficients are those of \eqref{eq:embedding_collider_conversion}. The residual rotations preserving this frame form $\mathrm{SO}(2)$. Section~\ref{sec:four_point_function} specifies a separate spinor convention adapted to the four-point frame.

\section{The four-point function}\label{sec:four_point_function}
We now construct the four-point function of identical conserved currents without assuming parity symmetry. We use the conformal-frame method of~\cite{Kravchuk:2016qvl} and treat conservation as a system of differential equations for the coefficient functions, following~\cite{Dymarsky:2013wla,Dymarsky:2017xzb}. The permutations that fix the cross-ratios reduce the tensor basis. Conservation and collinear regularity then determine the independent data on which the remaining crossing transformation acts.

\subsection{Conformal frame and tensor structures}\label{sec:4pt_conformal_invariance}\label{sec:4pt_structures}
We use the analytically continued frame with metric $\operatorname{diag}(-1,1,1)$,
\begin{equation}\label{eq:4pt_frame_zzbar}
x_1=0,\qquad x_2=(t,x,0),\qquad x_3=(0,1,0),\qquad
 x_4=(0,L,0),\quad L\to+\infty,
\end{equation}
where
\begin{equation}\label{eq:z_zbar_def}
z=x-t,\qquad\bar z=x+t.
\end{equation}
These coordinates obey the usual cross-ratio relations
\begin{equation}\label{eq:cross_ratio_definition}
z\bar z=\frac{x_{12}^2x_{34}^2}{x_{13}^2x_{24}^2},\qquad
 (1-z)(1-\bar z)=\frac{x_{14}^2x_{23}^2}{x_{13}^2x_{24}^2}.
\end{equation}
Euclidean configurations have imaginary $t$ and $\bar z=z^*$. Define the full frame correlator, with no additional scalar prefactor removed, by
\begin{equation}\label{eq:g0_def}
G(s_i;z,\bar z)=\lim_{L\to\infty}L^4
 \langle J(s_1,x_1)J(s_2,x_2)J(s_3,x_3)J(s_4,x_4)\rangle.
\end{equation}
For this frame choose null polarizations
\begin{equation}\label{eq:spinor_pol_4pt}
w(s)=\left(\frac{\xi^2+\eta^2}{2},
 \frac{\xi^2-\eta^2}{2},\xi\eta\right),\qquad s=(\xi,\eta).
\end{equation}
All four-point formulas below use \eqref{eq:spinor_pol_4pt}, which differs from the Euclidean three-point convention in Section~\ref{sec:SO3r_projection}.

A conformal transformation places four generic points in a plane. The connected stabilizer of a generic configuration is trivial, so each current retains its three polarization components. Reflection normal to the plane fixes the points and grades the structures by an auxiliary $\mathrm O(1)$ parity. We retain both eigenvalues of this reflection. A tensor basis is
\begin{equation}\label{eq:q_monomial_def}
[q]=[q_1q_2q_3q_4]=\prod_{i=1}^4\xi_i^{1+q_i}\eta_i^{1-q_i},
 \qquad q_i\in\{-1,0,1\},
\end{equation}
and $G=\sum_q[q]g_q(z,\bar z)$. Reflection normal to the frame plane acts by $\eta_i\mapsto-\eta_i$, so $[q]$ has spacetime parity $(-1)^{\sum_iq_i}$. Before conservation, the $81$ monomials split into $41$ even and $40$ odd tensor structures.

The kinematic permutation group is
\begin{equation}\label{eq:Pi_kin_def}
\Pi_{\rm kin}=\{e,(12)(34),(13)(24),(14)(23)\}.
\end{equation}
This is the Klein four-group. Each permutation is accompanied by a conformal transformation restoring the frame. In terms of
\begin{equation}\label{eq:kinematic_phases}
\begin{aligned}
 U&=\sqrt{\frac{1-z}{1-\bar z}},& V&=\sqrt{\frac z{\bar z}},\\
 a&=q_1+q_4-q_2-q_3,& b&=q_3+q_4-q_1-q_2,
\end{aligned}
\end{equation}
with $U=V=1$ on $0<z=\bar z<1$, the combined action is
\begin{equation}\label{eq:q_basis_perm_action}
\begin{aligned}
(12)(34)[q]&=(-1)^aU^a[q_2q_1q_4q_3],\\
 (13)(24)[q]&=U^aV^b[q_3q_4q_1q_2],\\
 (14)(23)[q]&=(-1)^bV^b[q_4q_3q_2q_1].
\end{aligned}
\end{equation}
The signs in this equation survive on the collinear line and affect the odd-sector projection.

Averaging over \eqref{eq:Pi_kin_def} uses the compensated projector
\begin{equation}\label{eq:q_orbit_sym}
\mathcal P_{\rm kin}(z,\bar z)=\frac14\sum_{\pi\in\Pi_{\rm kin}}\pi.
\end{equation}
Applying it to the monomials \eqref{eq:q_monomial_def} gives the invariant orbit tensors. Every odd orbit has four elements. A double transposition fixes nine even monomials, with unit phase on its fixed monomials, and fixes no odd monomial. The invariant dimensions are consequently
\begin{equation}\label{eq:N_kin_orbits}
N_+=\frac{41+3\cdot9}{4}=17,\qquad N_-=\frac{40}{4}=10.
\end{equation}
Appendix~\ref{appendix_orbits} lists orbit representatives.

A second grading comes from the proper frame transformation exchanging $z$ and $\bar z$. For four vectors it reverses all $q_i$. We call this transformation the exchange $F$, to distinguish it from the spacetime reflection above. For the monomial coefficients in $G=\sum_q[q]g_q$, define the exchange projections
\begin{equation}\label{eq:g_swap_property}
g_q^\sigma(z,\bar z)=\frac12\big(g_q(z,\bar z)+\sigma g_{-q}(z,\bar z)\big),
 \qquad g_q^\sigma(\bar z,z)=\sigma g_q^\sigma(z,\bar z).
\end{equation}
This is independent of spacetime parity. With
\begin{equation}\label{eq:XY_coordinates}
X=\frac{z+\bar z}{2}-\frac12,\qquad Y=\frac{z-\bar z}{2},
\end{equation}
a $+$ coefficient is analytic in $(X,Y^2)$ and a $-$ coefficient is $Y$ times such a function. The even spacetime sector has $12$ $+$ and $5$ $-$ orbit tensors, while the odd sector has $5$ of each.

\subsection{Conservation and collinear data}\label{sec:4pt_conservation}\label{sec:conservation_to_cauchy}
In the spinor convention \eqref{eq:spinor_pol_4pt}, define
\begin{equation}\label{eq:spinor_conservation_operators}
\begin{aligned}
K&=\sum_{i=1}^4\left(\xi_i\partial_{\eta_i}+\eta_i\partial_{\xi_i}\right),\\
 A&=\partial_{\xi_2}^2-\partial_{\eta_2}^2,\qquad
 B=\partial_{\xi_2}^2+\partial_{\eta_2}^2,\qquad
 R=\partial_{\xi_2}\partial_{\eta_2}K.
\end{aligned}
\end{equation}
The divergence at the moving insertion is, up to an overall normalization,
\begin{equation}\label{eq:GN_leg2_conservation}
\left[\partial_{\xi_2}^2\partial_z-\partial_{\eta_2}^2\partial_{\bar z}
 +\frac{\partial_{\xi_2}\partial_{\eta_2}K}{z-\bar z}\right]G=0,
\end{equation}
or equivalently
\begin{equation}\label{ABC}
\big(YA\partial_X+YB\partial_Y+R\big)G=0.
\end{equation}
The other divergences follow by the kinematic permutations, each compensated by its frame-restoring transformation as in \eqref{eq:q_basis_perm_action}. Appendix~\ref{app:A,B,C,N} derives this equation. The pole in \eqref{eq:GN_leg2_conservation} comes from the degenerating frame. Smoothness of the correlator imposes the collinear conditions described below.

The bulk count follows from conservation at generic cross-ratios. Under the residual $\mathrm O(1)$, a vector has two even polarizations in the frame plane and one odd polarization normal to it. Conservation removes a scalar divergence, leaving the effective representation $r=\bullet^+\oplus\bullet^-$~\cite{Kravchuk:2016qvl}. Its fourfold tensor product has eight states of each parity. For example, $(12)(34)$ fixes sign words of the form $(\sigma,\sigma,\sigma',\sigma')$, with $\sigma,\sigma'\in\{+,-\}$. All four such words are even. Averaging over the kinematic group therefore gives
\begin{equation}\label{5and2}
N_{\rm bulk}^+=\frac{8+3\cdot4}{4}=5,\qquad
 N_{\rm bulk}^-=\frac{8+3\cdot0}{4}=2.
\end{equation}
These numbers count independent functions of two cross-ratios. Integrating the conservation equations also requires initial data, which we determine on the collinear locus.

At $Y=0$ the points lie on a line. In Euclidean signature its connected stabilizer is $\mathrm{SO}(2)$, and including reflections organizes the polarizations into $\mathrm O(2)$ representations. A smooth component of transverse charge $m$ starts at order $Y^{|m|}$, with subsequent powers differing by two. Its value on the line can therefore be nonzero only at charge zero. The physical kinematic projection leaves seven even and three odd charge-zero components. Appendix~\ref{appendix_orbits} derives these multiplicities, including the signs from the frame-restoring rotations.

We extend the collinear data off the line by solving \eqref{ABC} successively in powers of $Y$. At each step the next coefficient obeys a linear equation with a source determined by the earlier coefficients and their $X$ derivatives. A kernel leaves free functions at that order, while a compatibility condition constrains the earlier data. Appendix~\ref{appendix_pointfdofs} gives the ranks and proves compatibility at every order.

In the even sector, the seven collinear components are arbitrary functions of $X$. Conservation fixes the coefficient at order $Y^1$ and leaves five free functions at order $Y^2$. This pattern continues, with five free functions at every positive even order and none at odd orders. Grouping five collinear functions with these transverse coefficients gives five functions of $(X,Y^2)$. The remaining two collinear functions are the line data.

In the odd sector, the three collinear components obey one first-order equation along the line, leaving two line functions and one integration constant. At order $Y^1$, conservation leaves two free functions of $X$. Two more enter at every subsequent odd order, giving the Taylor coefficients of two bulk functions beginning at order $Y$. The positive even orders are fixed by conservation.

In the odd sector, the line data admit a simple explicit parametrization. With $\chi=z=\bar z$, define
\begin{equation}\label{eq:odd_line_coordinates}
\begin{aligned}
 \mathsf u(\chi)&=-g_{1,1,1,0}(\chi,\chi),\\
 \mathsf v(\chi)&=g_{1,0,0,0}(\chi,\chi),\\
 \mathsf w(\chi)&=g_{1,1,0,-1}(\chi,\chi)-\frac14\mathsf v(\chi).
\end{aligned}
\end{equation}
The first transverse conservation equation, including derivatives of the kinematic phases, gives
\begin{equation}\label{eq:odd_line_ode}
8\chi(\chi-1)\mathsf w'(\chi)+12(2\chi-1)\mathsf w(\chi)=4\mathsf u(\chi)+3\mathsf v(\chi).
\end{equation}
Thus $\mathsf u$ and $\mathsf v$ are arbitrary line functions, while
\begin{equation}\label{eq:odd_line_integral}
[\chi(1-\chi)]^{3/2}\mathsf w(\chi)
 =c-\frac18\int_{1/2}^{\chi}d\chi'\,
 \sqrt{\chi'(1-\chi')}\,[4\mathsf u(\chi')+3\mathsf v(\chi')].
\end{equation}
Here $c=\mathsf w(1/2)/8$. Once $\mathsf u$, $\mathsf v$, and $c$ are specified, this expression determines $\mathsf w$ near the crossing-symmetric point. The transverse recurrence then extends these line data together with the two bulk functions to a conserved formal Taylor series.

These statements can also be expressed as a count of independent Taylor coefficients. Let $d_\pm(\Lambda)$ count the coefficients through total order $\Lambda$ after conservation and smoothness, and put
\begin{equation}\label{eq:Ne_definition}
N_e(\Lambda)=\sum_{b=0}^{\lfloor \Lambda/2\rfloor}(\Lambda-2b+1),\qquad N_e(\Lambda)=0\quad(\Lambda<0).
\end{equation}
A function of $(X,Y^2)$ contributes $N_e(\Lambda)$ coefficients, a function of $X$ contributes $\Lambda+1$, and a constant contributes one. Thus
\begin{equation}\label{eq:correlator_jet_counts}
\begin{aligned}
d_+(\Lambda)&=5N_e(\Lambda)+2(\Lambda+1),\\
 d_-(\Lambda)&=2N_e(\Lambda-1)+2(\Lambda+1)+1.
\end{aligned}
\end{equation}
The shift $\Lambda\mapsto \Lambda-1$ accounts for the factor of $Y$ in the odd bulk data. Table~\ref{tab:fdof_summary} summarizes these data, together with the crossing equations derived next.

\begin{table}[tp]
\centering
\begin{tabular}{lccc|ccc}
\toprule
&\multicolumn{3}{c|}{Correlator data}&\multicolumn{3}{c}{Crossing equations}\\
Sector&Bulk&Line&Point&Bulk&Line&Point\\
\midrule
Even&5&2&0&5&2&0\\
Odd&2&2&1&2&2&0\\
\bottomrule
\end{tabular}
\caption{Independent data and equations in the Taylor parametrization of \eqref{eq:XY_coordinates}. Bulk and line entries count functions of two variables and of one variable, respectively. Point entries count constants. The line and point data enter the reconstruction of the correlator away from the collinear locus.}
\label{tab:fdof_summary}
\end{table}

\subsection{Independent crossing equations}\label{sec:crossing_counts}
The kinematic group leaves a quotient $S_4/\Pi_{\rm kin}\simeq S_3$ that permutes the three OPE channels. In the $(12)(34)$ conformal block expansion, exchange of the two currents in each OPE is already imposed by the Bose-symmetric three-point structures of Section~\ref{sec:JJO}. Together with the kinematic permutations, these exchanges and $1\leftrightarrow3$ generate all of $S_4$. We therefore impose the remaining channel-crossing equation using $1\leftrightarrow3$. In the full frame correlator it acts as
\begin{equation}\label{eq:crossing_helicity_general}
g_{q_1q_2q_3q_4}(z,\bar z)
 =(-1)^{\sum_iq_i}
 g_{q_3q_2q_1q_4}(1-z,1-\bar z).
\end{equation}
It sends $(X,Y)$ to $(-X,-Y)$. This transformation is distinct from the double transposition $(13)(24)$, which fixes the cross-ratios.

Crossing must be imposed on the independent conserved data, including their restrictions to the line. Writing the eigenvalue multiplicities of the crossing action in the order $(+1,-1)$, the collinear even space has multiplicities $(5,2)$, and its five bulk coordinates have multiplicities $(4,1)$. The remaining two line coordinates therefore have one eigenvalue of each sign. For the odd collinear space the multiplicities are $(1,2)$. The integration constant is crossing even, while the two line functions are crossing odd. The two odd bulk coordinates are odd under $Y\mapsto-Y$. Including this sign, their crossing equations select odd powers of $X$. The explicit calculation is in Appendix~\ref{appendix_pointfdofs}.

A convenient choice of equation components is listed in Table~\ref{tab:crossing_components}. The last column gives the parity of the orders $a$ for which the derivatives $\partial_X^a\partial_Y^b$ of the indicated combination vanish at $X=Y=0$. For a bulk row, $b$ runs over all nonnegative integers of the indicated $Y$ parity. For a line row, $b=0$. The $g_q^\sigma$ are the monomial-coefficient projections defined in \eqref{eq:g_swap_property}, with kinematic permutation symmetry already imposed. Their superscripts give the parity under the exchange $F$, that is, under $Y\mapsto-Y$. Spacetime parity is $(-1)^{\sum_iq_i}$, which labels the sectors in the first column. In particular, the odd line equations involve $g_q^+$ because their values at $Y=0$ can be nonzero.

\begin{table}[tp]
\centering\small
\begin{tabular}{llll}
\toprule
Sector&Domain&Combination&Vanishing $\partial_X^a$\\
\midrule
Even&Bulk&$g^+_{0011}-g^+_{1001}$&even $a$\\
&Bulk&$g^+_{1111},\ g^+_{0101},\ g^+_{0000}$&odd $a$\\
&Bulk&$g^+_{0011}+g^+_{1001}$&odd $a$\\
&Line&$g^+_{0,0,1,-1}-g^+_{1,0,0,-1}$&even $a$\\
&Line&$g^+_{0,0,1,-1}+g^+_{1,0,0,-1}$&odd $a$\\
\midrule
Odd&Bulk&$g^-_{1,0,1,-1}$&odd $a$\\
&Bulk&$g^-_{-1,1,1,0}+g^-_{1,1,-1,0}$&odd $a$\\
&Line&$g^+_{0,1,1,1}+g^+_{1,1,0,1}$&even $a$\\
&Line&$g^+_{-1,1,1,0}+g^+_{1,1,-1,0}$&even $a$\\
\bottomrule
\end{tabular}
\caption{Independent crossing components. Bulk rows have even $Y$ derivatives for $g^+$ and odd $Y$ derivatives for $g^-$. The three entries on the second row are three separate equations.}
\label{tab:crossing_components}
\end{table}

There are consequently seven bulk equations and four additional line equations. To see why the odd constant supplies no point equation, consider \eqref{eq:odd_line_integral}. Crossing sends
\begin{equation}
(\mathsf u,\mathsf v,\mathsf w)(\chi)\longmapsto\bigl(-\mathsf u(1-\chi),-\mathsf v(1-\chi),\mathsf w(1-\chi)\bigr).
\end{equation}
Once $\mathsf u$ and $\mathsf v$ satisfy their line crossing equations, the integrand in \eqref{eq:odd_line_integral} is odd about $\chi=1/2$, so its integral from $1/2$ to $\chi$ is even. The solution for $\mathsf w$ is therefore crossing invariant for every value of $c$. At the symmetric point, the two line equations set $\mathsf u(1/2)=\mathsf v(1/2)=0$, while $\mathsf w(1/2)=8c$ remains free. This accounts for the difference between the correlator and crossing counts.

Through total Taylor order $\Lambda$, the numbers of independent crossing conditions are
\begin{equation}\label{eq:crossing_jet_counts}
\begin{aligned}
c_+(\Lambda)&=\sum_{a+2b\leq \Lambda}\big[\mathbf1_{a\ \mathrm{even}}+4\mathbf1_{a\ \mathrm{odd}}\big]+\Lambda+1,\\
 c_-(\Lambda)&=2\sum_{a+2b+1\leq \Lambda}\mathbf1_{a\ \mathrm{odd}}
       +2\big(\lfloor \Lambda/2\rfloor+1\big),
\end{aligned}
\end{equation}
where $a,b\geq0$ and $\mathbf1$ is the indicator function. The first sums include the restrictions of the bulk equations to the line, and the remaining terms count the additional line equations.

The bulk count agrees with~\cite{Kravchuk:2016qvl}, and the even five-bulk, two-line prescription is also used in~\cite{Bartlett-Tisdall:2023ghh,Dommes:2026bzg}. Other presentations, including~\cite{Dymarsky:2017xzb,He:2023ewx}, choose different coefficient functions and boundary data. A comparison of finite derivative cutoffs must account for these choices and for which smoothness and conservation relations have been imposed. Our count follows by applying crossing to the free data of the conservation recurrence.

\subsection{Stress tensors and non-Abelian currents}\label{sec:extensions}
The same construction applies to four stress tensors. Replacing the degree-two spinor polynomials by degree-four polynomials gives $97$ even and $78$ odd kinematic structures. On the collinear line, the compensated Klein projection leaves $22$ even and $13$ odd components. Their character count is given in Appendix~\ref{ap:O3_O2}.

Conservation leaves five even and two odd bulk functions, as for currents. The collinear data are larger. The even sector has eight first-order equations on its $22$ line components, giving $14$ arbitrary functions and eight integration constants. Five of these functions supply the line values of the bulk functions, leaving nine additional line functions. In the odd sector there is one algebraic condition and seven first-order equations on the remaining $12$ components. This leaves five line functions and seven constants, together with two bulk functions beginning at order $Y$. Crossing acts on the even constants with eigenvalue multiplicities $(4,4)$ and on the odd constants with multiplicities $(5,2)$. Thus four even and two odd point equations remain. Appendix~\ref{app:stress_counts} derives these reductions. The even counts agree with~\cite{Dymarsky:2017yzx}.

For non-Abelian currents, the flavor tensors must be included in the permutation action, as in the parity-preserving systems of~\cite{He:2023ewx}. Consider the $\mathrm{SO}(3)$ adjoint current, with flavor index $a=1,2,3$. Its four-point function can be expanded in
\begin{equation}\label{eq:so3_flavor_tensors}
E_1^{abcd}=\delta^{ab}\delta^{cd},\qquad
 E_2^{abcd}=\delta^{ac}\delta^{bd},\qquad
 E_3^{abcd}=\delta^{ad}\delta^{bc}.
\end{equation}
Every $E_i$ is fixed by $\Pi_{\rm kin}$, so conservation gives three copies of the Abelian data in Table~\ref{tab:fdof_summary}. Under $1\leftrightarrow3$, $E_1$ and $E_3$ are exchanged while $E_2$ is fixed. The flavor crossing eigenvalues therefore have multiplicities $(2,1)$. Since the Abelian odd constant is crossing even, the three odd constants $c_i$, one for each $E_i$, obey just one point equation, $c_1=c_3$. There are also three times as many bulk and line equations. These flavor tensors describe the full correlator, including exchange in the $\mathbf1$, $\mathbf3$, and $\mathbf5$ representations of $\mathbf3\otimes\mathbf3$. For other groups one projects the tensor product of spacetime and flavor structures onto the invariants of the diagonal action of $\Pi_{\rm kin}$ before imposing conservation. Table~\ref{tab:extension_counts} collects the counts for both extensions.

\begin{table}[tp]
\centering
\begin{tabular}{llccc|ccc}
\toprule
&&\multicolumn{3}{c|}{Correlator data}&\multicolumn{3}{c}{Crossing equations}\\
Correlator&Sector&Bulk&Line&Point&Bulk&Line&Point\\
\midrule
$\langle TTTT\rangle$&Even&5&9&8&5&9&4\\
&Odd&2&5&7&2&5&2\\
$\langle J^aJ^bJ^cJ^d\rangle$, $\mathrm{SO}(3)$&Even&15&6&0&15&6&0\\
&Odd&6&6&3&6&6&1\\
\bottomrule
\end{tabular}
\caption{Independent conserved data and crossing equations for stress tensors and $\mathrm{SO}(3)$ adjoint currents, in the same local parametrization as Table~\ref{tab:fdof_summary}.}
\label{tab:extension_counts}
\end{table}

\section{Universal data in Chern--Simons--matter theories}\label{sec:CSM}
\allowdisplaybreaks[2]
We next consider Chern--Simons--matter theories as targets for the bootstrap bounds. Our main example is a single Dirac fermion coupled to an Abelian gauge field. We compute its large-level expansion about the free-fermion point and construct Pad\'e approximants matching the $\mathrm{O}(2)$ Wilson--Fisher CFT at the smallest allowed level. We also review the planar and large-flavor expansions and compare their predictions for the $\mathrm U(1)_2$ CFT, the common infrared fixed point of the dual descriptions \eqref{eq:U(1)2->U(1)-3/2}.

We use the normalizations of Section~\ref{sec:normalizations}. One free complex scalar and one two-component Dirac fermion have the same stress-tensor and unit-charge-current coefficients,
\begin{equation}\label{eq:free_values}
C_T^{\rm free}=\frac{3}{16\pi^2},\qquad
 C_J^{\rm free}=\frac{1}{8\pi^2}.
\end{equation}
Unless otherwise stated, the current in an Abelian gauge theory is the topological current
\begin{equation}\label{eq:top_current}
J_{\rm top}^{\mu}=\frac{1}{2\pi}\varepsilon^{\mu\nu\rho}\partial_\nu a_\rho,
\end{equation}
normalized so that a unit-flux monopole has charge one. With several matter flavors, there are also independent $\mathrm{SU}(N_{\rm f})$ flavor currents, whose coefficient we denote by $C_J^{\rm flavor}$. For one flavor, the matter phase rotation is gauged and supplies no additional global current.

\subsection{Levels and dualities}\label{sec:conventions}
Superscripts $\phi$ and $\psi$ label bosonic and fermionic quantities. We write $N$ for a gauge rank and $N_{\rm f}$ for a number of flavors, so $N_{\rm f}^{\phi}$ counts complex scalars and $N_{\rm f}^{\psi}$ two-component Dirac fermions. We drop the superscript when the matter type is immaterial. The scalar level $k^\phi$ is an integer. Giving all fermions a mass of either sign yields two levels that differ by $N_{\rm f}^{\psi}$~\cite{Redlich:1983dv,Redlich:1983kn}. The fermionic level $k^\psi$ is their average, so these levels are $k^\psi\pm N_{\rm f}^{\psi}/2$. Thus $k^\psi-N_{\rm f}^{\psi}/2\in\mathbb Z$, and $k^\psi$ is half-integer for odd $N_{\rm f}^{\psi}$. In this parity-symmetric convention, used for all fermionic levels below, parity acts as $k^\psi\mapsto-k^\psi$. We also use the ratio
\begin{equation}\label{eq:kappa}
\kappa=\frac{k}{N_{\rm f}},
\end{equation}
which is held fixed in the large-flavor expansion of Section~\ref{sec:multiple_flavors}.

For non-Abelian theories, we use the level conventions of~\cite{Hsin:2016blu},
$\mathrm U(N)_{k,k'}=[\mathrm{SU}(N)_k\times\mathrm U(1)_{Nk'}]/\mathbb Z_N$, with
\begin{equation}\label{eq:CS_Lagrangian}
\mathcal L_{\rm CS}
 =\frac{k}{4\pi}\operatorname{tr}\!\left(b\,db-\frac{2i}{3}b^3\right)
 +\frac{k'-k}{4\pi N}(\operatorname{tr}b)d(\operatorname{tr}b),
 \qquad k'=k\pmod N.
\end{equation}
The notation $\mathrm U(N)_k$ means $k'=k$. At rank one only $k'$ remains, so $\mathrm U(1)_{k,k'}=\mathrm U(1)_{k'}$.

For positive integers $N,k$ and $N_{\rm f}\leq N$, the bosonization dualities take the form~\cite{Aharony:2015mjs,Hsin:2016blu}
\begin{align}
 \mathrm{SU}(N)_k+N_{\rm f}\phi
 &\longleftrightarrow \mathrm U(k)_{-N+N_{\rm f}/2}+N_{\rm f}\psi,
 \label{eq:non-Abelian_duality_1}\\
 \mathrm U(N)_k+N_{\rm f}\phi
 &\longleftrightarrow \mathrm{SU}(k)_{-N+N_{\rm f}/2}+N_{\rm f}\psi,
 \label{eq:non-Abelian_duality_2}\\
 \mathrm U(N)_{k,k\pm N}+N_{\rm f}\phi
 &\longleftrightarrow
 \mathrm U(k)_{-N+N_{\rm f}/2,-N\mp k+N_{\rm f}/2}+N_{\rm f}\psi.
 \label{eq:non-Abelian_duality_3}
\end{align}
In all three dualities, the bosonic and fermionic gauge ranks are $N$ and $k$, and the non-Abelian levels are $k^\phi=k$ and $k^\psi=-N+N_{\rm f}/2$. In \eqref{eq:non-Abelian_duality_3}, the second subscripts are the $\mathrm U(1)$ levels. The scalar potential is tuned to criticality (below we write $\phi_{\rm WF}$ for such a scalar) and the fermions are regular, without a Gross--Neveu interaction. We suppress background and gravitational Chern--Simons counterterms, which affect contact terms and the matching of massive topological phases.

Setting $N=k=N_{\rm f}=1$ in the first two dualities gives the Abelian seed dualities~\cite{Seiberg:2016gmd,Karch:2016sxi},
\begin{equation}\label{eq:seed_dualities}
\begin{aligned}
\text{Wilson--Fisher scalar}
 &\longleftrightarrow \mathrm U(1)_{-1/2}+\psi,\\
 \mathrm U(1)_1+\phi_{\rm WF}
 &\longleftrightarrow \text{free Dirac fermion}.
\end{aligned}
\end{equation}
Their parity images reverse the levels. The upper sign of \eqref{eq:non-Abelian_duality_3} also gives
\begin{equation}\label{eq:U(1)2->U(1)-3/2}
\mathrm U(1)_2+\phi_{\rm WF}
 \longleftrightarrow \mathrm U(1)_{-3/2}+\psi.
\end{equation}
Together with
\begin{equation}\label{eq:four_theories}
\begin{aligned}
\mathrm U(1)_2+\phi_{\rm WF}
 &\longleftrightarrow\mathrm{SU}(2)_{-1/2}+\psi,\\
 \mathrm U(1)_{-3/2}+\psi
 &\longleftrightarrow\mathrm{SU}(2)_1+\phi_{\rm WF},
\end{aligned}
\end{equation}
this gives four proposed descriptions of the same CFT. The $\mathrm{SO}(3)$ symmetry manifest in the $\mathrm{SU}(2)$ descriptions is emergent in the Abelian descriptions~\cite{Benini:2017dus}. The fuzzy-sphere study of~\cite{Zhou:2025rmv} provides evidence for this symmetry and estimates the low-lying spectrum of the CFT. Large-flavor monopole calculations, extrapolated to one flavor, give further evidence for the duality and the additional conserved currents~\cite{Chester:2026ivj}.

\subsection{The planar limit and finite-rank extrapolations}\label{sec:UNk}
\subsubsection{Planar data}\label{sec:planar}
For one fundamental flavor, the planar limit takes the gauge rank and level to infinity at fixed 't~Hooft coupling~\cite{Aharony:2011jz,Giombi:2011kc}. The dimensional-reduction level $\widehat k$ includes the non-Abelian gauge-field shift. A convention compatible with the dualities above is
\begin{equation}\label{eq:|hatted_k|}
|\widehat k|=
 \begin{cases}
 |k^\phi|+N,&\text{bosons},\\
 |k^\psi|+\tfrac12+N,&\text{fermions},
 \end{cases}
 \qquad \operatorname{sgn}\widehat k=\operatorname{sgn}k,
\end{equation}
where $|k^\psi|+\tfrac12$ is the larger absolute level of the two gapped phases of one fermion, before the gauge-field shift. The half-unit choice is subleading in the planar limit. We define
\begin{equation}\label{eq:lambda}
\lambda=\frac{N}{\widehat k},\qquad |\lambda|\leq1.
\end{equation}
At leading planar order the duality map is~\cite{Aharony:2012nh}
\begin{equation}\label{eq:planar_map}
N^\psi=|\widehat k^\phi|-N^\phi,\qquad
 \widehat k^\psi=-\widehat k^\phi,\qquad
 \lambda^\psi=\lambda^\phi-\operatorname{sgn}\lambda^\phi.
\end{equation}
The different Abelian levels in \eqref{eq:non-Abelian_duality_3} do not affect this leading planar map.

The stress-tensor coefficient is~\cite{Maldacena:2012sf,Aharony:2012nh}
\begin{equation}\label{eq:CT_planar}
C_T=\frac{3}{32\pi^2}\widetilde N_{\rm eff}+\bigO(N^0),\qquad
 \widetilde N_{\rm eff}=2N\frac{\sin(\pi\lambda)}{\pi\lambda}.
\end{equation}
It is invariant under \eqref{eq:planar_map}. In the weakly coupled fermionic limit, it approaches $2N^\psi$ in real-scalar units. Reaching this limit from bosonic variables requires $N^\phi,|\widehat k^\phi|\to\infty$ with their difference $N^\psi$ fixed. Taking $|\lambda^\phi|\to1$ at fixed $N^\phi$ instead sends the dual rank to zero.

For the baryon current of $\mathrm{SU}(N)$, normalized so that each fundamental has charge one, the planar two-point function gives~\cite{Gur-Ari:2012lgt}
\begin{equation}\label{eq:CJ_planar}
C_J^{\rm baryon}=\frac{\widetilde N_{\rm eff}}{2}C_J^{\rm free}+\bigO(N^0).
\end{equation}
In $\mathrm U(N)$ this phase rotation is gauged. Converting its matter-current correlator to the topological-current normalization requires the gauge equation of motion.

The planar $\langle JJT\rangle$ correlator saturates the collider bound~\cite{Chowdhury:2017vel}. On the quasi-fermionic branch, containing the regular fermion and critical boson, its coordinates are
\begin{equation}\label{eq:(p+,p-)}
(p_+,p_-)=(-\cos\pi\lambda^\psi,\sin\pi\lambda^\psi)
          =(\cos\pi\lambda^\phi,-\sin\pi\lambda^\phi).
\end{equation}
Thus the planar theories lie on the boundary circle. Finite-rank corrections can move them into its interior.

The quasi-bosonic branch contains the regular boson and critical fermion, whose lowest scalar singlet has dimension one at infinite rank. The corresponding dimension on the quasi-fermionic branch is two. The conjectured leading anomalous dimensions, to all orders in $\lambda$, are~\cite{Jain:2019fja}
\begin{equation}\label{eq:QB_QF}
\begin{aligned}
 \Delta_{\rm QB}
 &=1-\frac{8\lambda^\phi}{3\pi N^\phi}\tan\frac{\pi\lambda^\phi}{2}
   +\bigO((N^\phi)^{-2})\\
 &=1-\frac{8\lambda^\psi}{3\pi N^\psi}\cot\frac{\pi\lambda^\psi}{2}
   +\bigO((N^\psi)^{-2}),\\[3pt]
 \Delta_{\rm QF}
 &=2-\frac{8\lambda^\phi}{3\pi N^\phi}\cot\frac{\pi\lambda^\phi}{2}
   +\bigO((N^\phi)^{-2})\\
 &=2-\frac{8\lambda^\psi}{3\pi N^\psi}\tan\frac{\pi\lambda^\psi}{2}
   +\bigO((N^\psi)^{-2}).
\end{aligned}
\end{equation}

\subsubsection{Rank-one estimates}\label{sec:fixed_rank_large_level}
To estimate Abelian CFT data, we set $N=1$ in the planar formulas while retaining the shifted-level prescription \eqref{eq:|hatted_k|}. The shift belongs to the non-Abelian parent theory and is part of this extrapolation prescription. Table~\ref{tab:duality_web_table} gives the parameters for the two descriptions in \eqref{eq:U(1)2->U(1)-3/2}.
\begin{table}[tp]
 \centering
 \begin{tabular}{lcccc}
 \toprule
 Description & $k$ & $\widehat k$ & $(N,\lambda)$ & $(N_{\rm f},\kappa)$\\
 \midrule
 Critical scalar & $2$ & $3$ & $(1,1/3)$ & $(1,2)$\\
 Regular fermion & $-3/2$ & $-3$ & $(1,-1/3)$ & $(1,-3/2)$\\
 \bottomrule
 \end{tabular}
 \caption{Parameters for rank-one extrapolations to the $\mathrm U(1)_2$ CFT. The shifted level is the continuation of the non-Abelian prescription, while $k$ and $\kappa$ are the Abelian couplings used in the fixed-flavor and large-flavor expansions.}
 \label{tab:duality_web_table}
\end{table}
Although the two rows describe a finite-rank dual pair, the planar map pairs each with its rank-two partner in \eqref{eq:four_theories}. Substitution into the planar formulas can therefore give different estimates in the two descriptions.

The stress-tensor estimate, which is the same in the two descriptions, is
\begin{equation}\label{eq:CT_Abelian_ansatz_section}
\frac{C_T^{\rm planar\ extrap.}}{C_T^{\rm free}}
 =\frac{\sin(\pi/\widehat k)}{\pi/\widehat k}
 =1-\frac{\pi^2}{6\widehat k^2}+\bigO(\widehat k^{-4}).
\end{equation}
At $\mathrm U(1)_1+\phi_{\rm WF}$, this prescription gives $2/\pi$, whereas the dual free fermion has $C_T/C_T^{\rm free}=1$. This discrepancy illustrates the size of the finite-rank corrections. The collider coordinates give a sharper test. The same prescription places both seed theories, $\mathrm U(1)_1+\phi_{\rm WF}$ and $\mathrm U(1)_{-1/2}+\psi$, at $|\lambda|=1/2$, and hence at $(p_+,p_-)=(0,-1)$ with $\Delta_{\rm QF}=2-4/(3\pi)\simeq1.58$. Their exact collider points lie on the parity-even axis, at $(-1,0)$ and at $(P,0)$ with $P$ given in \eqref{endpoint_data}, and their lowest singlet scalars have $\Delta_S=2$ and $1.511$.

\subsection{The large-flavor expansion}\label{sec:multiple_flavors}\label{sec:large flavor}
Large-flavor expansions of Chern--Simons--matter theories have been developed for Abelian \cite{Ferretti1992CPN1MW,Chen:1993cd} and non-Abelian~\cite{Hui:2017pwe,GuruCharan:2017ftx,Hao:2026ehh} gauge groups. Here we consider the Abelian theories. At large $N_{\rm f}$ with $\kappa$ in \eqref{eq:kappa} fixed, matter polarization and the Chern--Simons term contribute at the same order to the gauge kernel. In Landau gauge, with the Fourier conventions of Appendix~\ref{app:rules}, define $P_{\mu\nu}=\delta_{\mu\nu}-\hat p_\mu\hat p_\nu$ and $E_{\mu\nu}=\varepsilon_{\mu\nu\rho}\hat p_\rho$, so $E^2=-P$. The leading kernel and propagator are
\begin{align}\label{eq:resummed_kernel}
 K_{\mu\nu}(p)&=\frac{N_{\rm f}|p|}{16}P_{\mu\nu}
              -\frac{k|p|}{2\pi}E_{\mu\nu},\\
 D_{\mu\nu}(p)&=\frac{16}{N_{\rm f}|p|}
  \frac{P_{\mu\nu}+\widehat\lambda E_{\mu\nu}}{1+\widehat\lambda^2},
 \qquad \widehat\lambda=\frac{8\kappa}{\pi}.
 \label{eq:resummed_propagator}
\end{align}
Here $\widehat\lambda$ is built from the Abelian level in \eqref{eq:kappa}. Despite the hat, it is unrelated to the shifted level $\widehat k$ and to the planar coupling $\lambda$. The polarization $|p|/16$ per flavor is the same for a complex scalar and a two-component fermion.

Inverting the kernel gives the leading topological-current coefficient,
\begin{equation}\label{eq:CJ_quad}
C_J^{\rm top}
 =\frac{64}{\pi^2}\frac{C_J^{\rm free}}{N_{\rm f}(1+\widehat\lambda^2)}
 +\bigO(N_{\rm f}^{-2})
 =\frac{1}{8\pi^2N_{\rm f}}\frac{1}{\kappa^2+\pi^2/64}
 +\bigO(N_{\rm f}^{-2}).
\end{equation}
With $\langle j_\mu(p)j_\nu(-p)\rangle=\frac{|p|}{2\pi}(\tau_2P_{\mu\nu}-\tau_1E_{\mu\nu})$ for the matter current $j_\mu$ and $\tau=\tau_1+i\tau_2$, gauging the quadratic response is the Gaussian $ST^k$ transformation $\tau\mapsto-1/(\tau+k)$, which gives $\langle J_{\rm top}J_{\rm top}\rangle$~\cite{Witten:2003ya}. For $N_{\rm f}$ free complex scalars or Dirac fermions, $\tau_2=N_{\rm f}\pi/8$. For scalars, $\tau_1=0$. For fermions, the parity-symmetric level $k^\psi$ already includes the half-integer contact term of the massless fermions, whose integer part is scheme dependent. Setting $\tau_1=0$ reproduces \eqref{eq:CJ_quad}. Beyond large $N_{\rm f}$, higher connected current correlators also contribute after gauging. For one critical scalar, replacing the free response by $C_J^{\mathrm O(2)}=hC_J^{\rm free}$, with $h=0.904395(28)$~\cite{Chester:2019ifh}, sets $\tau_2=\pi h/8$ and gives the Gaussian-response estimate $C_J^{\rm top}/C_J^{\rm free}\simeq h/[(k^\phi)^2+\pi^2h^2/64]$.

\subsubsection{Scalar dimensions}
Write the leading anomalous dimension as $\gamma(\widehat\lambda)/N_{\rm f}$. There are two gauge contributions. The self-energy and vertex diagrams contain one resummed propagator. Its parity-odd part cannot contribute to a scalar dimension, so
\begin{equation}\label{eq:single_channel}
\gamma^{\rm single}(\widehat\lambda)
 =\frac{\gamma^{\rm single}(0)}{1+\widehat\lambda^2}.
\end{equation}
For a flavor singlet there is also a diagram in which each operator insertion sits on its own closed matter loop and the two loops are connected by two photons, usually called the Aslamazov--Larkin diagram. In the logarithmic region the photon momenta are opposite. The transverse operator--current--current vertex is proportional to $P$ or $E$, and contracting the two propagators gives
\begin{equation}\label{eq:AL_channel}
\gamma^{\rm AL}(\widehat\lambda)
 =\gamma^{\rm AL}(0)\frac{1-\widehat\lambda^2}{(1+\widehat\lambda^2)^2}.
\end{equation}
For the regular-fermion bilinear and the tricritical-boson bilinear, the two coefficients are $\gamma^{\rm single}(0)=-64/(3\pi^2)$ and $\gamma^{\rm AL}(0)=64/\pi^2$~\cite{Chester:2016ref,DiPietro:2023zqn}. This gives the large-flavor dimensions~\cite{Chen:1993cd,Hui:2017pwe,DiPietro:2023zqn},
\begin{align}\label{eq:Delta_psibarpsi}
 \Delta_{\bar\psi\psi}
 &=2+\frac{128}{3\pi^2N_{\rm f}^{\psi}}
   \frac{1-2\widehat\lambda^2}{(1+\widehat\lambda^2)^2}
   +\bigO((N_{\rm f}^{\psi})^{-2}),\\
 \Delta_{\phi^\dagger\phi}^{\rm triB}
 &=1+\frac{128}{3\pi^2N_{\rm f}^{\phi}}
   \frac{1-2\widehat\lambda^2}{(1+\widehat\lambda^2)^2}
   +\bigO((N_{\rm f}^{\phi})^{-2}).\label{eq:Delta_triB}
\end{align}
For the fermionic flavor-adjoint bilinear, the closed-loop insertion vanishes because $\operatorname{tr}t^a=0$, leaving
\begin{equation}\label{eq:Delta_adjoint}
\Delta_{\bar\psi t^a\psi}
 =2-\frac{64}{3\pi^2N_{\rm f}^{\psi}(1+\widehat\lambda^2)}
   +\bigO((N_{\rm f}^{\psi})^{-2}).
\end{equation}

In the critical bosonic theory, a Hubbard--Stratonovich field $\sigma_B$ replaces $\phi^\dagger\phi$. Its propagator inverts the bilinear two-point function at leading order, reversing the gauge contribution to the anomalous dimension. Including the ungauged $\mathrm O(2N_{\rm f}^{\phi})$ contribution gives
\begin{equation}\label{eq:Delta_critB}
\Delta_{\sigma_B}^{\rm critB}
 =2-\frac{16}{3\pi^2N_{\rm f}^{\phi}}
   -\frac{128}{3\pi^2N_{\rm f}^{\phi}}
     \frac{1-2\widehat\lambda^2}{(1+\widehat\lambda^2)^2}
   +\bigO((N_{\rm f}^{\phi})^{-2}).
\end{equation}
At $\kappa=0$ this is $2-48/(\pi^2N_{\rm f}^{\phi})$, while gauge decoupling gives $2-16/(3\pi^2N_{\rm f}^{\phi})$. The Gross--Neveu QED singlet has the same leading anomalous dimension as \eqref{eq:Delta_critB}, with classical dimension one and $N_{\rm f}^{\phi}$ replaced by $N_{\rm f}^{\psi}$~\cite{DiPietro:2023zqn}. The tricritical and Gross--Neveu formulas describe stable CFTs only where the marginal scalar interaction has a fixed point with a stable vacuum. Any extrapolation in $\kappa$ must respect this restriction.

Using
\begin{equation}\label{eq:lambdahat_to_kappa}
\frac{1-2\widehat\lambda^2}{(1+\widehat\lambda^2)^2}
 =\pi^2\frac{\pi^2-128\kappa^2}{(\pi^2+64\kappa^2)^2},
\end{equation}
the singlet dimensions agree with eqs.~(14), (19), (27), and (29) of~\cite{DiPietro:2023zqn}. The regular-fermion result also agrees with~\cite{Hui:2017pwe}, which corrects the closed-loop contribution in~\cite{Gurucharan:2014cva}. Keeping the full $\kappa$ dependence does not remove the corrections at higher orders in $1/N_{\rm f}$.

\subsubsection{Central charges and collider data at zero level}\label{sec:central_charges}
At $\kappa=0$, the first corrections to the flavor-current and stress-tensor coefficients are known~\cite{Giombi:2016fct,Guo:2026cjw}. With traceless flavor generators normalized by $\operatorname{tr}(t^at^b)=\delta^{ab}$, write
\begin{equation}\label{eq:CJT_QED_d3}
\begin{aligned}
 C_J^{\rm flavor}&=C_J^{\rm free}\left(1+\frac{c_J}{N_{\rm f}}+\bigO(N_{\rm f}^{-2})\right),\\
 C_T&=N_{\rm f}C_T^{\rm free}\left(1+\frac{c_T^{(1)}}{N_{\rm f}}+\bigO(N_{\rm f}^{-2})\right).
\end{aligned}
\end{equation}
The coefficients are
\begin{center}
\begin{tabular}{lcc}
\toprule
Theory & $c_J$ & $c_T^{(1)}$\\
\midrule
Regular QED$_3$ & $\frac{368}{9\pi^2}-4$ & $\frac{2096}{45\pi^2}-4$\\[3pt]
QED$_3$--GNY & $\frac{112}{3\pi^2}-4$ & $\frac{2116}{45\pi^2}-4$\\[3pt]
Critical scalar QED$_3$ & $\frac{208}{3\pi^2}-4$ & $\frac{2476}{45\pi^2}-4$\\
\bottomrule
\end{tabular}
\end{center}
Here QED$_3$--GNY denotes the Gross--Neveu--Yukawa theory with one real scalar coupled to the flavor-singlet fermion bilinear. For regular QED$_3$, the two-point coefficient of the topological current \eqref{eq:top_current} is instead
\begin{equation}\label{eq:CJtop_QED_d3}
C_J^{\rm top}
 =\frac{8}{\pi^4N_{\rm f}^{\psi}}
  \left[1-\frac{1}{N_{\rm f}^{\psi}}\left(\frac{368}{9\pi^2}-4\right)
  +\bigO((N_{\rm f}^{\psi})^{-2})\right].
\end{equation}
Its leading term agrees with \eqref{eq:CJ_quad} at $\kappa=0$. The two-point coefficients fix the Ward normalizations but do not determine how much of each parity-even structure appears in $\langle JJT\rangle$ or $\langle TTT\rangle$. These ratios were computed at first subleading order in the inverse flavor number in~\cite{Guo:2026pbo}. Table~\ref{tab:qed_zero_collider} gives their results in our conventions, $p_+=-12\gamma$ and $p_+^T=t_4/4$. Parity sets $p_-=p_-^T=0$ in all three theories.

\begin{table}[tp]
\centering
\begin{tabular}{@{}lccc@{}}
\toprule
Theory & $p_+^{\rm flavor}$ & $p_+^{\rm top}$ & $p_+^T$ \\
\midrule
Regular QED$_3$         & $-1+2.84481/N$ & $+1-2.84481/N$ & $-1+7.22202/N$ \\
QED$_3$--GNY            & $-1+3.21437/N$ & $+1-4.79383/N$ & $-1+7.58626/N$ \\
Critical scalar QED$_3$ & $+1-4.02494/N$ & $-1+2.36212/N$ & $+1-5.15455/N$ \\
\bottomrule
\end{tabular}
\caption{Collider coordinates at zero Chern--Simons level, through order $1/N$, from~\cite{Guo:2026pbo}. Here $N$ counts two-component Dirac flavors in the first two rows and complex scalar flavors in the third. The coefficients are rounded; the omitted terms are of order $N^{-2}$.}
\label{tab:qed_zero_collider}
\end{table}

In regular QED$_3$ the flavor and topological currents approach opposite ends of the diameter, but their distances from the boundary agree to this order:
\[
 1-|p_+^X|
 =\frac{1}{N}\left(\frac{608}{9\pi^2}-4\right)+\bigO(N^{-2}),\qquad X=\mathrm{flavor},\mathrm{top}.
\]
The curl in the topological current rotates its leading polarization by $\pi/2$, interchanging the scalar and fermion flux profiles. In regular QED$_3$ the same four-fermion integral then controls the first inward shift for both currents~\cite{Guo:2026pbo}. The equality fails in the other two theories: the auxiliary scalar contributes an induced photon--scalar vertex in the topological channel that is absent for a traceless flavor source~\cite{Guo:2026pbo}. These expansions are controlled only at large $N$. For example, setting $N=2$ in the first row gives $p_+^T\simeq2.61$, outside the collider interval.

At nonzero $\kappa$, one can already determine the leading topological-current trajectory for regular fermions. At infinite flavor number the proper current vertex has the free-fermion coordinates $(-1,0)$. The external photon lines rotate this polarization according to \eqref{eq:current_external_rotation}, with $s=-\pi/(8\kappa)$ from \eqref{eq:resummed_kernel}. Thus
\[
 (p_+^{\rm top},p_-^{\rm top})\big|_{N\to\infty}
 =\left(\frac{\pi^2-64\kappa^2}{\pi^2+64\kappa^2},
         \frac{16\pi\kappa}{\pi^2+64\kappa^2}\right).
\]
This point lies on the circle and tends to $(+1,0)$ as $\kappa\to0$, as in Table~\ref{tab:qed_zero_collider}. At large $|\kappa|$ its odd coordinate is $\pi/(4\kappa)+\bigO(\kappa^{-3})$, in agreement with the leading flavor power in \eqref{eq:current_cubic_flavors}. The first correction to this trajectory at general $\kappa$ is not fixed by either limit.

\subsection{Fixed flavor number at large level}\label{sec:fixed_flavor}
For fixed $N_{\rm f}^{\psi}$ and large $|k^\psi|$, the coupling $g=2\pi/k^\psi$ gives a perturbative expansion about free Dirac fermions. The Lorentzian gauge equation of motion is $k^\psi J_{\rm top}=-j$, where $j$ is the gauged matter current. At separated points this relates the two-current correlators by a factor $1/(k^\psi)^2$. In particular, for one fermion,
\begin{equation}\label{eq:top_largek}
\begin{aligned}
\frac{C_J^{\rm top}}{C_J^{\rm free}}
 &=\frac{1}{(k^\psi)^2}+\frac{j_4}{(k^\psi)^4}
   +\bigO((k^\psi)^{-6}),\\
 j_4&=\frac{121}{36}-\frac{45\pi^2}{64}.
\end{aligned}
\end{equation}
The next term follows from the current two-point calculation in Appendix~\ref{app:cubic_current}. The normalized $\langle JJT\rangle$ coefficients are the same for $J_{\rm top}$ and $j$ in the gauged theory. For a critical scalar the analogous leading coefficient is $C_J^{\mathrm O(2)}$, and perturbation theory requires correlators of the interacting Wilson--Fisher CFT.

An expansion about a free scalar also requires tuning the sextic coupling. Gauge fluctuations generate this interaction, whose leading beta function for one charge-one complex scalar has no real weak-coupling zero~\cite{Alves:1999hw,deAlbuquerque:2000ec}. A sextic coupling of order $(k^\phi)^{-2}$ runs at order $(k^\phi)^{-4}$. Thus the scalar calculation below determines the gauge contribution to the anomalous dimension, without establishing a conformal branch near the free scalar. The critical scalar in the bosonization dualities instead approaches the interacting Wilson--Fisher theory.

\subsubsection{Scalar bilinears}\label{sec:lowest_singlet_scalar}
The first anomalous dimensions arise at two loops, as in the weak-coupling calculation of~\cite{Chen:1993cd}. Extracting the mass and wavefunction logarithms as in Appendix~\ref{app:twoloop} gives
\begin{equation}\label{eq:twoloop_F}
\Delta_{\bar\psi\psi}
 =2-\frac{4(N_{\rm f}^{\psi}+1)}{3(k^\psi)^2}+\bigO((k^\psi)^{-4}),
\end{equation}
and the gauge contribution to the scalar bilinear is
\begin{equation}\label{eq:twoloop_B}
\gamma^{\rm gauge}_{\phi^\dagger\phi}
 =-\frac{4(N_{\rm f}^{\phi}+1)}{3(k^\phi)^2}+\bigO((k^\phi)^{-4}).
\end{equation}
At one flavor, Alves et al.~\cite{Alves:1999hw} obtained the same scalar coefficient $-8/3$, revising the earlier value $-13/6$ of Chen and Li~\cite{ChenLi:1993}. Table~\ref{tab:twoloop_channels} separates the contributions of the four diagram classes.
\begin{table}[tp]
 \centering\small
 \renewcommand{\arraystretch}{1.2}
 \begin{tabular}{llllc}
 \toprule
 Channel & Fermion diagram & Scalar diagram & Weight & $k^2\delta\gamma$/weight\\
 \midrule
 Vacuum polarization & F1 & B1 & $N_{\rm f}$ & $-1/3$\\
 Mass inside the loop & F2 & B2 & $N_{\rm f}$ & $-1$\\
 No closed matter loop & F3 & B3 & $1$ & $-2/3$\\
 No closed matter loop & F4 & B4 & $1$ & $-2/3$\\
 \bottomrule
 \end{tabular}
 \caption{Gauge contributions to the bilinear anomalous dimensions from the diagrams in Figures~\ref{fig:fermion2L} and~\ref{fig:boson2L}. The last two rows are evaluated in Landau gauge, and their sum is gauge independent.}
 \label{tab:twoloop_channels}
\end{table}
The mass insertion in a closed loop is absent for a flavor-adjoint operator, giving
\begin{equation}\label{eq:twoloop_adjoint}
\begin{aligned}
\Delta_{\bar\psi t^a\psi}
 &=2-\frac{N_{\rm f}^{\psi}+4}{3(k^\psi)^2}+\bigO((k^\psi)^{-4}),\\
 \gamma^{\rm gauge}_{\phi^\dagger t^a\phi}
 &=-\frac{N_{\rm f}^{\phi}+4}{3(k^\phi)^2}+\bigO((k^\phi)^{-4}).
\end{aligned}
\end{equation}

There is an overlap with the large-flavor expansion when $1\ll N_{\rm f}\ll|k|$. Expanding \eqref{eq:Delta_psibarpsi} and \eqref{eq:Delta_triB} in this regime gives
\begin{equation}\label{eq:largek_scalars}
\gamma^{\rm leading\ flavor}
 =-\frac{4N_{\rm f}}{3k^2}
  +\frac{5\pi^2N_{\rm f}^3}{96k^4}+\cdots.
\end{equation}
The single-propagator and closed-loop channels contribute $-N_{\rm f}/(3k^2)$ and $-N_{\rm f}/k^2$, respectively, reproducing the first two rows of Table~\ref{tab:twoloop_channels}. The flavor-independent contribution is equally large at $N_{\rm f}^{\psi}=1$, where
\begin{equation}\label{eq:fermion_singlet}
\Delta_S=2-\frac{8}{3(k^\psi)^2}+\frac{d_4}{(k^\psi)^4}
 +\bigO((k^\psi)^{-6}),\qquad S=\bar\psi\psi.
\end{equation}
The four-loop calculation in Appendix~\ref{app:fermion_fourloop} gives
\begin{equation}\label{eq:d4_exact}
 d_4=\frac{1079\pi^2}{288}-\frac{104}{9}=25.42119148\ldots.
\end{equation}
This uses the parity-symmetric level $k^\psi$, for which the massive phases have levels $k^\psi\pm1/2$. The result includes the subleading flavor powers absent from \eqref{eq:largek_scalars}; retaining only its leading-flavor term would not determine $d_4$ at one flavor.\footnote{At one flavor, the $(k^\psi)^{-2}$ coefficient in \eqref{eq:fermion_singlet} differs from $-17/6$ in~\cite{ChenLi:1993,Chen:1993cd}. Appendix~\ref{app:fermion} compares the mass and wavefunction logarithms.}

\subsubsection{Collider coordinates}\label{sec:collider_coordinates}
For fermionic matter, the gauge field couples linearly to the current $j$, with no seagull term, and can be integrated out. In the Euclidean conventions of Appendix~\ref{app:twoloop}, this gives
\begin{equation}\label{eq:bilocal_V}
\begin{aligned}
 S_{\rm eff}&=S_0+gV,\\
 V&=\frac12\int\frac{d^3p}{(2\pi)^3}
 j_\alpha(-p)d_{\alpha\beta}(p)j_\beta(p),&
 d_{\alpha\beta}(p)&=\frac{\varepsilon_{\alpha\beta\rho}p_\rho}{p^2}.
\end{aligned}
\end{equation}
The energy matrix can then be evaluated by summing over two- and four-particle intermediate states. Appendix~\ref{app:fixedflavor} gives the amplitudes and the phase-space integral. For one Dirac fermion the result is
\begin{equation}\label{(p+, p-)_Dirac}
\begin{aligned}
 p_-&=\frac{b}{k^\psi}+\frac{b_3}{(k^\psi)^3}
       +\bigO((k^\psi)^{-5}),& b&=\frac{5\pi}{4},\\
 p_+&=-1+\frac{a}{(k^\psi)^2}+\frac{a_4}{(k^\psi)^4}+\bigO((k^\psi)^{-6}),&
 a&=\frac{58}{9}+\frac{5\pi^2}{32},\\
 b_3&=\frac{\pi(11325\pi^2-127792)}{2304},&
 r&=\frac{58}{9}-\frac{5\pi^2}{8}.
\end{aligned}
\end{equation}
The two-particle amplitude polarized along the detector vanishes in the free theory. At order $g$ it receives a vertex contribution $t_{\rm vertex}=1/4$ and an Abelian current-bubble contribution $t_{\rm bubble}=1/16$, both in units of $g$ times the free transverse amplitude (Appendix~\ref{app:fixedflavor}). Their sum gives $p_-=2g(t_{\rm vertex}+t_{\rm bubble})+\bigO(g^3)$. The square of this amplitude contributes $b^2/2$ to $a$. The remaining term $r$ is a positive four-particle phase-space integral. Hence
\begin{equation}\label{tangential_point}
1-p_+^2-p_-^2=\frac{2r}{(k^\psi)^2}+\bigO((k^\psi)^{-4}),
\end{equation}
so the theory leaves the free-fermion point tangentially and enters the disk. The rank-one substitution in the planar formula would instead give $b=\pi$ and zero leading radial deficit.

The cubic coefficient is $b_3=-21.84215494\ldots$. Appendix~\ref{app:cubic_current} obtains it from the current OPE, including the evanescent kinetic counterterms, finite state normalization, and current-bubble dressing. Extending the calculation to four loops (Appendix~\ref{app:quartic_current}) gives
\begin{equation}\label{eq:a4_exact}
\begin{aligned}
 a_4={}&\frac{1597207\pi^4}{30720}-\frac{5735665\pi^2}{13824}
 +\frac{515\pi^2\ln2}{8}-\frac{81\ln^42}{2}
 -972\operatorname{Li}_4\!\left(\tfrac12\right)\\
 &-\frac{10815\zeta_3}{16}-\frac{1466347}{5184}
 -\frac{1109M_{21}^{(1)}}{2048}
 =-55.76439182\ldots,
\end{aligned}
\end{equation}
where $M_{21}^{(1)}=-262.19909841\ldots$, the $\bigO(\epsilon)$ coefficient of the four-loop ratio $M_{21}/M_{01}$ at $d=3-2\epsilon$, is known only numerically~\cite{Lee:2015eva}.

\subsubsection{Stress-tensor data}\label{sec:stress-tensor normalization}\label{sec:stress_collider}
For one Dirac fermion, the stress-tensor two-point function gives
\begin{equation}\label{q_T,c_T}
\begin{aligned}
q_T(k^\psi)\equiv\frac{C_T}{C_T^{\rm free}}
 &=1+\frac{c_T}{(k^\psi)^2}+\bigO((k^\psi)^{-4}),\\
 c_T&=\frac{949}{180}-\frac{9\pi^2}{16}=-0.27943025\ldots.
\end{aligned}
\end{equation}
Appendix~\ref{app:TT_setup} gives the three-loop calculation, including the gauge-field terms in the covariant stress tensor, the evanescent kinetic counterterm, and the finite normalization fixed by the stress-tensor Ward identity. Both one- and two-fermion-loop contractions contribute. The negative coefficient gives $C_T<C_T^{\rm free}$ at sufficiently large $|k^\psi|$, consistent with the Wilson--Fisher endpoint.

The stress-tensor collider coordinates of the same theory have the expansion
\begin{equation}\label{eq:T_trajectory}
\begin{aligned}
 p_-^T&=\frac{\pi}{k^\psi}+\bigO((k^\psi)^{-3}),\\
 p_+^T&=-1+\frac{a_T}{(k^\psi)^2}+\bigO((k^\psi)^{-4}),&
 a_T&=\frac{1576}{45}-3\pi^2.
\end{aligned}
\end{equation}
As in the current calculation, the square of the two-particle correction contributes $\pi^2/2$ to $a_T$. The four-particle cut gives
\begin{equation}\label{eq:T_deficit}
\begin{aligned}
r_T&=a_T-\frac{\pi^2}{2}
     =\frac{1576}{45}-\frac{7\pi^2}{2}=0.47860681\ldots,\\
 1-(p_+^T)^2-(p_-^T)^2&=\frac{2r_T}{(k^\psi)^2}+\bigO((k^\psi)^{-4}).
\end{aligned}
\end{equation}
The smaller eigenvalue of $M_T$ in \eqref{eq:T_collider} is $r_T/(k^\psi)^2+\bigO((k^\psi)^{-4})$. Appendix~\ref{app:stress_cuts} gives the cut representation, including the gauge-field terms in the stress tensor.

The scalar $S=\bar\psi\psi$ and the spin-four bilinear both appear in $T\times T$. The latter has
\begin{equation}\label{eq:spin_four_dimension}
\Delta_4=5+\frac{8}{21(k^\psi)^2}+\bigO((k^\psi)^{-4}),\qquad
 \Delta_4-5=\frac{2-\Delta_S}{7}+\bigO((k^\psi)^{-4}).
\end{equation}
The coefficient follows from the finite-rank weak-coupling result in~\cite{Giombi:2016zwa}: at rank one its spin-four entry is $12/35+4/105=8/21$. The second relation uses \eqref{eq:fermion_singlet}.

For unit-normalized operators, write $\langle\widehat T\widehat T\widehat S\rangle=\lambda_{\rm o}\mathcal T_{\rm o}+\lambda_{\rm e}\mathcal T_{\rm e}$, with the tensor basis specified in Appendix~\ref{app:TTS_interference}. Choosing the sign of $S$ so that its free odd coupling is positive gives
\begin{equation}\label{eq:TTS_couplings}
\lambda_{\rm o}=\frac1{\sqrt2}+\bigO((k^\psi)^{-2}),\qquad
 \lambda_{\rm e}=\frac{4\sqrt2}{3k^\psi}+\bigO((k^\psi)^{-3}).
\end{equation}
Positivity of the stress--scalar energy matrix fixes the induced even coupling~\cite{Cordova:2017zej}: its two free-theory null states require the first-order stress--scalar interference to match $p_-^T$. Together with $C_T$ and $\Delta_S$, these data can be compared with stress-tensor and mixed current--stress-tensor bounds.

\subsection{Interpolation between the Dirac and Wilson--Fisher limits}\label{sec:Dirac_to_WF}
At $|k^\psi|=1/2$, the seed duality \eqref{eq:seed_dualities} identifies the topological current with the $\mathrm O(2)$ flavor current, with the same unit-charge normalization. Defining $q_J=C_J^{\rm top}/C_J^{\rm free}$, the endpoint data are
\begin{equation}\label{endpoint_data}
\begin{gathered}
 (p_+,p_-,\Delta_S,q_T,q_J)=(P,0,D,Q,h),\\
 P=0.9312(480),\qquad h=0.904395(28),\\
 D=1.51136(22),\qquad Q=0.944056(15).
\end{gathered}
\end{equation}
Here $P=-12\gamma$ by \eqref{eq:gamma_def}, with $\gamma=-0.0776(40)$ from the current--stress-tensor bootstrap with the stronger spectral assumptions of~\cite{Dommes:2026bzg}. An earlier determination used mixed scalar--current correlators~\cite{Reehorst:2019pzi}. An independent comparison comes from the $1/N$ expansion of the critical $\mathrm{O}(N)$ model \cite{Guo:2026bqg}. Evaluating their order-$1/N$ result at $N=2$ gives $p_{+} = -12\gamma\simeq0.9006$, within the bootstrap interval $P=0.9312\pm0.0480$ used here. The values of $D$, $Q$, and $h$ are from~\cite{Chester:2019ifh}, where the quoted uncertainties on $Q$ and $h$ are estimates. The other endpoint, $|k^\psi|\to\infty$, has $(p_+,p_-,\Delta_S,q_T,q_J)=(-1,0,2,1,0)$. The matter current approaches the free Dirac current, while the unit-monopole normalization gives $q_J\to0$ by \eqref{eq:top_largek}.

We construct Pad\'e approximants matching the large-level expansions and the Wilson--Fisher endpoint. With $x=1/[4(k^\psi)^2]$, the endpoints lie at $x=0,1$ and the physical levels at $x=1,1/9,1/25,\ldots$. For the collider coordinates, write
\begin{equation}\label{eq:radius-angle_parametrization}
p_+=-R(x)\cos\theta(x),\qquad
 p_-=\operatorname{sgn}(k^\psi)R(x)\sin\theta(x),
\end{equation}
with $0\leq R\leq1$ and $0\leq\theta\leq\pi$. The large-level results give
\begin{equation}\label{R^2_theta}
\begin{aligned}
R^2&=1-Bx+C_Rx^2+\bigO(x^3),
 &\theta&=2b\sqrt{x}\left[1-\frac{\nu+1}{3}x+\bigO(x^2)\right],\\
 \Delta_S&=2-Ax+16d_4x^2+\bigO(x^3),
 &q_T&=1+4c_Tx+\bigO(x^2),
\end{aligned}
\end{equation}
where $B=8r$, $C_R=16(a^2+2bb_3-2a_4)=60.25923781\ldots$, $A=32/3$, and
\begin{equation}\label{eq:shape_factor}
\nu=-1-12\left(\frac{b_3}{b}+r+\frac{b^2}{6}\right)
 =31.59089491\ldots.
\end{equation}
The endpoint displacements are
\begin{equation}
\delta_R=1-P^2,\qquad \delta_S=2-D,\qquad \delta_T=1-Q.
\end{equation}

\begin{figure}[tp]
 \centering
 \includegraphics[width=\textwidth]{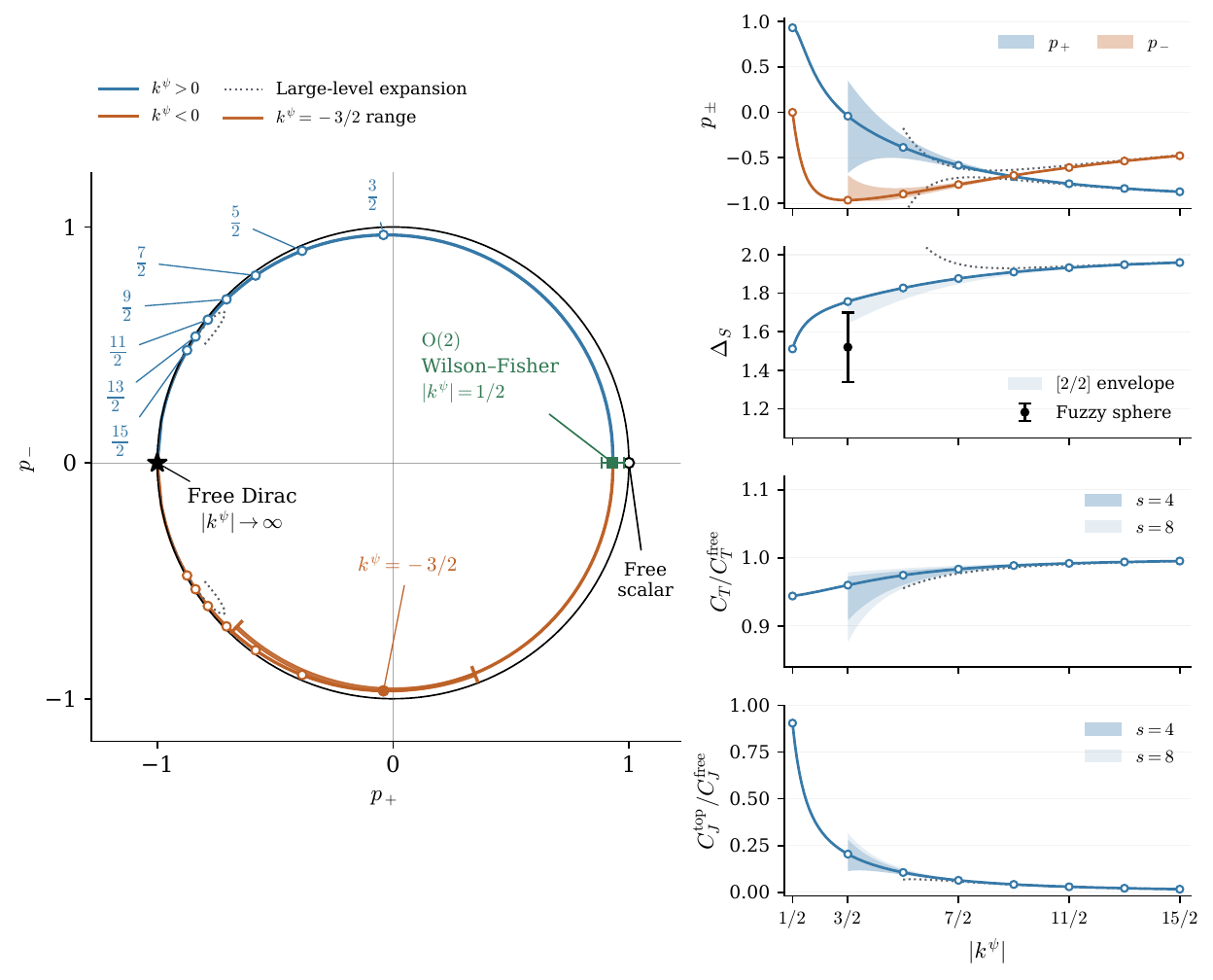}
 \caption{Pad\'e estimates \eqref{eq:endpoint_pade} and \eqref{eq:CJ_endpoint_pade} for $\mathrm U(1)_{k^\psi}$ coupled to one Dirac fermion, with the endpoint data held fixed. Open circles mark half-integer levels on the nominal curves, labeled on the $k^\psi>0$ branch. The right panels use $k^\psi<0$, with bands for $|k^\psi|\geq3/2$. For $q_T$ and $q_J$, the dark and light bands allow the first omitted coefficient to differ from its Pad\'e prediction by up to $s=4$ and $8$ times the last computed coefficient \eqref{eq:coefficient_variation}. For $p_\pm$, the bands use the $[2/2]$ envelope of $R$ and all values of $b_5$ for which the angular fits have no poles and $0\leq\theta\leq\pi$ on $[0,1]$. This gives the same band for $s=4$ and $8$. For $\Delta_S$, light shading shows the $[2/2]$ envelope \eqref{eq:scalar_pade_envelope}, and the $[2/1]$ and $[1/2]$ fits differ by less than the line thickness. The orange arc shows the joint range of $(p_+,p_-)$ at $k^\psi=-3/2$, with end caps at the extremes of $b_5$. Dotted curves are the large-level expansions with all computed coefficients. The star marks the free Dirac fermion, the Wilson--Fisher error bar the uncertainty in $P$~\cite{Dommes:2026bzg}, and the black point the fuzzy-sphere estimate~\cite{Zhou:2025rmv}.}
 \label{fig:u1k_models}
\end{figure}

The slope at $x=0$ and the endpoint values, including $\theta(1)=\pi$, fix $[1/1]$ approximants for $\theta/\sqrt{x}$ and $q_T$. The squared radius and the scalar dimension have additional curvatures fixed by $a_4$ and $d_4$, which determine $[2/1]$ approximants. The resulting estimates are
\begin{equation}\label{eq:endpoint_pade}
\begin{aligned}
R_{\rm P}^2(x)&=1-\delta_Rx-
 \frac{(B-\delta_R)x(1-x)}{1+\lambda_Rx},
 &\theta_{\rm P}(x)&=2b\sqrt{x}\,
 \frac{1+(2\nu-7)x/9}{1+(5\nu-4)x/9},\\
 \Delta_{S,\rm P}(x)&=2-\delta_Sx-
 \frac{(A-\delta_S)x(1-x)}{1+\lambda_Sx},
 &q_{T,\rm P}(x)&=1+\frac{4c_Tx}{1+\lambda_Tx},
\end{aligned}
\end{equation}
where
\begin{equation}\label{eq:scalar_pade_parameter}
\begin{aligned}
 \lambda_R&=\frac{C_R}{B-\delta_R}-1=28.04525791\ldots,\\
 \lambda_S&=\frac{16d_4}{A-\delta_S}-1=38.96246788\ldots,\\
 \lambda_T&=-1-\frac{4c_T}{\delta_T}=18.97928309\ldots.
\end{aligned}
\end{equation}
These approximants are regular on $[0,1]$ and give the curves in Figure~\ref{fig:u1k_models}.

For the topological current, \eqref{eq:top_largek} gives $q_J=4x+16j_4x^2+\bigO(x^3)$. Together with $q_J(1)=h$, this fixes the $[2/1]$ approximant
\begin{equation}\label{eq:CJ_endpoint_pade}
\begin{aligned}
q_{J,\rm P}(x)&=hx+(4-h)\frac{x(1-x)}{1+\eta_Jx},\\
 \eta_J&=-1-\frac{16j_4}{4-h}=17.49566457\ldots.
\end{aligned}
\end{equation}
It is regular on $[0,1]$ and even under $k^\psi\mapsto-k^\psi$.

For the scalar dimension, the $[1/2]$ fit provides a second estimate with the same perturbative and endpoint data. A broader comparison is the one-parameter $[2/2]$ family
\begin{equation}\label{eq:scalar_pade_family}
 \Delta_{S,t}(x)=2-
 \frac{Ax[1+(t-1)x]}
 {(1-x)(1+16d_4x/A)+tx[1+(A/\delta_S-1)x]},\qquad t>0.
\end{equation}
All these approximants match \eqref{eq:fermion_singlet} and $\Delta_S(1)=D$. The denominator is positive on $[0,1]$, and the family contains the $[2/1]$ and $[1/2]$ fits. Varying $t>0$ gives the envelope
\begin{equation}\label{eq:scalar_pade_envelope}
 2-\frac{Ax}{1+(A/\delta_S-1)x}
 <\Delta_{S,t}(x)<
 2-\frac{Ax}{1+(16d_4/A)x},\qquad 0<x<1.
\end{equation}
The lower and upper curves are the $t\to\infty$ and $t\to0^+$ limits, respectively. The first loses the fixed curvature at $x=0$, and the second is nonuniform at $x=1$. The envelope gives the range of this family of approximants. Replacing $(2-\Delta_S,A,\delta_S,16d_4)$ by $(1-R^2,B,\delta_R,C_R)$ in \eqref{eq:scalar_pade_family} gives the corresponding family for $R^2$. Its $[2/1]$ and $[1/2]$ members are admissible on $[0,1]$ for $a_4<-54.03$, which includes the computed value.

For the other observables, we estimate the effect of omitted terms by varying the next perturbative coefficient. We use the normalized quantities
\begin{equation}\label{eq:pade_sensitivity_variables}
H=\frac{\theta}{2b\sqrt{x}},\qquad
q_T,\qquad G=\frac{q_J}{x}.
\end{equation}
Parity under $k^\psi\mapsto-k^\psi$ fixes the first omitted powers. With the computed coefficients of Section~\ref{sec:fixed_flavor},
\begin{equation}\label{eq:next_weak_coefficients}
\begin{aligned}
p_+&=-1+\frac{a}{(k^\psi)^2}+\frac{a_4}{(k^\psi)^4}+\frac{a_6}{(k^\psi)^6}+\cdots,&
 a&=7.98657,\quad a_4=-55.7644,\\
p_-&=\frac{b}{k^\psi}+\frac{b_3}{(k^\psi)^3}+\frac{b_5}{(k^\psi)^5}+\cdots,&
 b&=3.92699,\quad b_3=-21.8422,\\
 \Delta_S&=2-\frac{8}{3(k^\psi)^2}+\frac{d_4}{(k^\psi)^4}+\frac{d_6}{(k^\psi)^6}+\cdots,&
 d_4&=25.4212,\\
 q_T&=1+\frac{c_T}{(k^\psi)^2}+\frac{c_{T,4}}{(k^\psi)^4}+\cdots,&
 c_T&=-0.279430,\\
 q_J&=\frac1{(k^\psi)^2}+\frac{j_4}{(k^\psi)^4}+\frac{j_6}{(k^\psi)^6}+\cdots,&
 j_4&=-3.57845.
\end{aligned}
\end{equation}
Let $c_{\rm next}^{\rm P}$ be the next coefficient predicted by the nominal Pad\'e, and let $c_{\rm last}$ be the last computed coefficient. We vary the unknown coefficients according to
\begin{equation}\label{eq:coefficient_variation}
 \bigl|c_{\rm next}-c_{\rm next}^{\rm P}\bigr|
 \leq s\,|c_{\rm last}|.
\end{equation}
The pairs $(c_{\rm next},c_{\rm last})$ are $(b_5,b_3)$, $(c_{T,4},c_T)$, and $(j_6,j_4)$. The known coefficients provide a check on the size of this variation. Omitting $b_3$ and $j_4$ from the input data gives lower-order Pad\'e predictions $-12.649$ and $-0.856$, respectively. The discrepancies, divided by the magnitude of the preceding coefficient, are $2.34$ and $2.72$. Omitting $d_4$ gives $d_4^{[1/1]}=13.8862$, with a normalized discrepancy of $4.33$. Omitting $a_4$ gives $a_4^{[1/1]}=-54.9585$, with a normalized discrepancy of $0.101$. We show ranges for $s=4$ and $s=8$ to illustrate the effect of changing the allowed coefficient variation. The smaller choice covers all discrepancies except that of $d_4$, and the larger covers all four. The radial and scalar fits keep the computed $a_4$ and $d_4$ fixed.

For each coefficient choice, we construct $[2/1]$ and $[1/2]$ approximants for $H$, $q_T$, and $G$. The value, slope, and $x^2$ coefficient at $x=0$, together with the value at $x=1$, fix each fit. A shift $\delta b_5$ changes the $x^2$ coefficient of $H$ by $16\delta b_5/b$. For $R^2$ we use the $[2/2]$ envelope with the computed $C_R$, and combine it with the range of $H$ to obtain $p_\pm$.

After canceling common factors, we discard fits with poles on $[0,1]$. We also require $0\leq R^2\leq1$, positive $q_T$ and $G$, and $0\leq\theta\leq\pi$ throughout the interval. At each level, the extrema of the remaining fits give the bands for $p_\pm$, $q_T$, and $q_J$ in Figure~\ref{fig:u1k_models}. The bands depend on the coefficient range in \eqref{eq:coefficient_variation} and the two rational forms. They have no statistical confidence level. For the scalar, light shading shows \eqref{eq:scalar_pade_envelope}. The $[2/1]$--$[1/2]$ spread is smaller than the line thickness in Figure~\ref{fig:u1k_models}. We hold the endpoint data fixed when constructing the bands. Since no physical levels lie between $1/2$ and $3/2$, we show the bands for $|k^\psi|\geq3/2$. For $H$, these conditions alone confine $b_5$ to a subset of both coefficient windows, so the $p_\pm$ bands do not depend on $s$. The collider plot gives the joint region at $k^\psi=-3/2$, where the radial envelope $0.954\leq R\leq0.969$ is narrow and the angular range set by $b_5$ dominates. This radial range uses the central value of $P$. Over $P=0.9312\pm0.048$, the edge of the envelope set by the endpoint value moves between $0.937$ and $0.982$ and crosses the other edge near $P=0.960$, so the uncertainty in $P$ affects the radius as much as the choice of approximant. The computed $a_4$ moves the nominal radius there from $0.954$ to $0.967$.

\subsection{The \texorpdfstring{$\mathrm U(1)_2$}{U(1)2} CFT}\label{sec:U12}
The dual pair \eqref{eq:U(1)2->U(1)-3/2} provides a comparison between these approximations and the fuzzy-sphere spectrum~\cite{Zhou:2025rmv}. It occurs at $k^\psi=-3/2$, or $x=1/9$. With central endpoint values, the Pad\'e approximants \eqref{eq:endpoint_pade} give
\begin{equation}\label{eq:U12_pade}
(p_+,p_-)\simeq(-0.041,-0.966),\qquad
 \Delta_S\simeq1.757,\qquad q_T\simeq0.960.
\end{equation}
The scalar $[1/2]$ fit gives $1.755$, close to the nominal $[2/1]$ value. Both lie above the quoted fuzzy-sphere interval $\Delta_S=1.52(18)$, although the broader $[2/2]$ model envelope overlaps it. This difference, $1.3$ times the quoted fuzzy-sphere uncertainty, tests the finite-level interpolation: neither the rational ansatz nor the truncated large-level series has a controlled error at $|k^\psi|=3/2$. Indeed, the truncated series is not useful at this level: its leading terms already give $(p_+,p_-)\simeq(2.550,-2.618)$, and adding the $k^{-4}$ terms gives $\Delta_S\simeq5.836$ and $p_+\simeq-8.466$. The leading large-flavor formulas give $\Delta_S\simeq1.50$ in the fermionic description and $1.76$ in the critical-boson description. At $|k^\psi|=1/2$, the fermionic formula gives about $0.59$, well below the Wilson--Fisher value $1.51136$.

\begin{table}[tp]
 \centering\small
 \renewcommand{\arraystretch}{1.3}
 \begin{tabular}{lcclc}
 \toprule
 Observable & Leading large-$|k|$ & Endpoint Pad\'e & Other extrapolations & Fuzzy sphere\\
 \midrule
 $\Delta_S$ & $0.815$ & $1.757$
 & \begin{tabular}[c]{@{}l@{}}$1.76,\ 1.50$ (LF)~\cite{DiPietro:2023zqn}\\$1.51,\ 1.84$ (SP)~\cite{Jain:2019fja}\end{tabular} & $1.52(18)$~\cite{Zhou:2025rmv}\\
 \addlinespace[3pt]
 $C_T/C_T^{\rm free}$ & $0.876$ & $0.960$ & $0.827$ (SP)~\cite{Aharony:2012nh} & ---\\
 \addlinespace[3pt]
 $C_J^{\rm top}/C_J^{\rm free}$ & $0.444$ & $0.204$
 & \begin{tabular}[c]{@{}l@{}}$0.219,\ 0.416$ (G)~\cite{Witten:2003ya,Chester:2019ifh}\\$0.207$ (SP)~\cite{Gur-Ari:2012lgt}\end{tabular} & ---\\
 \addlinespace[3pt]
 $p_+$ & $+2.550$ & $-0.041$ & $+1/2,\ -1/2$ (SP)~\cite{Chowdhury:2017vel} & ---\\
 $p_-$ & $-2.618$ & $-0.966$ & $-\sqrt3/2$ (SP)~\cite{Chowdhury:2017vel} & ---\\
 \bottomrule
 \end{tabular}
 \caption{Estimates for the $\mathrm U(1)_2$ CFT, at $k^\psi=-3/2$ in the fermionic description. The current row uses unit monopole charge, equivalent to flavor Cartan charges $\pm1/2$ for the matter fields in the dual $\mathrm{SU}(2)$ theories. The leading large-$|k|$ column retains only the first nonzero correction. The Pad\'e column uses \eqref{eq:endpoint_pade} and \eqref{eq:CJ_endpoint_pade} at central endpoint values, including the computed $a_4$ and $d_4$ in the radial and scalar fits. Model ranges are given in \eqref{eq:U12_pade_sensitivity}. LF, SP, and G denote our large-flavor, shifted planar, and Gaussian-response extrapolations of the cited formulas. The LF and SP parameters are given in Table~\ref{tab:duality_web_table}, except for the SP current entry, which uses the dual $\mathrm{SU}(2)$ descriptions in \eqref{eq:U12_CJ}. The Gaussian values are given in \eqref{eq:U12_CJ_gaussian}. Paired entries are listed as (scalar, fermion). The fuzzy-sphere result is from~\cite{Zhou:2025rmv}.}
 \label{tab:U12}
\end{table}

The leading large-level term gives $q_T\simeq0.876$, compared with the Pad\'e estimate $0.960$. The shifted planar prescription gives
\begin{equation}\label{eq:U12_CT}
\frac{C_T}{C_T^{\rm free}}\bigg|_{\rm planar\ extrap.}
 =\frac{3\sqrt3}{2\pi}\simeq0.827.
\end{equation}
It also gives the collider points $(1/2,-\sqrt3/2)$ and $(-1/2,-\sqrt3/2)$ and, from $\Delta_{\rm QF}$ in \eqref{eq:QB_QF}, $\Delta_S\simeq1.51$ and $1.84$ in the scalar and fermion descriptions. The differences between these predictions reflect finite-rank corrections.

For the topological current, \eqref{eq:CJ_endpoint_pade} gives
\begin{equation}\label{eq:U12_CJ_pade}
q_{J,\rm P}(1/9)=\frac{h}{9}+\frac{8(4-h)}{9(9+\eta_J)}\simeq0.204,
\end{equation}
compared with the leading large-level term $4/9$. The Gaussian-response prescription of Section~\ref{sec:multiple_flavors}~\cite{Witten:2003ya} gives
\begin{equation}\label{eq:U12_CJ_gaussian}
q_J^{\rm G,\phi}=\frac{h}{4+\pi^2h^2/64}\simeq0.219,\qquad
q_J^{\rm G,\psi}=\frac{1}{9/4+\pi^2/64}\simeq0.416,
\end{equation}
using the Wilson--Fisher scalar response $h$ from~\cite{Chester:2019ifh} and the free-fermion response, respectively.

At this level, the scalar envelope \eqref{eq:scalar_pade_envelope} has limiting values $1.6424$ and $1.7737$. Combining its rounded range with the radial envelope and the $s=4$ variations for the other observables gives
\begin{equation}\label{eq:U12_pade_sensitivity}
\begin{gathered}
 p_+\in[-0.669,0.349],\qquad p_-\in[-0.969,-0.690],\\
 \Delta_S\in[1.642,1.774],\qquad q_T\in[0.908,0.973],\qquad
 q_J\in[0.113,0.283].
\end{gathered}
\end{equation}
The collider intervals are projections of the joint region in Figure~\ref{fig:u1k_models}.

The dualities identify $J_{\rm top}$ with a Cartan current $J^3$ of the $\mathrm{SO}(3)$ flavor symmetry in either $\mathrm{SU}(2)$ description~\cite{Benini:2017dus}. In the unit-monopole normalization, the matter doublet has Cartan charges $\pm1/2$, giving $C_J^{\rm top}=C_J^{\rm baryon}/4$.
\begin{samepage}%
In the scalar and fermion $\mathrm{SU}(2)$ descriptions, the shifted levels are $\widehat k=3$ and $-3$, respectively, so with $N=2$ one has $|\lambda|=2/3$. Equation~\eqref{eq:CJ_planar} then gives
\begin{equation}\label{eq:U12_CJ}
\frac{C_J^{\rm top}}{C_J^{\rm free}}\bigg|_{\rm planar\ extrap.}
 =\frac14\,\frac{2\sin(2\pi/3)}{2\pi/3} =\frac{3\sqrt3}{8\pi}\simeq0.207.
\end{equation}
\end{samepage}%
Table~\ref{tab:U12} summarizes the estimates.

The fuzzy-sphere study also places the next scalar singlet near $3.7$ and the next spin-two singlet near $4.5$. The charge-two scalar and spin-two operators, in $\mathrm{SO}(3)$ quintuplets, lie near $5.1$ and $5.3$. These estimates suggest spectral gaps for a bootstrap study of this CFT. For a single Cartan-current correlator, the gaps must account for all flavor representations in $J^3\times J^3$. Measurements of $C_T$, $C_J^{\rm top}$, or the collider coordinates would allow direct tests of Table~\ref{tab:U12}. Section~\ref{sec:pade_bounds} compares the Pad\'e estimates with the bootstrap bounds.

\FloatBarrier
\allowdisplaybreaks[0]
\section{Numerical results}\label{sec:numerics}

We first review the numerical bootstrap formulation used in our searches. Two definitions will be useful:
\begin{itemize}
\item A \emph{crossing equation} is a sum rule obtained from an independent component of four-point crossing. We index these equations by $I$ and use the combined index $\bfI=(I,m,n)$ to include the action of $\partial_z^m\partial_{\bar z}^n$, evaluated at $z=\bar z=1/2$.
\item A \emph{channel} is an irreducible representation of $\Spin(d) \times G$, where $G$ is the global symmetry group of the CFT. We index channels by $\rho$. For our Abelian $JJJJ$ system, $J$ transforms in the trivial representation of $G$, so the exchanged channels are labeled by the spin $\ell$.
\end{itemize}
Given crossing matrices $V_\rho^\bfI$, whose entries are linear combinations of conformal-block derivatives, and a set of allowed dimensions $S_\rho$ in each channel, we seek a spectrum consistent with these assumptions that satisfies
\begin{equation}
  \sum_\rho\sum_{\cO:\,\Delta_\cO\in S_\rho}
  \vec\lambda_\cO^{\ \top}V_\rho^\bfI(\Delta_\cO)\vec\lambda_\cO=0
  \qquad\text{for all }\bfI.
\end{equation}
The components of the OPE coefficient vector $\vec\lambda_\cO$ run over the allowed three-point tensor structures for the exchanged representation $\rho$. We may also be interested in extremizing an objective $c$ that is quadratic in these coefficients.

The spectrum generally contains infinitely many operators, so a direct search over their dimensions and OPE coefficients is not practical. To formulate the problem in terms of positive matrices, we introduce
\begin{equation}
  \begin{split}
    P_\cO &= \vec\lambda_\cO\,\vec\lambda_\cO^{\ \top},\\
    P_\rho(\Delta) &= \sum_{\cO:\,\Delta_\cO\in S_\rho} \delta(\Delta - \Delta_\cO)
  \;\vec\lambda_\cO\,\vec\lambda_\cO^{\ \top},
  \end{split}
\end{equation}
and rewrite crossing as
\begin{equation}
  \forall \bfI,\quad\sum_\rho \int_{S_\rho} d\Delta\; \tr \left[ V^\bfI_\rho(\Delta) P_\rho(\Delta) \right] = 0.
\end{equation}
Here $P_\rho(\Delta)$ is a matrix-valued measure. Its weight at each dimension is positive semidefinite, with rank at most equal to the operator degeneracy. Allowing general positive measures gives a convex relaxation of the spectral problem.

Fixing the identity weight to $P_{\mathbf1}=1$ gives the primal semidefinite program (SDP):\footnote{The continuous range of $\Delta$ makes this a semi-infinite program. Rational approximations to the conformal blocks, with a strictly positive prefactor removed, reduce the dual positivity conditions to a finite SDP after a spin cutoff is imposed. See~\cite{Kos:2014bka} and~\cite{Poland:2018epd}.}
\begin{equation}
  \begin{aligned}
    \max_{P_\rho(\Delta)}
    \quad & \sum_\rho \int_{S_\rho} d\Delta\; \tr \left[ c_\rho(\Delta) P_\rho(\Delta) \right] \\
    \text{subject to}
    \quad & \forall \bfI,\quad\sum_\rho \int_{S_\rho} d\Delta\; \tr \left[ V^\bfI_\rho(\Delta) P_\rho(\Delta) \right] = 0, \\
    \quad & P_\rho(\Delta) \succeq 0, \quad P_{\mathbf 1}=1.
  \end{aligned}
\end{equation}
In practice, we consider feasibility problems, where $c=0$ and we ask whether a solution exists, and OPE maximization problems, where $c$ selects the squared OPE coefficient to be maximized and vanishes for the other operators. In either case, requiring an isolated operator to be nondegenerate imposes a rank-one condition on its OPE matrix. This gives a nonconvex, rank-constrained problem, which can be handled by scanning over OPE directions or using the cutting-surface algorithm of~\cite{Chester:2019ifh}.

It is useful to split the integral over the spectrum into four parts: the known identity contribution, the exchanged operators that also occur as external operators in the chosen four-point function, the stress tensor, and the remaining operators. With $S_\rho$ now restricted to the remaining spectrum, the primal SDP becomes
\begin{equation} \label{eq:PProg}
  \begin{aligned}
    \max_{P}
    \quad &
            \tr \left[ c_{\rm ext} P_{\rm ext} \right] +
            \tr \left[ c_T P_T \right] +
\sum_\rho \int_{S_\rho} d\Delta\; \tr \left[ c_\rho(\Delta) P_\rho(\Delta) \right] \\
    \text{subject to}
    \quad & V^\bfI_{\mathbf1}+
            \tr\left[V^\bfI_{\rm ext}P_{\rm ext}\right]+
            \tr\left[V^\bfI_TP_T\right]\\
    &\qquad+\sum_\rho\int_{S_\rho}d\Delta\;
      \tr\left[V^\bfI_\rho(\Delta)P_\rho(\Delta)\right]=0
      \qquad\text{for all }\bfI,\\
    &P_{\rm ext}\succeq0,\qquad P_T\succeq0,\\
    &P_\rho(\Delta)\succeq0\qquad\text{for all }\Delta\in S_\rho.
  \end{aligned}
\end{equation}
Introducing a slack variable in the crossing constraint and extremizing its value also gives a navigator function~\cite{Reehorst:2021ykw}.

The same optimization problem has a dual formulation, in which we search for a real linear functional built from derivatives in $z$ and $\bar z$. Its coefficients $\alpha_\bfI$ obey the following matrix inequalities, with repeated $\bfI$ summed:
\begin{equation} \label{eq:DProg}
  \begin{aligned}
    \min_{\alpha} \quad & \alpha_\bfI \left[ -V_{\mathbf1}^\bfI \right]\\
    \text{subject to}
    \quad & \alpha_\bfI\left[ V^\bfI_{\text{ext}} \right] \succeq c_{\rm ext},\\
    \quad & \alpha_\bfI\left[ V^\bfI_T \right] \succeq c_T,\\
          &\alpha_\bfI\left[V_\rho^\bfI(\Delta)\right]\succeq c_\rho(\Delta)
          \qquad\text{for all }\rho,\ \Delta\in S_\rho.
  \end{aligned}
\end{equation}
Weak duality guarantees that the dual objective is at least as large as the primal objective at any pair of feasible points. Under the regularity assumptions for strong duality, the optimal values of \eqref{eq:PProg} and \eqref{eq:DProg} agree.

For feasibility problems, where the primal objective is zero, we search for a dual functional with $\alpha_\bfI[V_{\mathbf1}^\bfI]>0$. We fix its scale by imposing $\alpha_\bfI[V_{\mathbf1}^\bfI]=1$. Acting on crossing then gives a positive identity contribution and nonnegative contributions from all other allowed operators, contradicting the sum rule. Such a functional therefore excludes the assumed spectrum.

We use \eqref{eq:PProg} and \eqref{eq:DProg} for several searches in the parity-violating $\mathrm U(1)$ current system. Since $J$ itself does not appear in the $J\times J$ OPE, $V_{\rm ext}=0$ in all cases, as explained in Section~\ref{sec:JJJ}. The crossing matrices use the eleven components in Table~\ref{tab:crossing_components}, truncated at total Taylor order $\Lambda$. Specifying $(p_+,p_-)$ fixes the relative stress-tensor OPE coefficients, leaving their overall scale free.

We compute the spinning conformal blocks with \texttt{blocks\_3d}~\cite{Erramilli:2020rlr}, which implements the recursion relations of~\cite{Erramilli:2019njx}, and solve the semidefinite programs with SDPB~\cite{Simmons-Duffin:2015qma,Landry:2019qug}.

All bounds in this section are computed at derivative order $\Lambda=19$, using the \texttt{blocks\_3d} and \texttt{SDPB} parameters listed in Table~\ref{tab:numerical_parameters}. Because parity is not assumed, the channels are labeled by spin alone, and a gap in a channel applies to operators of either intrinsic parity. Unless a larger gap is stated, every exchanged operator other than the identity and $T$ itself is assumed to have a scaling dimension of at least $10^{-6}$ above its unitarity bound (our default twist gap). We write $T'$ for the lightest spin-two operator other than $T$.

\begin{table}[tp]
\centering
\begin{tabular}{lcc}
\toprule
Parameter & $C_T$ minimization & Gap bisection\\
\midrule
$\Lambda$ & 19 & 19\\
exchanged spins & $0,\ldots,26,49,50$ & $0,\ldots,26,49,50$\\
\texttt{order} & 60 & 60\\
\texttt{keptPoleOrder} & 14 & 14\\
\texttt{precision} & 768 & 768\\
\midrule
\texttt{dualityGapThreshold} & $10^{-30}$ & $10^{-30}$\\
\texttt{primalErrorThreshold} & $10^{-30}$ & $10^{-200}$\\
\texttt{dualErrorThreshold} & $10^{-30}$ & $10^{-200}$\\
\texttt{initialMatrixScalePrimal} & $10^{40}$ & $10^{40}$\\
\texttt{initialMatrixScaleDual} & $10^{40}$ & $10^{40}$\\
\texttt{feasibleCenteringParameter} & 0.1 & 0.1\\
\texttt{infeasibleCenteringParameter} & 0.3 & 0.3\\
\texttt{stepLengthReduction} & 0.7 & 0.7\\
\texttt{maxComplementarity} & $10^{100}$ & $10^{100}$\\
\texttt{detectPrimalFeasibleJump} & false & true\\
\texttt{detectDualFeasibleJump} & false & true\\
\midrule
bisection tolerance & & $10^{-3}$\\
\bottomrule
\end{tabular}
\caption{Numerical parameters. The first group corresponds to the \texttt{blocks\_3d} parameters, the second to the SDPB parameters (note that \texttt{precision} is the same for both). The $C_T$ minimizations of Sections~\ref{sec:CT_extremization} and~\ref{sec:pade_bounds} use the first set of values, and the bisections for the scalar and spin-two gaps use the second.}
\label{tab:numerical_parameters}
\end{table}

\subsection{\texorpdfstring{$C_T$}{CT} extremization}\label{sec:CT_extremization}

We first minimize $C_T$ at fixed points in the collider disk. For the stress-tensor crossing matrix $V_T$, we use the rescaled basis
\begin{equation}\label{eq:numerical_JJT_basis}
 (\mathcal G_{\rm s},\mathcal G_{\rm f},\mathcal G_{\rm o})
 =\sqrt{\frac{2}{C_T^{\rm free}}}
 \left(G_{\rm s},G_{\rm f},\frac{8}{\pi^2}G_{\rm odd}\right),
\end{equation}
where $C_T^{\rm free}=3/(16\pi^2)$ is the common value \eqref{eq:free_values} for a free complex scalar and a free Dirac fermion. Equation~\eqref{JJT_hatted} then gives
\begin{equation}\label{eq:numerical_JJT_weight}
 \langle\widehat J\widehat J\widehat T\rangle
 =\sqrt{p_T}\,\hat\lambda\cdot\boldsymbol{\mathcal G},
 \qquad p_T=\frac{C_T^{\rm free}}{2C_T},
\end{equation}
with
\begin{equation}
 \hat\lambda=\left(\frac{1+p_+}{2},\frac{1-p_+}{2},p_-\right)^\top.
\end{equation}
Thus $P_T=p_T\hat\lambda\hat\lambda^\top$, and minimizing $C_T$ amounts to maximizing $p_T$. The factor of two in \eqref{eq:numerical_JJT_weight} arises because the basis \eqref{eq:numerical_JJT_basis} uses the free-real-scalar value $C_T^{\rm free}/2$.

\begin{figure}[tp]
  \centering
  \includegraphics[width=0.87\textwidth]{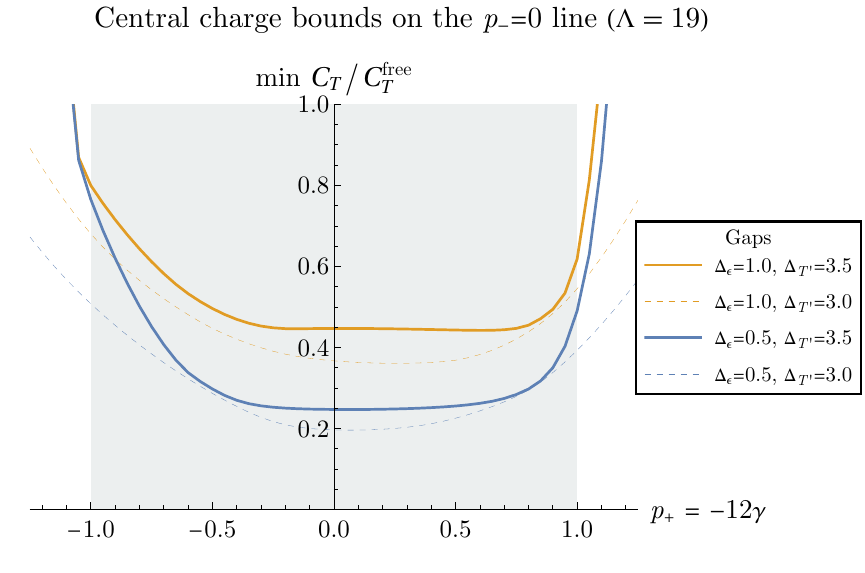}\\[2ex]
  \includegraphics[width=0.87\textwidth]{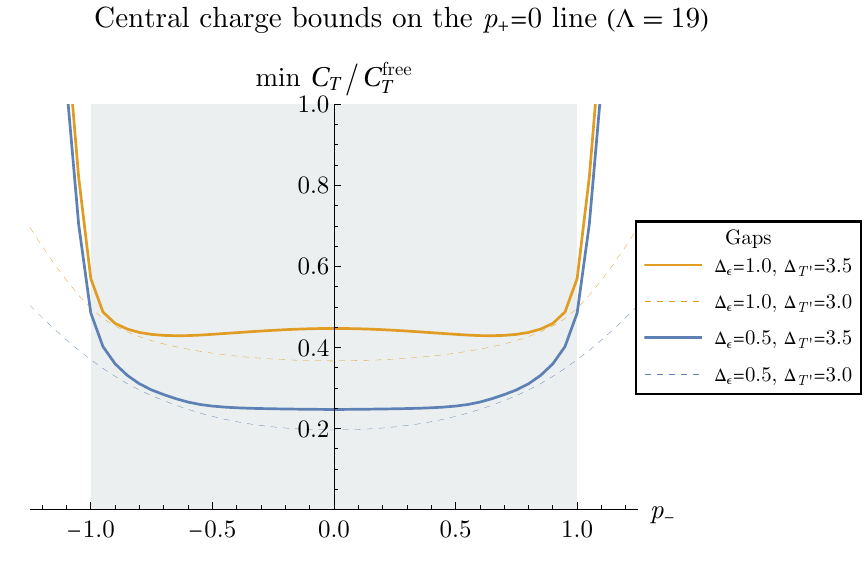}
  \caption{Lower bounds on $C_T/C_T^{\rm free}$ along $p_-=0$ (top) and $p_+=0$ (bottom), for the scalar and spin-two gaps indicated in the legends. The bounds use $\Lambda=19$ and a default gap of $10^{-6}$ above unitarity. Solid curves impose $\Delta_{T'}\geq3.5$, while dashed curves allow $\Delta_{T'}\geq3+10^{-6}$. The top panel reproduces the bounds of~\cite{Dymarsky:2017xzb}.}
  \label{fig:xyLineoutBounds}
\end{figure}

For an allowed spectrum $S_\rho$, the primal program is
\begin{equation}\label{eq:CT_primal}
 \begin{aligned}
 \max_{P,\,p_T}\quad & p_T\\
 \text{subject to}\quad &
  V_{\mathbf1}^\bfI+p_T\hat\lambda^\top V_T^\bfI\hat\lambda
 +\sum_\rho\int_{S_\rho}d\Delta\;
 \tr\left[V_\rho^\bfI(\Delta)P_\rho(\Delta)\right]=0,\\
 &p_T\geq0,\qquad P_\rho(\Delta)\succeq0.
 \end{aligned}
\end{equation}
For the dual bound, we normalize the functional to give unit weight to the chosen stress-tensor direction:
\begin{equation}
 \begin{aligned}
 \min_\alpha\quad &\alpha_\bfI[-V_{\mathbf1}^\bfI]\\
 \text{subject to}\quad &
 \alpha_\bfI[\hat\lambda^\top V_T^\bfI\hat\lambda]
 =1,\\
 &\alpha_\bfI[V_\rho^\bfI(\Delta)]\succeq0,
 \qquad \Delta\in S_\rho.
 \end{aligned}
\end{equation}
Any feasible dual functional with positive objective $U=\alpha_\bfI[-V_{\mathbf1}^\bfI]$ gives $p_T\leq U$, and hence
\begin{equation}\label{eq:CT_dual_bound}
 \frac{C_T}{C_T^{\rm free}}\geq\frac{1}{2U}.
\end{equation}
Minimizing $U$ gives the strongest lower bound within the chosen functional space.

\begin{figure}[tp]
  \centering
  \includegraphics[width=0.8\textwidth]{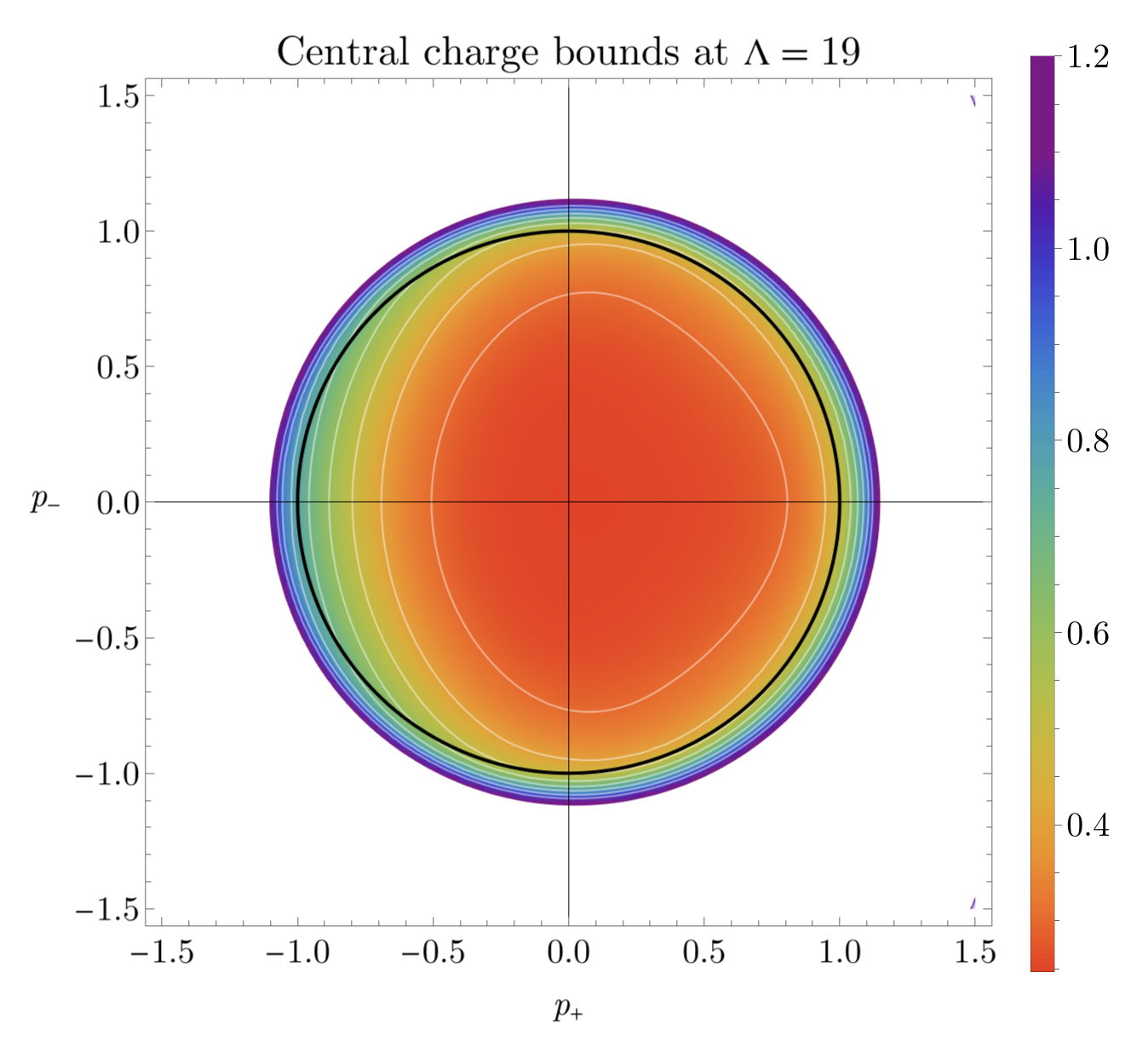}
  \caption{Lower bounds on $C_T$ across the collider disk, at $\Lambda=19$, with the default scalar gap of $1/2$ and a twist gap of $10^{-6}$, and gap of $3.5$ for all spin-two primaries other than $T$.}
  \label{fig:asdf3}
\end{figure}

Figure~\ref{fig:xyLineoutBounds} shows the bounds along the two coordinate axes for several scalar gaps, while Figure~\ref{fig:asdf3} shows the bound for the default scalar gap across the collider disk and slightly beyond its boundary. With the default scalar gap and $\Delta_{T'}\geq3.5$, the bound is weakest near the center of the disk, where it is $0.247$, and grows to $0.765$ at the free-fermion point. The bounds are invariant under $p_-\to-p_-$, since reversing all parity-odd OPE coefficients maps a solution at $p_-$ to one at $-p_-$.

We also see that isolating the stress-tensor contribution is necessary to observe the conformal collider bounds in the bootstrap data, in agreement with \cite{Dymarsky:2017xzb}. If a second spin-two operator lies close to $\Delta=3$, its contribution is difficult to distinguish from that of $T$ at finite derivative order. In a product of two decoupled CFTs, for instance, crossing sees only the sum of the OPE matrices of the degenerate spin-two operators. A rotation in this subspace can assign one operator a smaller $p_T$ and an apparent collider direction outside the disk. The Ward identity identifies the total stress tensor, to which the physical bound \eqref{eq:intro_disc} applies.

\subsection{Gap maximization for bounded \texorpdfstring{$C_T$}{CT}}

\begin{figure}[tp]
  \centering
  \includegraphics[width=\textwidth]{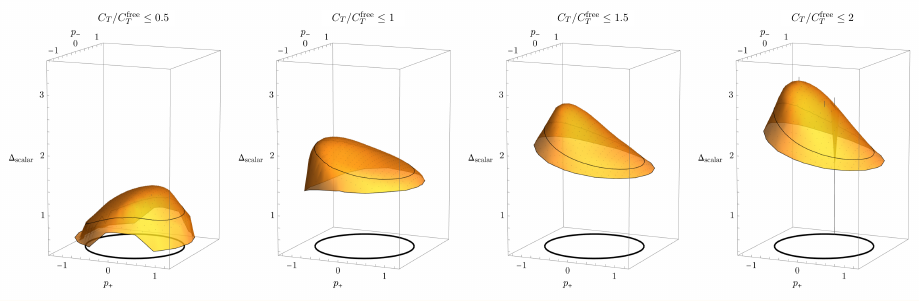}\\
  \includegraphics[width=\textwidth]{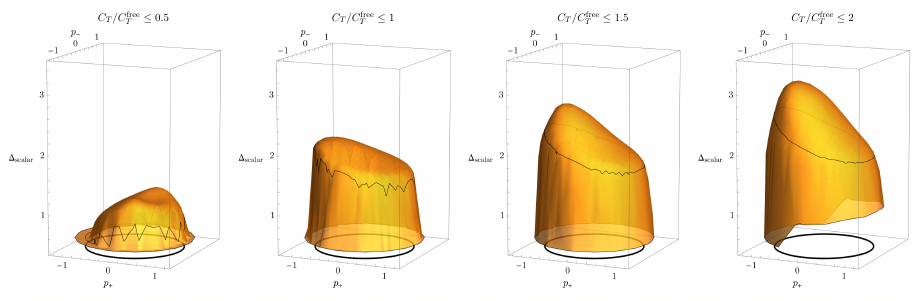}
  \caption{Upper bounds on the lowest scalar dimension at $\Lambda=19$, for the indicated central-charge bounds. The top row uses only the default gap. The bottom row requires all spin-two primaries other than $T$ to have dimension at least $3.5$.}
  \label{fig:asdf6}
\end{figure}

\begin{figure}[tp]
  \centering
  \includegraphics[width=\textwidth]{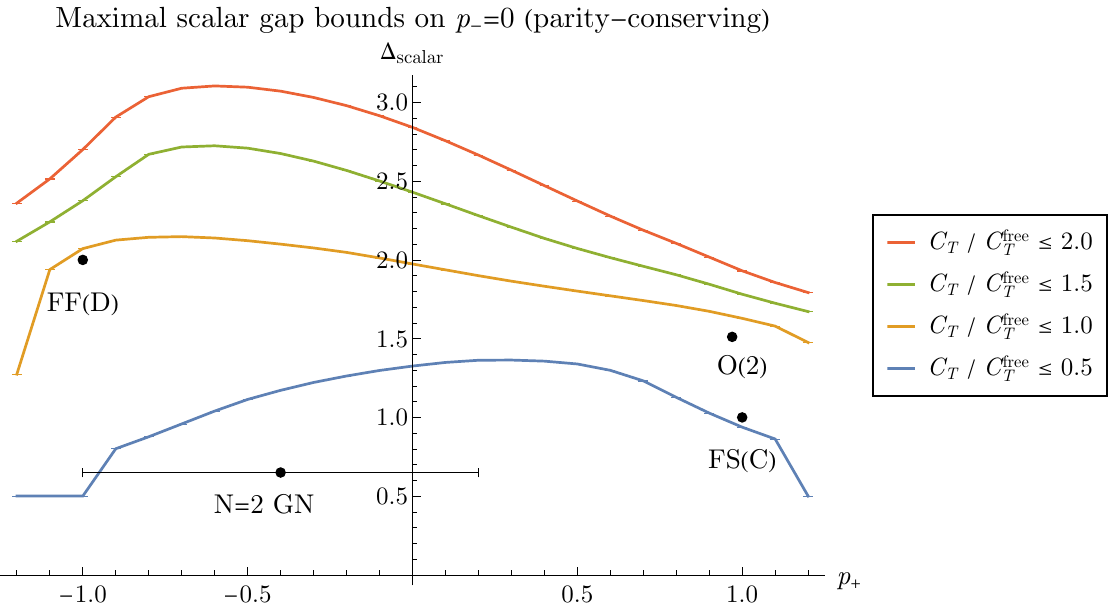}\\[2ex]
  \includegraphics[width=\textwidth]{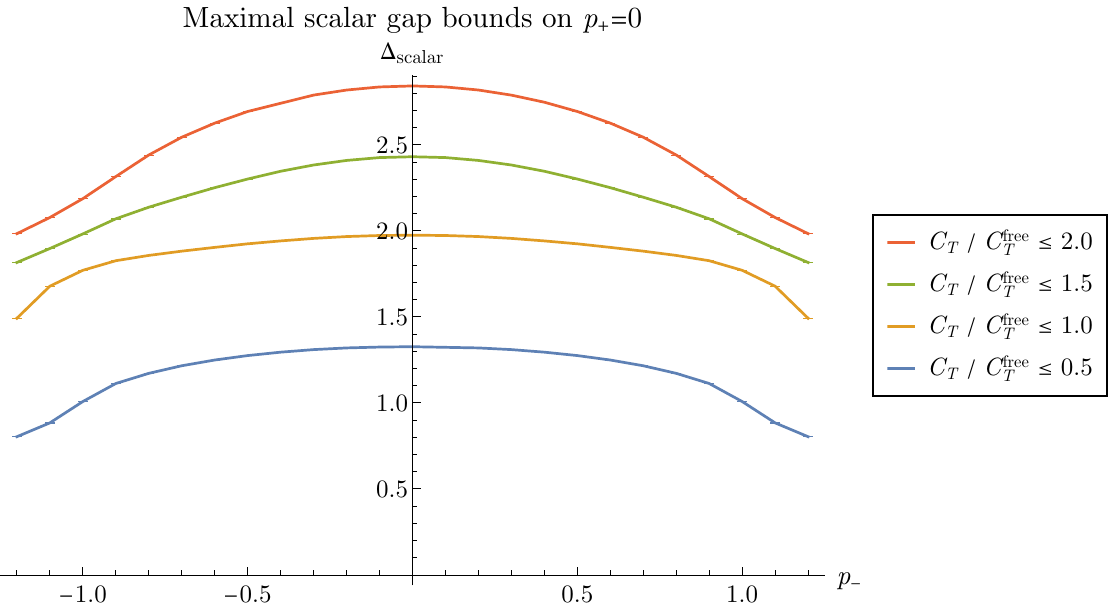}
  \caption{Scalar-dimension bounds from the top row of Figure~\ref{fig:asdf6} along $p_-=0$ (top) and $p_+=0$ (bottom). For $C_T\leq C_T^{\rm free}$ the free Dirac fermion very nearly saturates the bound, and the $\mathrm O(2)$ model lies roughly $0.15$ below it. Also shown here are the free complex scalar and the $2+\epsilon$ estimate for the critical point of the $N=2$ Gross--Neveu model~\cite{Diab:2016spb,Fei:2016sgs}.}
  \label{fig:asdf7}
\end{figure}

We next impose $C_T/C_T^{\rm free}\leq C_{\rm max}$ and vary the scalar or spin-two gap. At fixed $(p_+,p_-)$, we keep the crossing and positivity constraints of \eqref{eq:CT_primal} and strengthen the stress-tensor condition to
\begin{equation}
 p_T\geq\frac{1}{2C_{\rm max}}.
\end{equation}
To exclude such a solution, we search for a dual functional obeying
\begin{equation}
 \begin{aligned}
 \alpha_\bfI\left[V_{\mathbf1}^\bfI+\frac{1}{2C_{\rm max}}
 \hat\lambda^\top V_T^\bfI\hat\lambda\right]&=1,\\
 \alpha_\bfI[\hat\lambda^\top V_T^\bfI\hat\lambda]&\geq0,\\
 \alpha_\bfI[V_\rho^\bfI(\Delta)]&\succeq0,
 \qquad \Delta\in S_\rho.
 \end{aligned}
\end{equation}
Increasing the assumed gap until the spectrum is excluded gives an upper bound on the lowest operator dimension in that channel.

Figures~\ref{fig:asdf6} and~\ref{fig:asdf7} show the scalar bounds, which weaken as $C_{\rm max}$ increases. For $C_{\rm max}=1/2$, no solution exists near the free-fermion point, where the lower bound on $C_T/C_T^{\rm free}$ is $0.51$ (see the dashed curve in Figure~\ref{fig:xyLineoutBounds}). For $C_T\leq C_T^{\rm free}$ and the default gap in the spin-two channel, the lowest scalar must have $\Delta\leq1.97$ at the center of the disk, $1.63$ at the free-scalar point, $1.77$ at $(0,\pm1)$, and $2.07$ at the free-fermion point. The free Dirac fermion, whose lowest scalar $\bar\psi\psi$ has dimension two, lies $0.07$ below this bound. The $\mathrm O(2)$ model, with $\Delta_S=1.511$, $C_T/C_T^{\rm free}=0.944056(15)$, and $p_+=0.93$~\cite{Chester:2019ifh,Dommes:2026bzg}, lies about $0.15$ below the $C_{\rm max}=1$ upper bound on the scalar gap. Figure~\ref{fig:asdf7} also shows the free complex scalar and the $2+\epsilon$ estimate for the $N=2$ Gross--Neveu model.

\begin{figure}[tp]
  \centering
  \includegraphics[width=\textwidth]{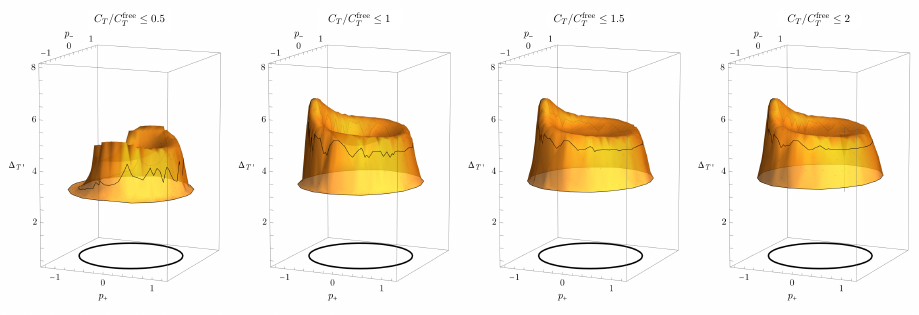}
  \caption{Upper bounds on the dimension of the next spin-two operator above the stress tensor, at $\Lambda=19$, for the central-charge bounds indicated in each panel. The scan covers the collider disk and assumes only unitarity and the default twist gap of $10^{-6}$.}
  \label{fig:asdf9}
\end{figure}

\begin{figure}[tp]
  \centering
  \includegraphics[width=\textwidth]{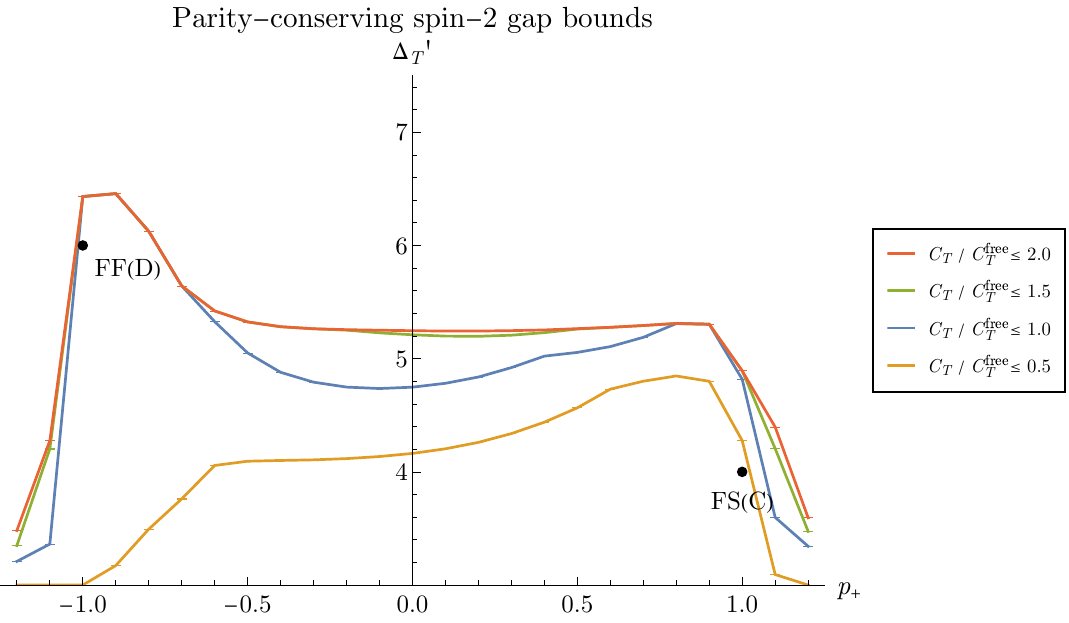}\\[2ex]
  \includegraphics[width=\textwidth]{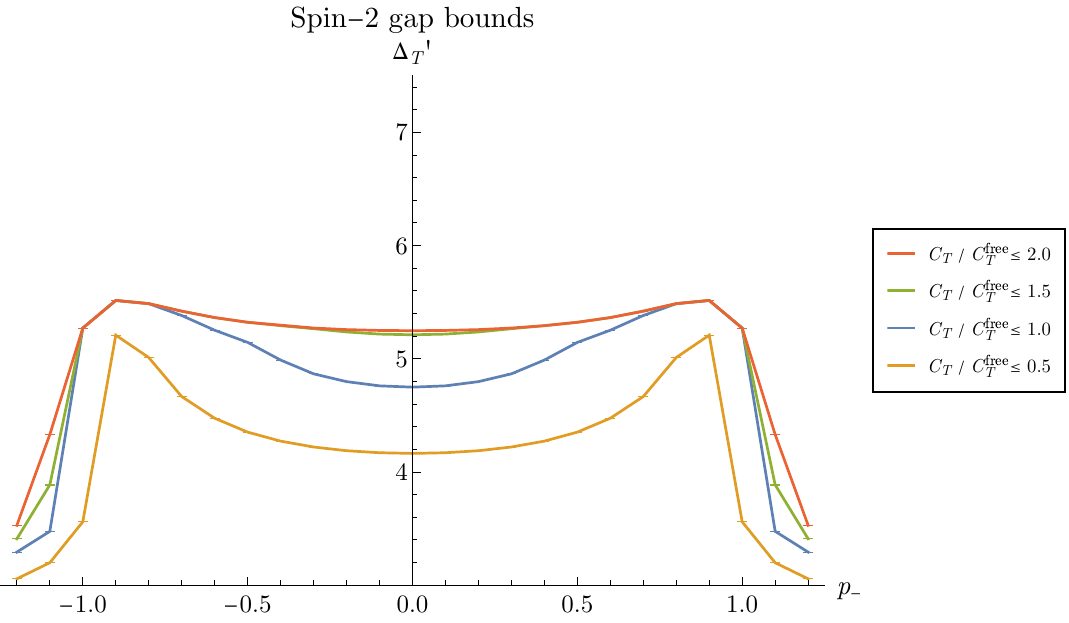}
  \caption{Spin-two bounds from Figure~\ref{fig:asdf9} along the $p_-=0$ (top) and $p_+=0$ (bottom) lines, with the free Dirac fermion and free complex scalar indicated for comparison.}
  \label{fig:asdf10}
\end{figure}

Figures~\ref{fig:asdf9} and~\ref{fig:asdf10} show the bounds on the next spin-two operator above the stress tensor. Along $p_-=0$, the $C_{\rm max}=1$ bound permits a larger gap near the free-fermion point than near the free-scalar point. The free theories have $\Delta_{T'}=6$ and $4$, respectively.

\subsection{\texorpdfstring{Bounds along the Chern--Simons Pad\'e curve}{Bounds along the Chern--Simons Pade curve}}\label{sec:pade_bounds}

\begin{figure}[tp]
  \centering
  \includegraphics[width=\textwidth]{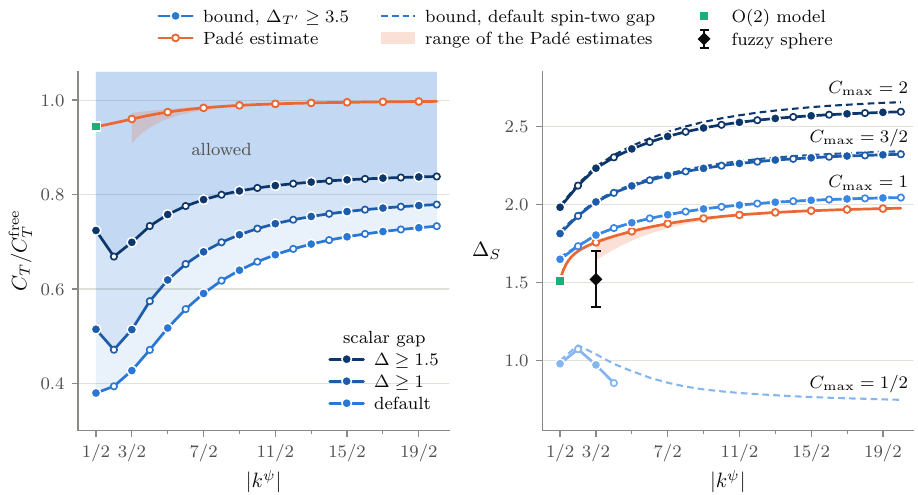}
  \caption{Bounds at the points of the Pad\'e curve \eqref{eq:endpoint_pade} for $\mathrm U(1)_{k^\psi}$ with one Dirac fermion, at $\Lambda=19$. On the bound curves, filled circles are the physical levels $|k^\psi|=1/2,3/2,\ldots,19/2$, and open circles are the integer midpoints between them. \textbf{Left:} lower bounds on $C_T/C_T^{\rm free}$ for $\Delta_{T'}\geq3.5$, with scalar gaps of $1/2$, $1$, and $3/2$. The shaded region above each curve is allowed. \textbf{Right:} upper bounds on the dimension of the lowest scalar for $C_T/C_T^{\rm free}\leq C_{\rm max}$, with $\Delta_{T'}\geq3.5$ (solid) and with the default gap in the spin-two channel (dashed, computed at the same levels). For $C_{\rm max}=1/2$ and $\Delta_{T'}\geq3.5$ there is no solution for $|k^\psi|\geq5/2$. The orange curves are the Pad\'e estimates, with open circles at the physical levels. As in Figure~\ref{fig:u1k_models}, the orange bands are the $s=4$ range of $q_T$ and the $[2/2]$ envelope \eqref{eq:scalar_pade_envelope} of $\Delta_S$, for $|k^\psi|\geq3/2$. The square corresponds to the $\mathrm O(2)$ values \eqref{endpoint_data}, and the diamond (with error bars) corresponds to the fuzzy-sphere estimates for the $k=3/2$ theory~\cite{Zhou:2025rmv}.}
  \label{fig:pade_bounds}
\end{figure}

We now evaluate these bounds at the collider points that the Pad\'e approximants \eqref{eq:endpoint_pade} assign to the $\mathrm U(1)_{k^\psi}$ theory with one Dirac fermion, using the parametrization \eqref{eq:radius-angle_parametrization}. We take $|k^\psi|=1/2,1,3/2,\ldots,10$. The half-integer values are the physical levels, with the $\mathrm O(2)$ model at $|k^\psi|=1/2$. The bounds at $k^\psi$ and $-k^\psi$ are related by the reflection $p_-\to-p_-$ and agree to within the tolerance of the computations, so Figure~\ref{fig:pade_bounds} shows them as functions of $|k^\psi|$.

\begin{table}[tp]
\centering
\begin{tabular}{lccccc}
\toprule
$|k^\psi|$ & $1/2$ & $3/2$ & $5/2$ & $9/2$ & $19/2$\\
\midrule
$\Delta\geq0.5$ & $0.380$ & $0.427$ & $0.517$ & $0.640$ & $0.730$\\
$\Delta\geq1$ & $0.515$ & $0.514$ & $0.619$ & $0.715$ & $0.777$\\
$\Delta\geq1.5$ & $0.724$ & $0.699$ & $0.758$ & $0.808$ & $0.837$\\
\midrule
$q_{T,\rm P}$ & $0.944$ & $0.960$ & $0.975$ & $0.989$ & $0.997$\\
\bottomrule
\end{tabular}
\caption{Lower bounds on $C_T/C_T^{\rm free}$ computed at the Pad\'e approximate points for five half-integer levels, at $\Lambda=19$ with $\Delta_{T'}\geq3.5$, for three gaps in the scalar channel. The last row is the Pad\'e estimate \eqref{eq:endpoint_pade}, which at $|k^\psi|=1/2$ is the $\mathrm O(2)$ value \eqref{endpoint_data}.}
\label{tab:pade_CT_bounds}
\end{table}

Table~\ref{tab:pade_CT_bounds} lists the lower bound on $C_T/C_T^{\rm free}$ at five of the physical levels, for $\Delta_{T'}\geq3.5$ and three choices of the scalar gap, together with the Pad\'e estimate $q_{T,\rm P}$. Without assuming any scalar gap beyond the twist gap, the estimate exceeds the bound by a factor of $2.5$ at the $\mathrm O(2)$ endpoint, by $2.2$ at $|k^\psi|=3/2$, the level of the $\mathrm U(1)_2$ CFT of Section~\ref{sec:U12}, and still by $1.4$ at $|k^\psi|=19/2$. As $|k^\psi|\to\infty$, the curve approaches the free-fermion point $(-1,0)$, where the lower bound on $C_T/C_T^{\rm free}$ is $0.765$ for $\Delta\geq 1/2$ and $0.800$ for $\Delta\geq 1$. These estimates are therefore well above the bound.

\begin{figure}[tp]
  \centering
  \includegraphics[width=0.9\textwidth]{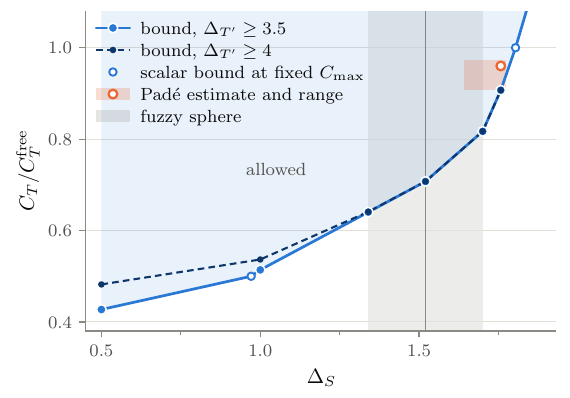}
  \caption{Lower bound on $C_T/C_T^{\rm free}$ as a function of the dimension $\Delta_S$ of the lowest scalar, at the Pad\'e point \eqref{eq:U12_pade} of the $\mathrm U(1)_2$ CFT and $\Lambda=19$, with $\Delta_{T'}\geq3.5$ (solid) and $\Delta_{T'}\geq4$ (dashed). Filled circles are minimizations of $C_T$ at fixed scalar gap. Open circles are the upper bounds on $\Delta_S$ from Figure~\ref{fig:pade_bounds}, which lie on the same curve. The orange circle and box are the Pad\'e estimates \eqref{eq:U12_pade} and their ranges \eqref{eq:U12_pade_sensitivity}, and the gray band is the fuzzy-sphere estimate $\Delta_S=1.52(18)$~\cite{Zhou:2025rmv}.}
  \label{fig:fuzzy_sphere_CT}
\end{figure}

Only operators neutral under the topological symmetry appear in the $J\times J$ OPE. The lowest singlet scalar $S$ has dimension $1.511$ at the $\mathrm O(2)$ endpoint and approaches dimension $2$ at large $|k^\psi|$ (Section~\ref{sec:lowest_singlet_scalar}). We therefore repeat the $C_T$ minimization with the scalar gaps $\Delta\geq1$ and $\Delta\geq1.5$. The Pad\'e estimate of $\Delta_S$ satisfies the larger gap at every level, although at $|k^\psi|=3/2$ the fuzzy-sphere value $1.52(18)$ also allows a lighter $S$. With $\Delta\geq1.5$ the Pad\'e estimate of $C_T$ exceeds the bound by a factor of $1.2$ to $1.4$ at the physical levels. These results are illustrated in the left-hand panel of Figure~\ref{fig:pade_bounds}.

The scalar bounds at fixed $C_{\rm max}$, in the right-hand panel of Figure~\ref{fig:pade_bounds}, are much closer. Since $S$ is the lowest scalar in the $J\times J$ OPE and the Pad\'e estimates give $C_T<C_T^{\rm free}$ at every level, the $C_{\rm max}=1$ gap maximization bounds (the deep blue line in the figure) from the previous subsection should encompass the $\Delta_S$ of the Chern--Simons-matter theories. With our standard gap of $3.5$ in the spin-2 channel, we obtain $\Delta_S\leq1.661$ at the $\mathrm O(2)$ endpoint, where $\Delta_S=1.51136$. Relaxing the spin-two gap to its default value hardly changes the scalar bounds within the disk, as illustrated along the trajectory by the dashed curve. At every physical level from $|k^\psi|=3/2$ to $19/2$, the nominal Pad\'e estimate of $\Delta_S$ lies $0.05$ to $0.07$ below the upper bound. The entire quoted range of the fuzzy-sphere estimate is also included in the allowed region.

For comparison with the fuzzy-sphere data, we also minimized $C_T$ at the nominal $|k^\psi|=3/2$ collider point with fixed scalar gap, for both $\Delta_{T'}\geq3.5$ and $\Delta_{T'}\geq4$ (Figure~\ref{fig:fuzzy_sphere_CT}). Both assumptions are compatible with the fuzzy-sphere spectrum, in which the next spin-two singlet lies near $4.5$ and the spin-two quintuplet near $5.3$. The Pad\'e estimate $q_{T,\rm P}=0.960$ lies about $6\%$ above the bound at $\Delta_S=1.757$, so the pair of Pad\'e estimates is allowed, and the lower end of the range \eqref{eq:U12_pade_sensitivity} of $q_T$ nearly coincides with the bound.

\FloatBarrier
\section{Discussion}\label{sec:discussion}
We have studied the conformal bootstrap of four conserved currents in three dimensions without assuming parity symmetry. Our bounds on $C_T$ and low-lying operator dimensions extend across the collider disk, allowing comparisons with parity-violating Chern--Simons--matter theories. We have also developed perturbative input for these comparisons from the large-level expansion, alongside the known planar and large-flavor results.

Our bounds reproduce the parity-preserving results of~\cite{Dymarsky:2017xzb} on the axis $p_-=0$. Across the disk, with $\Delta_{T'}\geq3.5$, the lower bound on $C_T/C_T^{\rm free}$ is weakest near the center grows strongest at the boundary. Assuming $C_T\leq C_T^{\rm free}$ both the free Dirac fermion and the $\mathrm O(2)$ model sit close to the boundary of the $\Delta_S$ bound. Along the Pad\'e trajectory of $\mathrm U(1)_{k^\psi}$ with one Dirac fermion, the estimated $\Delta_S$ similarly lies just below the scalar gap bound (assuming $\Delta_{T'}\geq3.5$) at every physical level from $|k^\psi|=3/2$ to $19/2$. At the estimated collider point for the $\mathrm U(1)_2$ CFT, the bootstrap bound $\Delta_S\leq1.804$ is compatible with both the Pad\'e estimate and the recent fuzzy-sphere estimate, while the Pad\'e estimate of $C_T$ lies about $6\%$ above the lower bound at the estimated scalar gap.

An immediate target is the $\mathrm U(1)_2$ CFT. Its emergent $\mathrm{SO}(3)$ symmetry suggests studying mixed correlators of the adjoint currents and the singlet scalar $S$. The fuzzy-sphere spectrum contains a single relevant scalar, with the next singlet scalar near dimension $3.7$~\cite{Zhou:2025rmv}. Including $S$ as an external operator would allow us to impose this gap and scan over the collider coordinates using a navigator~\cite{Reehorst:2021ykw}. The unit monopoles are the currents $J^\pm$ themselves~\cite{Benini:2017dus,Zhou:2025rmv,Chester:2026ivj}, so this system would also include the lightest charged operators. The non-Abelian Ward identity brings $C_J$ into crossing through $\langle JJJ\rangle$ (Section~\ref{sec:JJJ}), allowing a test of the $C_J^{\rm top}$ estimates in Table~\ref{tab:U12}. A complementary source of perturbative input is the large-level expansion of $\mathrm{SU}(2)_{k^\psi}+\psi$, though the theory of interest lies at its strong-coupling endpoint, $k^\psi=-1/2$. One could also expand about the bosonic endpoint using $\mathrm U(1)_{k^\phi}+\phi_{\rm WF}$, which passes through the free Dirac fermion, $\mathrm U(1)_2$, and the Wilson--Fisher fixed point at $k^\phi=1$, $2$, and $\infty$, respectively. Its $1/k^\phi$ expansion gauges the $\mathrm O(2)$ current perturbatively, with coefficients given by integrated current correlators of the $\mathrm O(2)$ model.

It would also be interesting to understand how the bounds reflect higher-spin symmetry near the boundary of the collider disk. For $\langle TTT\rangle$ in parity-preserving CFTs, saturation of the collider bound implies that the lightest spin-four operator on the leading Regge trajectory is conserved, and hence that the theory has a higher-spin symmetry~\cite{Meltzer:2018tnm}; the argument has subtleties at infinite $C_T$, where the spin-four double-stress-tensor can sit at twist $2(d-2)$~\cite{Huang:2022vet}. No analogous statement is known for $\langle JJT\rangle$, with or without parity, although saturation does switch off some large-spin anomalous dimensions~\cite{Li:2015itl}. Planar Chern--Simons--matter theories lie on the boundary of the $\langle JJT\rangle$ disk and have slightly broken higher-spin symmetry~\cite{Maldacena:2012sf,Chowdhury:2017vel}. Their quasi-fermionic and quasi-bosonic branches trace the same circle, with $\Delta_S\approx2$ and $\Delta_S\approx1$, respectively~\cite{Maldacena:2012sf,Aharony:2018pjn}. At large but finite rank, where the leading correction in \eqref{eq:QB_QF} lowers $\Delta_S$ below one on the quasi-bosonic branch, a scalar gap $\Delta\geq1$ excludes that branch while retaining the quasi-fermionic one. Near the free-fermion point, one could test the leading-order rank-one relation $\Delta_4-5=(2-\Delta_S)/7$ from \eqref{eq:spin_four_dimension} using extremal spectra~\cite{Poland:2010wg,El-Showk:2012vjm}.

Holographic CFTs with a large gap to higher-spin single-trace operators instead lie near the center of the disk. Einstein--Maxwell theory gives $(p_+,p_-)=(0,0)$~\cite{Myers:2010pk,Chowdhury:2017vel}, and causality suppresses higher-derivative corrections to both coordinates by $\ln\Delta_{\rm gap}/\Delta_{\rm gap}^2$~\cite{Afkhami-Jeddi:2018own}, as for the graviton three-point coupling~\cite{Camanho:2014apa}. Although crossing does not distinguish single-trace from multi-trace operators, one can impose a minimal twist $\tau_{\rm gap}\in(1,2)$ for $\ell\geq3$. This removes approximately conserved currents while allowing the double-twist operators $[JJ]_{0,\ell}$, whose twists approach two at large spin~\cite{Li:2015itl}. Raising $\tau_{\rm gap}$ toward two would test whether the allowed region contracts toward the center.

Section~\ref{sec:extensions} also gives the independent crossing equations for $\langle TTTT\rangle$ without parity symmetry, the starting point for extending the studies of~\cite{Dymarsky:2017yzx,Erramilli:2026ykj} to local three-dimensional CFTs without parity. One could add the stress-tensor to the current system, as in the parity-preserving study of~\cite{Dommes:2026bzg}. The shared spectrum would then connect the two collider disks, for which Section~\ref{sec:fixed_flavor} gives large-level trajectories.

Supersymmetric Chern--Simons--matter theories~\cite{Bashmakov:2018wts,Benini:2018umh} provide targets at the center of the disk. Superconformal symmetry fixes the flavor-current coordinates to $(p_+,p_-)=(0,0)$ (Section~\ref{sec:susy_JJT}) and excludes parity-odd structures from the three-point functions of the conserved multiplets considered here~\cite{Buchbinder:2015qsa,Buchbinder:2021gwu,Buchbinder:2023ndg}. The center is therefore a necessary condition for these supersymmetric currents, but does not by itself diagnose supersymmetry or parity invariance. Long multiplets provide additional information: two flavor-current multiplets can couple to a long scalar through both parity-even and parity-odd structures~\cite{Buchbinder:2023fqv}. A natural bootstrap target is their interference $\lambda^+_{JJ\mathcal O}\lambda^-_{JJ\mathcal O}$ at fixed scalar dimension and spectral gaps, with the superconformal relations imposed. For degenerate primaries the appropriate quantity is the sum $\sum_i\lambda^+_{JJ\mathcal O_i}\lambda^-_{JJ\mathcal O_i}$ in an orthonormal basis. A nonzero value rules out parity in this current sector. Minimizing $C_T$ alone cannot select its sign, since at $p_-=0$ crossing is invariant under simultaneously reversing all odd OPE coefficients.

For $\mathcal N=2$ targets, localization supplies independent normalization data: real-mass derivatives of the sphere free energy determine $C_J$~\cite{Closset:2012vg}, while squashing derivatives determine $C_T$~\cite{Closset:2012ru}. These inputs could be combined with the interference bounds to distinguish supersymmetric Chern--Simons theories at the same collider point. The $C_J$ input requires a non-Abelian or mixed-correlator extension, since it drops out of the normalized Abelian $JJJJ$ system. Parity-odd contact terms, although independently accessible, remain distinct from the separated-point OPE data constrained here~\cite{Closset:2012vp}.

Several of these theories describe transitions in condensed matter systems. The Mott insulator to quantum Hall transition of anyons~\cite{Chen:1993cd} is described by a Dirac fermion coupled to a Chern--Simons field, whose level is related to the statistics parameter $\alpha$ of~\cite{Chen:1993cd} by $|k^\psi|=1/\alpha-1/2$. The $1/2$ comes from a second, massive Dirac fermion. As $\alpha$ varies, the transition interpolates between the free Dirac fermion, at $|k^\psi|\to\infty$, and the XY model, at $|k^\psi|=1/2$. The Pad\'e curves of Section~\ref{sec:Dirac_to_WF} therefore give estimates along this line. The $\mathrm U(1)_2$ CFT describes the transition out of the Kalmeyer--Laughlin chiral spin liquid~\cite{Zhou:2025rmv}, while QED$_3$--Chern--Simons theories with several flavors describe other quantum Hall transitions~\cite{Barkeshli:2012rja,Lee:2018udi}.

The current OPE also determines the high-frequency expansion of the conductivity. At $\omega\gg T$, the longitudinal conductivity $\sigma_\infty$ is fixed by $C_J$, and the Hall conductivity by a contact term whose fractional part is universal~\cite{Closset:2012vp}. The Abelian four-current bootstrap does not constrain these terms, since the contact term vanishes at separated points and normalizing $J$ removes $C_J$ from crossing. It does constrain the OPE data in the leading thermal corrections, which also involve thermal one-point functions~\cite{Katz:2014rla,Reehorst:2019pzi}. Divided by $\sigma_\infty$, the $(T/\omega)^{\Delta_S}$ and $(T/\omega)^3$ corrections to $\sigma_{xx}$ are proportional to $\lambda^+_{JJS}$ and $p_+/C_T$, respectively~\cite{Chowdhury:2012km,Katz:2014rla}. With parity violation, $\lambda^-_{JJS}$ and $p_-/C_T$ give the corresponding corrections to $\sigma_{xy}$. The fermionic large-level expansion could also determine $\langle JJS\rangle$. Since $S$ is a pseudoscalar at the free point, its parity-even coupling starts at order $1/k^\psi$, as for $TTS$ in \eqref{eq:TTS_couplings}. The ratio of its even and odd couplings could then be compared with extremal spectra at fixed $C_T$.

Further perturbative calculations would improve the comparison with finite-level theories. The computed $a_4$ and $d_4$ fix the radial and scalar parameters in \eqref{eq:scalar_pade_parameter}; the remaining coefficients $a_6$, $b_5$, $d_6$, $c_{T,4}$, and $j_6$ in \eqref{eq:next_weak_coefficients} would constrain higher Pad\'e approximants. At $|k^\psi|=3/2$ the angular range of the collider estimate is the full admissible range of $b_5$, which, like $c_{T,4}$, requires a five-loop calculation. Independent measurements of $\Delta_S$, $C_T$, or $C_J$ at $|k^\psi|=3/2$, $5/2$, or $7/2$ would provide additional data for understanding the correct interpolation.

A controlled approach to the free-scalar endpoint is instead available in $\mathrm{SU}(N)_k$ theory with one fundamental complex scalar, in the regime $1\ll N\ll|k|$. After tuning the mass and quartic coupling, the large-rank sextic beta function has real weak-coupling fixed points; the infrared-attractive root lies in the stable-vacuum region~\cite{Aharony:2018pjn}. This avoids extrapolating the Abelian sextic flow to a nonexistent weak-coupling zero. The global phase current provides a collider observable whose first finite-$N$ radial and angular corrections could be compared with the planar boundary trajectory. Its bosonization partner is the critical fermion, so this regular-boson expansion probes a different branch from the regular-fermion/critical-boson pair studied above.

With several flavors, the current bubble contributes to the topological channel but drops out for a traceless flavor generator. A natural next calculation is the order-$1/N_{\rm f}$ correction to the two collider matrices at fixed $\kappa=k/N_{\rm f}$, an extension also proposed in~\cite{Guo:2026pbo}. The off-diagonal matrix elements require the interference of orthogonal source polarizations. The result should reproduce Table~\ref{tab:qed_zero_collider} at $\kappa=0$ and match the common flavor powers of the weak-coupling expansion for $1\ll N_{\rm f}\ll |k|$. It would determine whether the equal inward displacements of the two currents in regular QED$_3$ persist when parity is broken.

Finally, the tree amplitudes \eqref{eq:r_trees} can be used to compute the energy--energy correlator in a state created by the current~\cite{Hofman:2008ar}. At order $(k^\psi)^{-2}$, four-particle states determine the correlator at generic angles. Completing its endpoint distributions also requires the virtual contributions and the energy and momentum sum rules; integrating over one detector must recover the one-detector energy flux. The dependence on the source polarization contains information beyond $\langle JJT\rangle$. This calculation would provide perturbative input for extending the scalar-source analysis of~\cite{Mecaj:2025ecl} to the light-ray limit of $\langle JTTJ\rangle$. For a singlet scalar source, energy-correlator positivity already constrains the $S\times T$ OPE at the $\mathrm{O}(2)$ endpoint \cite{Mecaj:2026kji}. For a current source, the spinning-source constraints of \cite{Ricci:2026kst} would allow us to test the angular moments of our two-detector distribution against the one-detector flux fixed by $(p_{+},p_{-})$.

\acknowledgments
We thank Colin Coane, Li-Yuan Chiang, Rajeev Erramilli, Shankar Ganesh, Yin-Chen He, Nayan Myerson-Jain, Ian Moult, Daniel Qenani, Gordon Rogelberg, David Simmons-Duffin, and Alessandro Vichi for discussions. We also thank Alexandre Homrich for sharing Mathematica code during the early phase of the project. This work was supported by DOE grant DE-SC0017660. Computations were performed on the Yale Grace and Bouchet computing clusters, supported by the facilities and staff of the Yale University Faculty of Sciences High Performance Computing Center, and the Expanse cluster at the San Diego Supercomputing Center (SDSC) through allocation PHY190023 from
the Advanced Cyberinfrastructure Coordination Ecosystem: Services \& Support (ACCESS)
program, which is supported by National Science Foundation grants \#2138259, \#2138286,
\#2138307, \#2137603, and \#2138296~\cite{Boerner:2023ACCESS}.

\section*{Note on use of AI tools}
Large language models from Anthropic and OpenAI were used in parts of this project, including the higher-loop computations and the development of the bootstrap code. The authors verified all results and take full responsibility for the contents of this paper.

\appendix
\section{Embedding-space conventions}\label{appendix_Toolkit}
We use the embedding formalism of~\cite{Costa:2011mg,Simmons-Duffin:2012juh}. In lightcone coordinates $P=(P^+,P^-,P^a)$, the metric and Poincar\'e section are
\begin{equation}
\begin{aligned}
P\cdot Q&=-\frac12(P^+Q^-+P^-Q^+)+\delta_{ab}P^aQ^b,\\
 P_x&=(1,x^2,x^a),\qquad P_{ij}=-2P_i\cdot P_j=x_{ij}^2.
\end{aligned}
\end{equation}
A symmetric traceless primary of dimension $\Delta$ and spin $\ell$ is encoded by $F(P,Z)$, homogeneous of degrees $(-\Delta,\ell)$ in $(P,Z)$, with
\begin{equation}
P^2=Z^2=P\cdot Z=0,\qquad F(P,Z+\alpha P)=F(P,Z).
\end{equation}
Its physical polynomial is
\begin{equation}\label{eq:f_from_F_poly}
f(x,z)=F(P_x,Z_{x,z}),\qquad Z_{x,z}=(0,2x\cdot z,z),\qquad z^2=0.
\end{equation}
Equality on the null-polarization cone identifies polynomials differing by traces. In physical space, the tensor can be recovered with
\begin{equation}\label{eq:Todorov_phys}
\begin{aligned}
 D_a&=\left(\frac d2-1+z\cdot\partial_z\right)\partial_{z^a}
 -\frac12z_a\partial_z^2,\\
 f_{a_1\cdots a_\ell}
 &=\frac{D_{a_1}\cdots D_{a_\ell}f(x,z)}{\ell!\,(d/2-1)_\ell}.
\end{aligned}
\end{equation}
Here $(a)_\ell$ is the rising factorial. The result is independent of the representative modulo $z^2$.

Define $C_{i,AB}=Z_{i,A}P_{i,B}-Z_{i,B}P_{i,A}$. The parity-even building blocks are
\begin{equation}\label{eq:VH_building_blocks}
\begin{aligned}
V_{i,jk}&=\frac{P_j\cdot C_i\cdot P_k}{P_j\cdot P_k}
 =\frac{(Z_i\cdot P_j)(P_i\cdot P_k)-(Z_i\cdot P_k)(P_i\cdot P_j)}{P_j\cdot P_k},\\
 H_{ij}&=\frac12C_i^{AB}C_{j,AB}
 =(Z_i\cdot Z_j)(P_i\cdot P_j)-(Z_i\cdot P_j)(Z_j\cdot P_i).
\end{aligned}
\end{equation}
Our $H$ is $-1/2$ times the convention in~\cite{Costa:2011mg}. In particular, the two-point function is
\begin{equation}\label{eq:2pt_general_spin}
\langle\mathcal O(P_1,Z_1)\mathcal O(P_2,Z_2)\rangle
 =C_{\mathcal O}\frac{(-2H_{12})^\ell}{P_{12}^{\Delta+\ell}},
\end{equation}
which pulls back to $C_{\mathcal O}(z_1\cdot I(x_{12})\cdot z_2)^\ell/|x_{12}|^{2\Delta}$.

With $\tau_i=\Delta_i+\ell_i$, three-point functions have the form
\begin{equation}\label{eq:3pt_general_form}
\langle\mathcal O_1\mathcal O_2\mathcal O_3\rangle
 =\frac{Q(P_i,Z_i)}{P_{12}^{(\tau_1+\tau_2-\tau_3)/2}
 P_{23}^{(\tau_2+\tau_3-\tau_1)/2}
 P_{31}^{(\tau_3+\tau_1-\tau_2)/2}}.
\end{equation}
The numerator has degree $\ell_i$ in both $Z_i$ and $P_i$. Writing $V_1=V_{1,23}$ and cyclically, even monomials obey
\begin{equation}
Q=\prod_iV_i^{m_i}\prod_{i<j}H_{ij}^{n_{ij}},\qquad
 m_i+\sum_{j\ne i}n_{ij}=\ell_i,\qquad m_i,n_{ij}\geq0.
\end{equation}
In three dimensions they are subject to the Gram identity
\begin{equation}
(V_1V_2V_3-V_1H_{23}-V_2H_{13}-V_3H_{12})^2
 =4H_{12}H_{13}H_{23},
\end{equation}
on the null-polarization cone. Odd structures contain the normalized epsilon invariants of \eqref{eq:eps_ij_def}.

In five embedding dimensions the antisymmetrization of six vectors vanishes. Applying this to $(P_1,P_2,P_3,Z_1,Z_2,Z_3)$ gives, on the null-polarization cone,
\begin{equation}\label{eq:schouten_relations}
\begin{aligned}
0={}&V_1^2\varepsilon_{23}+(V_1V_2-2H_{12})\varepsilon_{13}
 -(V_1V_3-2H_{13})\varepsilon_{12},\\
 0={}&V_2^2\varepsilon_{13}+(V_2V_3-2H_{23})\varepsilon_{12}
 +(V_1V_2-2H_{12})\varepsilon_{23},\\
 0={}&V_3^2\varepsilon_{12}-(V_1V_3-2H_{13})\varepsilon_{23}
 +(V_2V_3-2H_{23})\varepsilon_{13}.
\end{aligned}
\end{equation}
These identities can also be checked by direct substitution of the frame dictionary in Section~\ref{sec:SO3r_projection}. For spin $(1,1,\ell)$ with $\ell\geq2$, multiply the last identity by $V_3^{\ell-2}$ to obtain
\begin{equation}\label{eq:schouten_JJO_reduction}
\varepsilon_{12}V_3^\ell
 =-\widehat S_1+\widehat S_2+2\widehat S_3-2\widehat S_4.
\end{equation}
The first two identities have polarization degrees $(2,1,1)$ and $(1,2,1)$, so they cannot give further polynomial relations at spin $(1,1,\ell)$. The four structures in \eqref{eq:JJO_odd_structures} are independent before Bose symmetry and conservation. At $\ell=1$, the three candidates are $\varepsilon_{12}V_3$, $\varepsilon_{13}V_2$, and $\varepsilon_{23}V_1$. At $\ell=0$ only $\varepsilon_{12}$ remains.

The odd collider normalization can be fixed by one nonzero component, since the conserved odd $JJT$ structure is unique. In Lorentzian coordinates $(t,x,y)$, put the two currents at $(0,0,1)$ and $0$, and the stress-tensor at $(0,0,2)$. Choose their polarizations to be $(0,1,0)$, $(1,0,-1)$, and $(1,0,1)$, respectively. The stress-tensor polarization is null. Direct substitution gives
\begin{equation}\label{eq:odd_normalization_component}
\frac{S_{1,L}^{(-)}}{P_{12}^{1/2}P_{13}^{5/2}P_{23}^{5/2}}=\frac18,
 \qquad G_{{\rm odd},L}=\frac1{64}.
\end{equation}
The second value follows from the odd tensor of~\cite{Chowdhury:2017vel}, which with the orientation of Section~\ref{sec:normalizations} is our $G_{\rm odd}$: at this configuration only its $Q_1^2S_1$ term (in the notation of that reference) survives. Thus $G_{\rm odd}$ is $1/8$ times our embedding tensor, and $\lambda_{1,L}^{(-)}=p_J/8$. Continuing the Euclidean determinant with $x^1=it$ multiplies it by $i$, giving the Euclidean coefficient in \eqref{eq:embedding_collider_conversion}.

\section{Supersymmetric current correlators}\label{appendix_susy_JJT}
In $\mathcal N=1$ superspace, the flavor-current multiplet $\mathcal L_\alpha$ and supercurrent multiplet $\mathcal J_{\alpha\beta\gamma}$ obey $D^\alpha\mathcal L_\alpha=0$ and $D^\alpha\mathcal J_{\alpha\beta\gamma}=0$. Their separated-point correlator $\langle\mathcal L\mathcal L\mathcal J\rangle$ has one allowed structure~\cite{Buchbinder:2021gwu}. Its bosonic $JJT$ component is therefore fixed up to the overall coefficient determined by the Ward identity. A free-field correlator suffices to find the tensor structure. The result also applies to flavor currents in theories with extended supersymmetry by restriction to an $\mathcal N=1$ subalgebra.

We use two free real scalar multiplets transforming as a doublet of $\mathrm{SO}(2)$. The two real scalars combine into a complex scalar, and the two Majorana fermions into a Dirac fermion. This is the field content of a free $\mathcal N=2$ chiral multiplet, viewed as an $\mathcal N=1$ theory. The scalar and fermion have equal flavor charge and equal unit-charge current two-point coefficient $C_J^{\rm free}=1/(8\pi^2)$. Consequently,
\begin{equation}\label{eq:JJT_free_calibration_app}
\langle JJT\rangle=\frac{C_J}{2}(G_{\rm s}+G_{\rm f}).
\end{equation}
This establishes \eqref{eq:susy_collider} at separated points.

To give the tensor explicitly, set $r_{ij}=|x_i-x_j|$ and
\begin{equation}
X=\frac{x_{13}}{r_{13}^2}-\frac{x_{23}}{r_{23}^2},\qquad
 n=\frac{X}{|X|}.
\end{equation}
Introduce
\begin{equation}\label{eq:ABCD_susy_app}
\begin{aligned}
A_{ab,cd}&=\delta_{ab}\left(n_cn_d-\frac{\delta_{cd}}3\right),\\
 B_{ab,cd}&=n_an_b\left(n_cn_d-\frac{\delta_{cd}}3\right),\\
 C_{ab,cd}&=\delta_{a(c}\delta_{d)b}-\frac13\delta_{ab}\delta_{cd},\\
 D_{ab,cd}&=n_an_{(c}\delta_{d)b}+n_bn_{(c}\delta_{d)a}
 -\frac23\delta_{cd}n_an_b.
\end{aligned}
\end{equation}
Parentheses denote normalized symmetrization. In this basis, with the common prefactor and index transport understood as in \eqref{eq:JJT_covariant_form_app}, the free-field tensors with unit Ward normalization are~\cite{Osborn:1993cr}
\begin{equation}\label{eq:free_tensor_calibration_app}
\begin{aligned}
t_{G_{\rm s}}&=\frac{3}{16\pi}(-A+3B+2C+2D),\\
 t_{G_{\rm f}}&=\frac{3}{16\pi}(-4A+4D).
\end{aligned}
\end{equation}
Thus the supersymmetric correlator is
\begin{align}\label{eq:JJT_covariant_form_app}
 \langle J_\mu(x_1)J_\nu(x_2)T_{\rho\sigma}(x_3)\rangle
 &=\frac{\lambda_{JJT}}{r_{12}r_{23}^3r_{31}^3}
 I_{\mu a}(x_{13})I_{\nu b}(x_{23})
 \hat t^{\rm susy}_{ab,\rho\sigma}(n),\\
 \hat t^{\rm susy}&=\frac14(-5A+3B+2C+6D),\label{eq:tsusy_app}\\
 \lambda_{JJT}&=\frac{3C_J}{8\pi}.\label{eq:lambda_JJT}
\end{align}
The two conservation constraints are $a=c/2-d$ and $b=3c/2$ for a general tensor $aA+bB+cC+dD$. The coefficients in \eqref{eq:tsusy_app} satisfy both. Its normalization can be checked without free fields: the dilation-flux integrand with one current at infinity is
\begin{equation}\label{eq:susy_ward_integrand_app}
n_cn_d I_{jb}(n)\hat t^{\rm susy}_{ib,cd}(n)
 =-\delta_{ij}-n_in_j.
\end{equation}
The angular integral is $-16\pi\delta_{ij}/3$, and \eqref{eq:T_Ward_sphere} requires it to equal $-2C_J\delta_{ij}/\lambda_{JJT}$.

The embedding numerator corresponding to this tensor is
\begin{equation}\label{eq:Qsusy_app}
\begin{aligned}
Q_{\rm susy}={}&{-}\frac74V_1V_2V_3^2
 +3(H_{13}V_2+H_{23}V_1)V_3
 +\frac52H_{12}V_3^2+2H_{13}H_{23}\\
 ={}&{-}\frac32S_1^{(+)}-\frac54S_2^{(+)}.
\end{aligned}
\end{equation}
The full correlator is $\lambda_{JJT}Q_{\rm susy}/(P_{12}^{1/2}P_{13}^{5/2}P_{23}^{5/2})$. Substituting the dictionary in Section~\ref{sec:SO3r_projection} gives
\begin{equation}\label{eq:Ssusy_app}
\begin{aligned}
\mathcal S_{\rm susy}={}&{-}7u_1u_2u_3^2
 -3u_3(B_{13}^2u_2+B_{23}^2u_1)
 +\frac52A_{12}^2u_3^2+\frac12B_{13}^2B_{23}^2.
\end{aligned}
\end{equation}

For $\mathcal N=2$, the $R$ current is the bottom component of the $\mathcal N=2$ supercurrent multiplet $\mathcal J$, so its $JJT$ correlator is determined by the unique supercurrent three-point structure~\cite{Buchbinder:2015qsa}. In a free chiral multiplet the scalar and fermion have $R$ charges $1/2$ and $-1/2$. The squared charges give equal contributions to $C_{J_R}$ and to the two free-field tensors. Hence
\begin{equation}\label{eq:RRT_covariant_form_app}
\langle J_RJ_RT\rangle=\frac{C_{J_R}}2(G_{\rm s}+G_{\rm f}).
\end{equation}
Equations~\eqref{eq:JJT_covariant_form_app}--\eqref{eq:lambda_JJT} apply with $C_J$ replaced by $C_{J_R}$. In particular, the superconformal $R$ current also has $(p_+,p_-)=(0,0)$.

\section{Polarizations and kinematic permutations}\label{ap:O3_O2}\label{appendix_orbits}\label{appendix_Res}
We use $\boldsymbol\ell^{\,p}$ for the spin-$\ell$ representation of $\mathrm O(3)$ with intrinsic tensor parity $p$. Thus $\mathbf1^+$ is a polar vector, and the central inversion acts on $\boldsymbol\ell^{\,p}$ by $p(-1)^\ell$. Under the $\mathrm O(2)$ fixing an axis,
\begin{equation}\label{eq:res_O3_O2}
\operatorname{Res}_{\mathrm O(2)}\boldsymbol\ell^{\,p}
 =\mathbf0^p\oplus\bigoplus_{m=1}^{\ell}\mathbf m.
\end{equation}
Here $\mathbf m$ pairs transverse charges $m$ and $-m$, which reflection interchanges. Only the charge-zero representation has a separate reflection-parity label. For a vector, \eqref{eq:res_O3_O2} is the decomposition into a longitudinal component and a transverse plane. At a generic four-point configuration, restriction to the reflection normal to the frame plane gives $2{\bullet}^+\oplus{\bullet}^-$.

The unsigned Klein orbits of the $q$ labels specify the supports of the invariant tensors. With $-1<0<1$, one choice of representatives is
\begin{equation}\label{eq:orbit_representatives}
\begin{split}
 \mathcal R_+=\{&(-1,-1,-1,-1),\ (-1,-1,-1,1),\ (-1,-1,0,0),\\
 &(-1,-1,1,1),\ (-1,0,-1,0),\ (-1,0,0,-1),\ (-1,0,0,1),\\
 &(-1,0,1,0),\ (-1,1,-1,1),\ (-1,1,0,0),\ (-1,1,1,-1),\\
 &(-1,1,1,1),\ (0,0,0,0),\ (0,0,1,1),\ (0,1,0,1),\\
 &(0,1,1,0),\ (1,1,1,1)\},\\
 \mathcal R_-=\{&(-1,-1,-1,0),\ (-1,-1,0,1),\ (-1,0,-1,1),\\
 &(-1,0,0,0),\ (-1,0,1,-1),\ (-1,0,1,1),\ (-1,1,0,1),\\
 &(-1,1,1,0),\ (0,0,0,1),\ (0,1,1,1)\}.
\end{split}
\end{equation}
The tensor on each support is the compensated average \eqref{eq:q_orbit_sym}, including its phases.

The collinear charge-zero multiplicities can be found without enumerating tensors. Before the kinematic projection, the charge-zero coefficient of $(u+1+u^{-1})^4$ is $19$. Reflection has trace $1$ on this space, so its even and odd parts have dimensions $10$ and $9$. An ordinary double transposition has trace $3$ on the charge-zero space: its fixed words are $(m,m,-m,-m)$ with $m=-1,0,1$. Composing it with reflection has trace $9$. The ordinary permutation traces on the two parity sectors are therefore $6$ and $-3$. The physical odd action is twisted by the character $(1,-1,1,-1)$ on $(e,(12)(34),(13)(24),(14)(23))$. Thus the invariant charge-zero dimensions are
\begin{equation}\label{eq:collinear_singlet_counts}
n_+^{(0)}=\frac{10+6+6+6}{4}=7,\qquad
 n_-^{(0)}=\frac{9+3-3+3}{4}=3.
\end{equation}
The twist comes from the frame-restoring rotations in \eqref{eq:q_basis_perm_action}.

For comparison, the bulk conservation count uses the effective $\mathrm O(1)$ polarization $r=\bullet^+\oplus\bullet^-$, obtained by subtracting the scalar divergence from the vector. Its fourfold tensor product has eight states of each parity. The traces of a double transposition are $4$ and $0$, giving $(8+3\cdot4)/4=5$ even and $8/4=2$ odd bulk functions. The collinear recurrence below determines the initial data needed in addition to these bulk functions.

For spin two, the generic reflection representation is $3{\bullet}^+\oplus2{\bullet}^-$. Its fourth power has $(5^4+1)/2=313$ even and $(5^4-1)/2=312$ odd states. The double-transposition traces are $25$ and $0$, giving $97$ even and $78$ odd Klein invariants. On the line, the charge-zero coefficient of $(u^2+u+1+u^{-1}+u^{-2})^4$ is $85$. A reflection, an ordinary double transposition, and their product have traces $1$, $5$, and $25$, respectively. Applying the same compensator signs as in \eqref{eq:collinear_singlet_counts} gives
\begin{equation}\label{eq:stress_collinear_count}
n_{T,+}^{(0)}=\frac{43+15+15+15}{4}=22,\qquad
 n_{T,-}^{(0)}=\frac{42+10-10+10}{4}=13.
\end{equation}
The even count agrees with the stress-tensor analysis of~\cite{Dymarsky:2017yzx}. The odd count depends on the frame-restoring rotations: omitting them would give only three singlets.

\section{Conservation and crossing in the conformal frame}\label{appendix_pointfdofs}
\subsection{Conservation in the spinor frame}\label{app:A,B,C,N}
Write the moving point as $(t,x,y)$ before setting $y=0$. For the polarization \eqref{eq:spinor_pol_4pt}, a vector polynomial satisfies
\begin{equation}
\partial_\xi^2J(w)=J_t+J_x,\qquad
 \partial_\eta^2J(w)=J_t-J_x,\qquad
 \partial_\xi\partial_\eta J(w)=J_y.
\end{equation}
The divergence in the metric $(-,+,+)$ is $-\partial_tJ_t+\partial_xJ_x+\partial_yJ_y$. Since $z=x-t$ and $\bar z=x+t$, its first two terms give
$\partial_\xi^2\partial_z-\partial_\eta^2\partial_{\bar z}$.

A boost in the $(t,y)$ plane fixes the other three insertions, which lie on the $x$ axis. Its action on all polarizations is generated by $K/2$, with $K$ defined in \eqref{eq:spinor_conservation_operators}. Covariance at $y=0$ gives
\begin{equation}
t\partial_yG+\frac12KG=0,\qquad
 \partial_yG=\frac{KG}{z-\bar z}.
\end{equation}
Substitution into the remaining divergence gives \eqref{eq:GN_leg2_conservation}. The order of the operators matters: $\partial_{\xi_2}\partial_{\eta_2}$ acts on $KG$, including the spinor at the conserved insertion. Multiplying by $2Y=z-\bar z$ yields \eqref{ABC}.

This derivation uses the full frame correlator \eqref{eq:g0_def}. Removing a scalar prefactor or using coordinate-dependent orbit tensors conjugates the differential operator and introduces zeroth-order terms. Conservation at the other insertions follows because each insertion is related to the second by a compensated Klein permutation.

\subsection{Four currents}
The crossing derivatives depend on the formal Taylor data near $X=Y=0$, away from coincident insertions. We count these data by solving the transverse recurrence. Let $\mathscr V$ be the $81$-dimensional polynomial space spanned by \eqref{eq:q_monomial_def}. On it define
\begin{equation}
F[q]=[-q],\qquad P[q]=(-1)^{\sum_iq_i}[q],\qquad C=\frac14K^2.
\end{equation}
Here $F$ is the exchange of Section~\ref{sec:4pt_structures} and $P$ is spacetime parity. The eigenvalues of $K/2$ are the analytically continued transverse charges $m=-4,\ldots,4$. A smooth component of charge $m$ begins at transverse degree $|m|$ and has powers $|m|+2j$. This is the restriction to the frame of the usual expansion in the two Cartesian coordinates transverse to the line.

Let $\Pi_0=\mathcal P_{\rm kin}|_{Y=0}$ be the compensated Klein projector on the line, with the signs in \eqref{eq:q_basis_perm_action}. The space available for a new Taylor coefficient at transverse degree $k$, in spacetime parity $p=\pm1$, is
\begin{equation}\label{eq:Ek_definition}
E_k^p=\operatorname{im}\Pi_0\ \cap\ker(P-p)\ \cap\ker(F-(-1)^k)
 \ \cap\ker\prod_{m=0}^{k}(C-m^2).
\end{equation}
The $F$ condition selects the allowed charge parity. In particular, $E_0^p$ is the charge-zero space counted in \eqref{eq:collinear_singlet_counts}. The higher-degree spaces have dimensions
\begin{equation}\label{eq:Ek_dimensions}
\begin{aligned}
\dim E_k^+&=7,4,11,5,12,5,12,5,\ldots,\\
 \dim E_k^-&=3,4,5,5,5,5,5,5,\ldots
 \qquad(k=0,1,2,\ldots).
\end{aligned}
\end{equation}
These dimensions follow by diagonalizing $K$ with $\xi_i^\pm=\xi_i\pm\eta_i$: $K=\sum_i(\xi_i^+\partial_{\xi_i^+}-\xi_i^-\partial_{\xi_i^-})$. Project the degree-two polynomials at each insertion with $\Pi_0$, $P$, and $F$, and retain total charges $|m|\leq k$. The spaces stabilize separately at even and odd $k$ once $k\geq4$.

For the leading homogeneous Taylor term of total degree $n$, write
\begin{equation}
G_n=\sum_{k=0}^{n}\frac{X^{n-k}}{(n-k)!}Y^kv_k,\qquad v_k\in E_k^p.
\end{equation}
Conservation becomes the finite recurrence
\begin{equation}\label{eq:indicial_recurrence}
M_kv_k+Av_{k-1}=0,\qquad
 M_k=(kB+R)|_{E_k^p},\qquad v_{-1}=0.
\end{equation}
The operators $A,B,R$ in \eqref{eq:spinor_conservation_operators} map to the $27$-dimensional space with spin zero at insertion 2. Table~\ref{tab:recurrence_ranks} gives the ranks and new compatibility conditions.
\begin{table}[tp]
\centering
\begin{tabular}{lcccc}
\toprule
Sector and transverse order&$\dim E_k$&$\operatorname{rank}M_k$&$\dim\ker M_k$&New constraints\\
\midrule
Even, $k=1$&4&4&0&0\\
Even, $k=2$&11&6&5&0\\
Even, odd $k\geq3$&5&5&0&0\\
Even, even $k\geq4$&12&7&5&0\\
\midrule
Odd, $k=1$&4&2&2&1\\
Odd, even $k\geq2$&5&5&0&0\\
Odd, odd $k\geq3$&5&3&2&0\\
\bottomrule
\end{tabular}
\caption{Conservation recurrence. The last column counts conditions on earlier data that do not already follow from earlier recurrence equations.}
\label{tab:recurrence_ranks}
\end{table}

The ranks follow from the action of $K$ on a monomial,
\begin{equation}\label{eq:K_monomial_action}
K[q]=\sum_{i=1}^4\big((1-q_i)[q+e_i]+(1+q_i)[q-e_i]\big),
\end{equation}
where out-of-range terms vanish. On leg 2, the degree-two factors are $(\xi_2^2,\xi_2\eta_2,\eta_2^2)$. Their images under $A$, $B$, and $\partial_{\xi_2}\partial_{\eta_2}$ are $(2,0,-2)$, $(2,0,2)$, and $(0,1,0)$, respectively, with the factors at the other insertions unchanged. These rules and \eqref{eq:Ek_definition} specify every matrix entry in the table.

For the stabilized spaces, row reduction at symbolic $k$ gives ranks $7,5$ in the even sector for even and odd $k$, and $5,3$ in the odd sector. Nonzero maximal minors, up to nonzero constant factors and choices of basis, can be taken proportional to
\begin{equation}\label{eq:recurrence_minors}
\begin{aligned}
&k^2(k+1)^3(k+3),\quad (k+1)^2(k+3),
 &&p=+1,\\
 &k^3(k+2),\quad k(k+2)^2,
 &&p=-1.
\end{aligned}
\end{equation}
All larger minors vanish. None of these minors vanishes at the positive orders to which it applies. The low orders are obtained directly from the same monomial rules.

At first order, let the columns of $I_0$ and $I_1$ be bases of $E_0^p$ and $E_1^p$, and let the rows of $L_1$ be a basis of the left kernel of $(B+R)I_1$. The matrix $L_1AI_0$ has rank zero in the even sector and rank one in the odd sector. The latter is a first-order equation on the three collinear functions, leaving two functions and one integration constant. We establish below that no new compatibility conditions occur at higher orders in the full equations.

In the coordinates \eqref{eq:odd_line_coordinates}, this first-order compatibility condition is \eqref{eq:odd_line_ode}. Its terms without a derivative come from the coordinate dependence of the kinematic phases, which enters through the change of basis \eqref{eq:kinematic_trivialization} below, as in the stress-tensor system \eqref{eq:stress_line_system}. Its solution is given in \eqref{eq:odd_line_integral}.

For the full Taylor recursion, derivatives of the coordinate-dependent kinematic projector supply known terms from lower total degrees. To include these terms, we make the projector constant by the analytic diagonal change of basis
\begin{equation}\label{eq:kinematic_trivialization}
D[q]=U^{-a/2}V^{-b/2}[q],\qquad G=DH,
\end{equation}
with $a,b,U,V$ as in \eqref{eq:kinematic_phases}. Then $D^{-1}\mathcal P_{\rm kin}D=\Pi_0$ and $D=1$ at $Y=0$. The coefficient of $Y^r$ in $D$ changes transverse charge by at most $r$, and the same holds for $D^{-1}$. Hence this change of basis preserves the smooth Taylor filtration. Conservation and smoothness are conjugated by the same $D$.

To establish compatibility of the full equations, let $\mathcal D_i$ denote the divergence at insertion $i$ before fixing the frame, and set $\mathcal E=\mathcal D_2G$. This is a covariant tensor of spins $(1,0,1,1)$ and dimensions $(2,3,2,2)$. For each $i\ne2$, let $\pi_i$ be the double transposition exchanging $2$ and $i$. Kinematic invariance gives $\pi_i\mathcal E=\mathcal D_iG$. Since divergences at distinct insertions commute,
\begin{equation}\label{eq:double_divergence_identity}
\mathcal B_i\mathcal E\equiv(1-\pi_i)\mathcal D_2\pi_i\mathcal E=0.
\end{equation}
Each permutation here acts with the weights and spins of its operand. In particular, the outer permutation exchanges the two scalar divergence insertions. These are exact differential identities, including the coordinate-dependent frame factors.

Suppose the conservation residual vanishes through transverse order $k-2$, so $\mathcal E=Y^{k-1}e_k(X)+\bigO(Y^k)$. Smoothness puts $e_k$ in a space $W_k^p$ of three-vector polynomials, whose monomials are $\prod_{i\ne2}\xi_i^{1+q_i}\eta_i^{1-q_i}$. This space is defined as in \eqref{eq:Ek_definition}, with no Klein projection, parity $(-1)^{3-\sum_{i\ne2}q_i}=p$, $F$ eigenvalue $(-1)^k$, and charges $|m|\leq k-1$. The $F$ sign includes the transformation of the divergence. The leading parts of \eqref{eq:double_divergence_identity} give
\begin{equation}\label{eq:residual_identity_symbol}
\mathcal C_{i,k}e_k=0,\qquad
 \mathcal C_{i,k}=(1-\pi_{i,0})\big((k-1)B+R\big)\pi_{i,0},
\end{equation}
up to a nonzero scalar factor. In this formula $B$ and $R$ act on the permuted three-vector polynomial, and the outer permutation acts on the two-vector output. The subscript $0$ means evaluation at $Y=0$. The dimension factors in the inner permutation are nonzero for $0<\chi<1$ and do not affect the kernel. Let $\mathcal C_k$ stack these three maps. The same monomial rules used above give
\begin{equation}\label{eq:residual_identity_ranks}
\begin{array}{c|cccc}
 k&\dim W_k^+&\operatorname{rank}\mathcal C_k^+
 &\dim W_k^-&\operatorname{rank}\mathcal C_k^-\\ \hline
 1&4&0&3&0\\
 2&6&0&6&1\\
 \text{odd }k\geq3&7&2&6&3\\
 \text{even }k\geq4&7&0&7&2
\end{array}
\end{equation}
For the stabilized nonzero ranks, maximal minors are proportional to $k$ in the even sector at odd $k$, and to $k^2$ and $k^2(k-1)$ in the odd sector at even and odd $k$, respectively. They never vanish at the indicated orders. Moreover, $\mathcal C_kM_k=0$. Comparing \eqref{eq:residual_identity_ranks} with Table~\ref{tab:recurrence_ranks} proves
\begin{equation}\label{eq:residual_exactness}
\ker(\mathcal C_k|_{W_k^p})=\operatorname{im}M_k
\end{equation}
for every $k\geq2$, and also for $p=+1$, $k=1$. The only exception is $p=-1$, $k=1$, where the quotient has dimension one and gives \eqref{eq:odd_line_ode}.

This proves solvability at each step of the full transverse recursion. Once the lower residuals vanish, the exact identities force the next residual into $\ker\mathcal C_k$. Equation~\eqref{eq:residual_exactness} then allows it to be canceled by the next coefficient, whose ambiguity is precisely $\ker M_k$. Thus the coordinate-dependent terms cannot impose further constraints on the free data. The argument applies with coefficients that are formal series in $X$, and hence to every total Taylor order.

There are seven free even functions at $k=0$ and five more at each positive even $k$. Grouping five of the collinear functions with the transverse towers leaves five bulk functions and two line functions. In the odd sector there are two collinear functions and one constant, followed by two free functions at each positive odd $k$. This gives two bulk functions beginning at order $Y$, two line functions, and one constant. The generating series for the number $h_p(n)$ of new coefficients at total degree $n$ are
\begin{equation}\label{eq:jet_hilbert_series}
\begin{aligned}
\sum_{n\geq0}h_+(n)t^n&=\frac5{(1-t)(1-t^2)}+\frac2{1-t},\\
 \sum_{n\geq0}h_-(n)t^n&=\frac{2t}{(1-t)(1-t^2)}+\frac2{1-t}+1.
\end{aligned}
\end{equation}
Summing through degree $\Lambda$ yields \eqref{eq:correlator_jet_counts}.

Finally, define the crossing action on the polarization polynomials
\begin{equation}
S[q]=(-1)^{\sum_iq_i}[q_3q_2q_1q_4].
\end{equation}
On total degree $n$, the full crossing action is $(-1)^nS$. Applying the same monomial projection gives the following eigenvalue multiplicities for $S$:
\begin{equation}\label{eq:crossing_eigenspaces}
\begin{aligned}
E_0^+ &: (5,2),& E_0^- &: (1,2),\\
 \ker M_{2j}^+ &: (4,1)\quad(j\geq1),&
 \ker M_{2j+1}^- &: (0,2)\quad(j\geq0).
\end{aligned}
\end{equation}
The entries in each pair are the dimensions with eigenvalues $(+1,-1)$. A nonzero row $\lambda$ spanning the row space of $L_1AI_0$ is invariant under the induced action of $S$ on $E_0^-$. Its integration constant, specified at $X=0$, is therefore crossing even. The other two odd collinear coordinates are crossing odd. In the even sector, subtracting the $(4,1)$ bulk values from the $(5,2)$ collinear space leaves line multiplicities $(1,1)$.

The explicit components in Table~\ref{tab:crossing_components} can be checked on these same spaces. Its five even bulk coordinates restrict to a nonsingular map on $\ker M_k^+$ at each positive even order. The two odd bulk coordinates do so on $\ker M_k^-$ at each odd order. In row-reduced kernel bases the stabilized determinants are proportional to $k+1$ and $1/(k+2)$, respectively, and the low-order maps are also nonsingular. At $k=0$, the five even bulk values and two even line coordinates span $E_0^+$. The two odd line coordinates, together with the integration-constant coordinate, span $E_0^-$. Thus the listed components parametrize all the free data, with the crossing signs just computed.

These calculations apply to successive quotients of the Taylor data. Since crossing is an involution, an invariant complement to each preserved subspace can be chosen by averaging any projector with its crossing conjugate. Lower-degree mixing thus does not change the eigenvalue counts. Each independent equation is a negative eigenvector of the full crossing action. The even bulk coordinates give one condition at even $X$ order and four at odd $X$ order. Their two line coordinates give one at each order. In the odd bulk sector the eigenvalue $-1$ of $S$ cancels the odd transverse-degree sign, so both equations select odd $X$ orders. The two odd line equations select even $X$ orders, and the integration constant gives none. This proves the equation counts in Table~\ref{tab:fdof_summary} and \eqref{eq:crossing_jet_counts}.

\subsection{Four stress tensors}\label{app:stress_counts}
For spin two, replace the monomials in \eqref{eq:q_monomial_def} by $\prod_i\xi_i^{2+q_i}\eta_i^{2-q_i}$, with $q_i=-2,\ldots,2$. The conservation operators and kinematic phases are unchanged. The spinor derivatives lower the spin at insertion 2 from two to one. In particular, the divergence residual has spins $(2,1,2,2)$, and its double divergences obey \eqref{eq:double_divergence_identity}.

It is convenient to evaluate the recurrence in a transverse-charge basis. With $\xi_i^\pm=\xi_i\pm\eta_i$ and external spins $\ell_i$, define
\begin{equation}\label{eq:stress_weight_basis}
|\mathbf m\rangle=\prod_i (\xi_i^+)^{\ell_i+m_i}(\xi_i^-)^{\ell_i-m_i},
 \qquad \frac K2|\mathbf m\rangle=m|\mathbf m\rangle,
 \qquad m=\sum_i m_i.
\end{equation}
Spacetime reflection sends $\mathbf m$ to $-\mathbf m$. The compensated permutations $(12)(34)$ and $(14)(23)$ also reverse all weights after permuting the legs, whereas $(13)(24)$ only permutes them. For four spin-two insertions, $E_k^p$ is therefore obtained by averaging the words with $|m|\leq k$ and $m\equiv k\pmod2$ over these permutations and projecting onto spacetime parity $p$.

The matrices can be obtained directly from
\begin{equation}\label{eq:stress_weight_recurrence}
\begin{aligned}
A|\mathbf m\rangle&=4(\ell_2^2-m_2^2)|\mathbf m\rangle_{\ell_2-1},\\
 (kB+R)|\mathbf m\rangle
 &=2(k+m)(\ell_2+m_2)(\ell_2+m_2-1)
       |\mathbf m-e_2\rangle_{\ell_2-1}\\
 &\quad+2(k-m)(\ell_2-m_2)(\ell_2-m_2-1)
       |\mathbf m+e_2\rangle_{\ell_2-1}.
\end{aligned}
\end{equation}
Here $|\mathbf m\rangle_{\ell_2-1}$ is the vector \eqref{eq:stress_weight_basis} with $\ell_2$ replaced by $\ell_2-1$. Terms outside the output weight range vanish. These rules also determine the double-divergence symbol $\mathcal C_k$. Its domain $W_k^p$ consists of residual words with $|m|\leq k-1$, $m\equiv k-1\pmod2$, and spacetime parity $p$, without a Klein projection. For a compensated double transposition acting on unequal spins, the weight reversal carries the additional factor $(-1)^{\sum_i\ell_i}$.

The ranks are shown in Table~\ref{tab:stress_recurrence}. At each $k\geq2$, they obey
\begin{equation}
\dim W_k^p=\operatorname{rank}M_k^p+
                  \operatorname{rank}\mathcal C_k^p.
\end{equation}
Since $\mathcal C_kM_k=0$, the double-divergence identities imply, as for currents, that no further compatibility conditions arise. The stabilized ranks can be checked at symbolic $k$ using \eqref{eq:stress_weight_recurrence}: one can choose maximal minors with no zeros at even $k\geq8$ or odd $k\geq7$, and all larger minors vanish. The lower orders follow by substituting the indicated integer values. There are five free coefficients at every positive even order in the even sector and two at every positive odd order in the odd sector.

\begin{table}[tp]
\centering
\begin{tabular}{ccc}
\toprule
$k$&Even&Odd\\
\midrule
1&$(20,20,28,0)$&$(20,18,27,0)$\\
2&$(42,37,52,15)$&$(29,29,52,23)$\\
3&$(33,33,71,38)$&$(33,31,70,39)$\\
4&$(53,48,83,35)$&$(37,37,83,46)$\\
5&$(38,38,90,52)$&$(38,36,89,53)$\\
6&$(57,52,93,41)$&$(39,39,93,54)$\\
Odd $k\geq7$&$(39,39,94,55)$&$(39,37,93,56)$\\
Even $k\geq8$&$(58,53,94,41)$&$(39,39,94,55)$\\
\bottomrule
\end{tabular}
\caption{Spin-two recurrence ranks $(\dim E_k,\operatorname{rank}M_k,\dim W_k,\operatorname{rank}\mathcal C_k)$. The collinear spaces have dimensions $\dim E_0^+=22$ and $\dim E_0^-=13$.}
\label{tab:stress_recurrence}
\end{table}

The first transverse equation requires the coordinate-dependent phases. Write $G=DH$ as in \eqref{eq:kinematic_trivialization}, $\chi=X+1/2$, and $H=H_0(\chi)+YH_1(\chi)+\cdots$. On the original $q$ basis,
\begin{equation}
D=1+YD_1+\bigO(Y^2),\qquad
 D_1[q]=\left[\frac{a}{2(1-\chi)}-\frac{b}{2\chi}\right][q].
\end{equation}
If $I_0$ and $I_1$ span $E_0^p$ and $E_1^p$, and $L_1$ spans the left kernel of $(B+R)I_1$, the compatibility equation on $H_0=I_0h$ is
\begin{equation}\label{eq:stress_line_system}
Qh'+Zh=0,\qquad
 Q=L_1AI_0,\qquad Z=L_1(B+R)D_1I_0.
\end{equation}
This is a first-order system with rational coefficients in $\chi$. To construct it entirely in the basis \eqref{eq:stress_weight_basis}, replace each $q_i$ in $D_1$ by
\begin{equation}
q_i|\mathbf m\rangle
 =\frac12\big[(\ell_i-m_i)|\mathbf m+e_i\rangle
              +(\ell_i+m_i)|\mathbf m-e_i\rangle\big].
\end{equation}
In the even sector, $\operatorname{rank}Q=\operatorname{rank}(Q\ Z)=8$. Thus the $22$ line components give $14$ arbitrary functions and eight constants. Five functions join the positive even transverse orders to form the bulk functions, leaving nine line functions.

In the odd sector, the corresponding ranks are $8$ and $9$. One combination of \eqref{eq:stress_line_system} is therefore algebraic. If $\lambda Q=0$ denotes this combination, the condition is $(\lambda Z)h=0$. Choose a basis $V(\chi)$ of its $12$-dimensional kernel and set $h=V\widetilde h$. Both the derivative matrix $QV$ and the augmented matrix $(QV\quad QV'+ZV)$ have rank seven, leaving five arbitrary line functions and seven integration constants. The two bulk functions begin at order $Y$. Dropping $Z$ would miss the algebraic condition and incorrectly retain an eighth constant.

Finally, crossing acts on the weight words by $S|m_1m_2m_3m_4\rangle=|{-m_3},-m_2,-m_1,-m_4\rangle$, together with $(X,Y)\mapsto(-X,-Y)$. At $\chi=1/2$, the even collinear space has eigenvalue multiplicities $(14,8)$, and the directions corresponding to its $14$ arbitrary functions have multiplicities $(10,4)$. The remaining constants consequently have multiplicities $(4,4)$. Subtracting the bulk multiplicities $(4,1)$ from $(10,4)$ gives line multiplicities $(6,3)$. In the odd sector, the algebraic condition removes one crossing-odd direction from the original $(5,8)$ collinear space. The directions corresponding to its five arbitrary functions are all crossing odd, leaving constant multiplicities $(5,2)$. The two free coefficients at positive odd transverse order have $S=-1$, as for currents. This proves the crossing counts in Table~\ref{tab:extension_counts}.

For Taylor jets that obey all these compatibility conditions, the conserved dimensions through total order $\Lambda$ are
\begin{equation}\label{eq:stress_jet_counts}
\begin{aligned}
d_{T,+}(\Lambda)&=5N_e(\Lambda)+9(\Lambda+1)+8,\\
 d_{T,-}(\Lambda)&=2N_e(\Lambda-1)+5(\Lambda+1)+7.
\end{aligned}
\end{equation}
In particular, the odd value at $\Lambda=0$ is $12$. A truncation made before the first transverse equation is imposed would still contain $13$ collinear values.

\section{Singlet dimensions at fixed flavor number}\label{app:twoloop}
\allowdisplaybreaks[2]
We derive the two-loop fermion bilinear dimensions and scalar gauge contributions in \eqref{eq:twoloop_F}--\eqref{eq:twoloop_adjoint} from the ultraviolet logarithms of massive self-energies. Appendix~\ref{app:fermion_fourloop} extends the singlet fermion calculation to four loops and fixes \eqref{eq:d4_exact}.

\subsection{Conventions and Feynman rules}\label{app:rules}
We work in Euclidean signature with $\gamma_\mu=\sigma_\mu$, $\varepsilon^{123}=1$, weight $e^{-S}$, and
\begin{align}
S^\psi&=\int d^{3}x\,\sum_{i=1}^{N_{\rm f}^{\psi}}\bar\psi_i\big(\gamma_\mu(\partial_\mu-ia_\mu)+m\big)\psi_i
-\frac{ik}{4\pi}\int d^{3}x\,\varepsilon^{\mu\nu\rho}a_\mu\partial_\nu a_\rho,\label{eq:SF}\\
S^\phi&=\int d^{3}x\,\sum_{i=1}^{N_{\rm f}^{\phi}}\Big(\big|(\partial_\mu-ia_\mu)\phi_i\big|^{2}+m^{2}|\phi_i|^{2}\Big)
-\frac{ik}{4\pi}\int d^{3}x\,\varepsilon^{\mu\nu\rho}a_\mu\partial_\nu a_\rho,\label{eq:SB}
\end{align}
with the scalar mass and quartic coupling tuned to the tricritical surface. A sextic coupling $\lambda_6=\bigO(g^2)$ contributes only a product of tadpoles at this order, with no ultraviolet logarithm. Terms of order $\lambda_6^2$ and $g^2\lambda_6$ enter at higher orders. The existence of a fixed point is discussed in Section~\ref{sec:fixed_flavor}.

\begin{figure}[tp]
\centering
\begin{tikzpicture}[scale=1]
\begin{scope}
\draw[tlfermion] (0,0)--(1.6,0); \node[tllab,above] at (0.8,0.05){$p$};
\node[right] at (1.9,0){$\displaystyle S(p)=\frac{-i\slashed p+m}{p^{2}+m^{2}}$};
\end{scope}
\begin{scope}[xshift=7.6cm]
\draw[tlscalar] (0,0)--(1.6,0); \node[tllab,above] at (0.8,0.05){$p$};
\node[right] at (1.9,0){$\displaystyle G(p)=\frac{1}{p^{2}+m^{2}}$};
\end{scope}
\begin{scope}[yshift=-1.3cm]
\draw[tlphoton] (0,0)--(1.6,0); \node[tllab,above] at (0.8,0.12){$q$};\node[tllab,below] at (0,-0.08){$\nu$};\node[tllab,below] at (1.6,-0.08){$\mu$};
\node[right] at (1.9,0){$\displaystyle D_{\mu\nu}(q)=\frac{g}{|q|}\,\varepsilon_{\mu\nu\rho}\hat q_\rho$};
\end{scope}
\begin{scope}[xshift=7.6cm,yshift=-1.3cm]
\draw[tlfermion] (0,-0.1)--(0.8,-0.1); \draw[tlfermion] (0.8,-0.1)--(1.6,-0.1); \draw[tlphoton] (0.8,-0.1)--(0.8,0.6);
\node[tlvtx] at (0.8,-0.1){}; \node[tllab,right] at (0.8,0.5){$\mu$};
\node[right] at (1.9,0){$+\,i\gamma_\mu$};
\end{scope}
\begin{scope}[yshift=-2.8cm]
\draw[tlscalar] (0,-0.1)--(0.8,-0.1); \draw[tlscalar] (0.8,-0.1)--(1.6,-0.1); \draw[tlphoton] (0.8,-0.1)--(0.8,0.6);
\node[tlvtx] at (0.8,-0.1){}; \node[tllab,right] at (0.8,0.5){$\mu$}; \node[tllab,below] at (0.35,-0.12){$p$};\node[tllab,below] at (1.3,-0.12){$p'$};
\node[right] at (1.9,0){$+\,(p+p')_\mu$};
\end{scope}
\begin{scope}[xshift=7.6cm,yshift=-2.8cm]
\draw[tlscalar] (0,-0.1)--(0.8,-0.1); \draw[tlscalar] (0.8,-0.1)--(1.6,-0.1);
\draw[tlphoton] (0.8,-0.1)--(0.35,0.6); \draw[tlphoton] (0.8,-0.1)--(1.25,0.6);
\node[tlsg] at (0.8,-0.1){}; \node[tllab,left] at (0.4,0.55){$\mu$}; \node[tllab,right] at (1.2,0.55){$\nu$};
\node[right] at (1.9,0){$-\,2\delta_{\mu\nu}$};
\end{scope}
\begin{scope}[yshift=-4.1cm]
\draw[tlfline] (0,0)--(1.6,0); \tlmins{0.8,0}
\node[right] at (1.9,0){\parbox{12.2cm}{\small\raggedright term linear in $m$ ($m^{2}$ for scalars) of the massive propagator, summed over all
internal massive lines, including those of closed loops (Appendix~\ref{app:mass})}};
\end{scope}
\end{tikzpicture}
\caption{Feynman rules. Solid lines are Dirac fermions, dashed lines are complex scalars, and wavy lines are the Chern--Simons field. $\int_q\equiv\int \frac{d^{3}q}{(2\pi)^{3}}$. Each closed matter loop carries a factor
$N_{\rm f}$, and a closed fermion loop an additional $-1$ and a trace.}\label{fig:rules}
\end{figure}
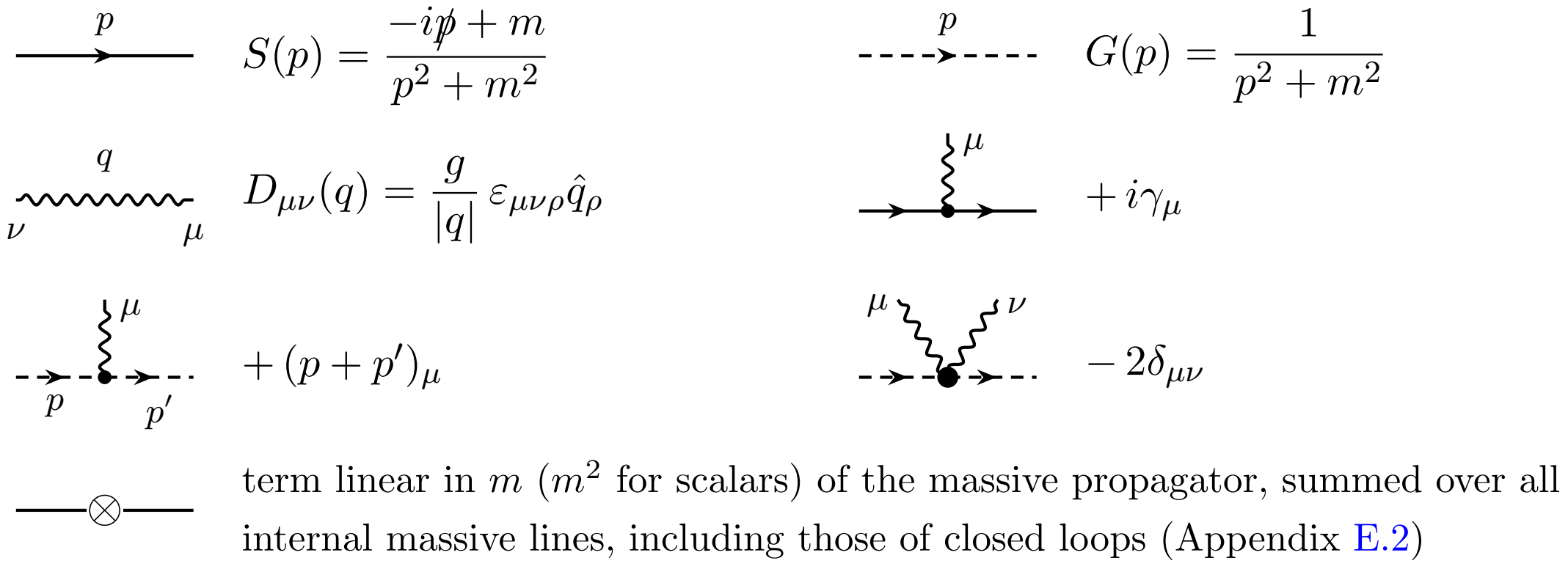

In \eqref{eq:SF} and \eqref{eq:SB}, $k$ denotes $k^\psi$ and $k^\phi$. With $x^1=it$ in the orientation $(t,x,y)$, both Chern--Simons terms continue to the Lorentzian term $\frac{k}{4\pi}\varepsilon^{\mu\nu\rho}a_\mu\partial_\nu a_\rho$, so $k$ is the level $k'$ of \eqref{eq:CS_Lagrangian} at rank one. The fermionic level is the parity-symmetric one of Section~\ref{sec:conventions}, so the massive phases have levels $k\pm N_{\rm f}^{\psi}/2$ (Appendix~\ref{app:oneloop}). We write
\begin{equation}
\begin{gathered}
 g=\frac{2\pi}{k},\qquad
 E_{\mu\nu}(q)=\varepsilon_{\mu\nu\rho}\hat q_\rho,\qquad
 P_{\mu\nu}(q)=\delta_{\mu\nu}-\hat q_\mu\hat q_\nu,\\
 E^2=-P,\qquad EP=E.
\end{gathered}
\end{equation}
Fourier modes are defined by $a_\mu(x)=\int_q e^{iq\cdot x}a_\mu(q)$, and likewise for the matter currents. In momentum space the Chern--Simons action then reads $\tfrac12\int_q a_\mu(-q)\,K^{\rm CS}_{\mu\nu}(q)\,a_\nu(q)$,
with kernel $K^{\rm CS}_{\mu\nu}=-\frac{|q|}{g}E_{\mu\nu}$. Inverting on the transverse subspace gives the Landau-gauge propagator
\begin{equation}
D_{\mu\nu}(q)\equiv\langle a_\mu(q)a_\nu(-q)\rangle=\frac{g}{|q|}\,E_{\mu\nu}(q).
\label{eq:Dcs}
\end{equation}
A photon line connecting an earlier vertex (index $\beta$) to a later vertex (index $\alpha$) along a
matter line, with momentum $q$ re-entering at the later vertex, carries $D_{\alpha\beta}(q)$. The
remaining rules are collected in Figure~\ref{fig:rules}. Self-energies are defined by
\begin{equation}
G_\psi^{-1}(p)=i\slashed p+m-\Sigma_\psi(p),\qquad G_\phi^{-1}(p)=p^{2}+m^{2}-\Sigma_\phi(p).
\end{equation}
 
The three-dimensional gamma-matrix identities are
\begin{equation}\label{eq:gammaids}
\begin{aligned}
 \gamma_\mu\gamma_\nu&=\delta_{\mu\nu}+i\varepsilon_{\mu\nu\rho}\gamma_\rho,\\
 \gamma_\alpha\gamma_\lambda\gamma_\beta\,\varepsilon_{\alpha\beta\rho}
 &=-2i\,\delta_{\lambda\rho},&
 \gamma_\alpha\gamma_\beta\,\varepsilon_{\alpha\beta\rho}&=2i\gamma_\rho,\\
 \gamma_\alpha\gamma_\lambda\gamma_\beta P_{\alpha\beta}
 &=-2\hat q_\lambda\hat{\slashed q},&
 \gamma_\alpha\gamma_\beta P_{\alpha\beta}&=2,
\end{aligned}
\end{equation}
together with $\operatorname{tr}(\gamma_\mu\gamma_\nu\gamma_\rho)=2i\varepsilon_{\mu\nu\rho}$. To extract the ultraviolet logarithms, we use the angular average $\langle\hat q_\mu\hat q_\nu\rangle=\delta_{\mu\nu}/3$ and the integrals
\begin{equation}\label{eq:integrals}
\begin{gathered}
 \int_q\frac{1}{|q|^3}\ \longrightarrow\,
 \frac{1}{2\pi^2}\ln\frac{\Lambda}{\mu_{\rm IR}},\\
 \int_q\frac{1}{q^2(p-q)^2}=\frac{1}{8|p|},\qquad
 \int_q\frac{q_\rho}{q^2(p-q)^2}=\frac{p_\rho}{16|p|}.
\end{gathered}
\end{equation}
An external momentum or mass, $\mu_{\rm IR}$ in \eqref{eq:integrals}, regulates the infrared when we extract the ultraviolet logarithm. Scaleless integrals vanish in dimensional regularization, and local counterterms remove power divergences.
 
\subsection{Dimensions from mass insertions}\label{app:mass}
Since the singlet bilinear is the mass operator, its dimension follows from the logarithms of the
self-energy of the massive theory. For fermions write
\begin{equation}
\Sigma_\psi=z_\psi\,i\slashed p\,\ln\frac{\Lambda}{|p|}
+z_m\,m\ln\frac{\Lambda}{|m|}+\text{finite}.
\end{equation}
Then $G_\psi^{-1}=i\slashed p\,(1-z_\psi\ln(\Lambda/|p|))+m(1-z_m\ln(\Lambda/|m|))$. The first term gives $G_\psi\propto\frac{\slashed p}{|p|^{2+z_\psi}}$, so $\Delta_\psi=1-z_\psi/2$. After normalizing the kinetic term, the mass has renormalization-group eigenvalue $1+z_\psi-z_m$. Thus $3-\Delta_{\bar\psi\psi}=1+z_\psi-z_m$, giving
\begin{equation}
\Delta_\psi=1-\frac{z_\psi}2,\qquad \Delta_{\bar\psi\psi}=2-z_\psi+z_m .
\label{eq:DeltaF_ab}
\end{equation}
For scalars, the corresponding expansion is
\begin{equation*}
 \Sigma_\phi=z_\phi\,p^2\ln\frac{\Lambda}{|p|}
 +z_{m^2}\,m^2\ln\frac{\Lambda}{m}+\text{finite},
\end{equation*}
which gives
\begin{equation}
\Delta_\phi=\frac12-\frac{z_\phi}2,\qquad \Delta_{\phi^\dagger\phi}=1-z_\phi+z_{m^2} .
\label{eq:DeltaB_AB}
\end{equation}
Mass insertions occur on the open matter line and inside closed loops. For a flavor-adjoint mass $m\,t^a$, the closed-loop insertions vanish by $\operatorname{tr}t^a=0$, giving the adjoint dimensions in \eqref{eq:twoloop_adjoint}.

\subsection{One loop}\label{app:oneloop}
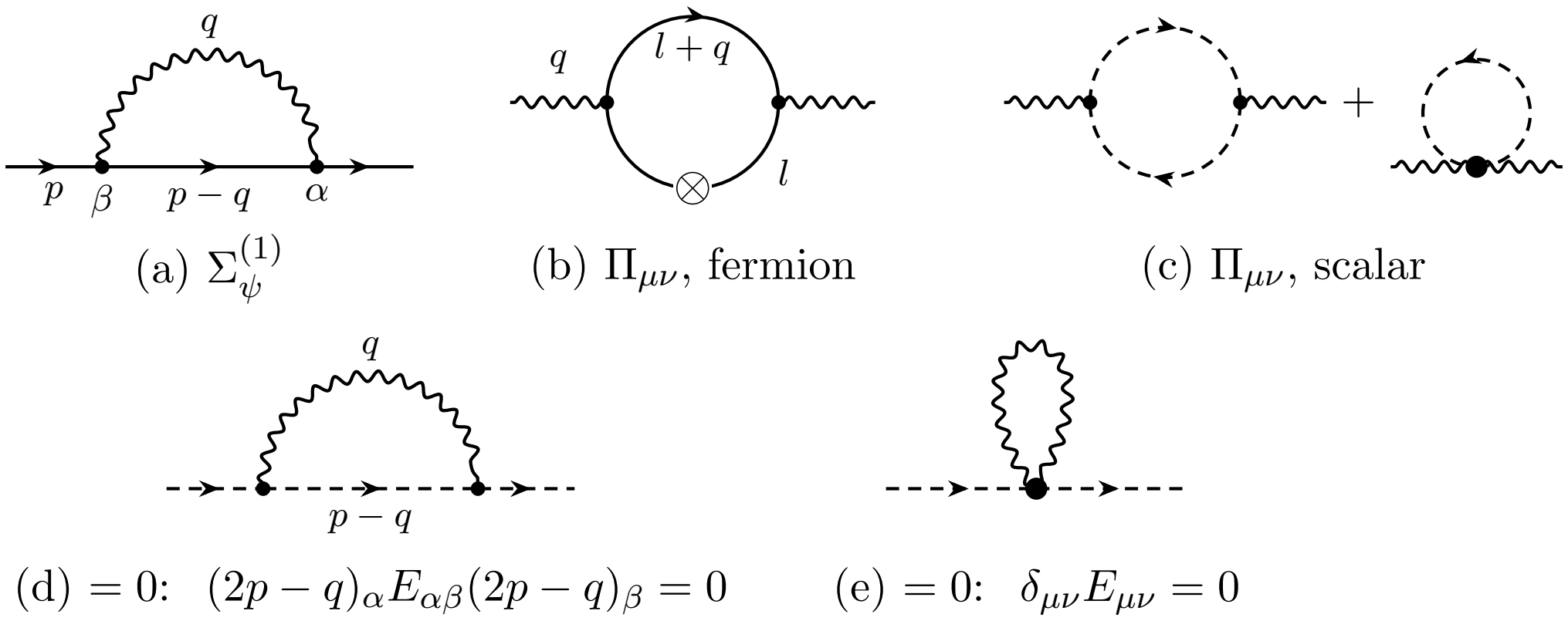
\begin{figure}[tp]
\centering
\begin{tikzpicture}[scale=0.92]
\begin{scope}
\draw[tlfermion](0,0)--(0.9,0); \draw[tlfermion](0.9,0)--(2.9,0); \draw[tlfermion](2.9,0)--(3.8,0);
\draw[tlphoton](0.9,0) arc (180:0:1.0); \node[tlvtx] at (0.9,0){}; \node[tlvtx] at (2.9,0){};
\node[tllab,below] at (0.45,0){$p$}; \node[tllab,below] at (1.9,0){$p-q$}; \node[tllab,above] at (1.9,1.05){$q$};
\node[tllab,below] at (0.9,-0.02){$\beta$};\node[tllab,below] at (2.9,-0.02){$\alpha$};
\node at (1.9,-0.95){(a) $\Sigma^{(1)}_\psi$};
\end{scope}
\begin{scope}[xshift=4.7cm]
\draw[tlphoton](0,0.6)--(0.9,0.6); \draw[tlphoton](2.5,0.6)--(3.4,0.6);
\draw[tlfermion](0.9,0.6) arc (180:0:0.8); \draw[tlfermion](2.5,0.6) arc (0:-180:0.8);
\node[tlvtx] at (0.9,0.6){}; \node[tlvtx] at (2.5,0.6){}; \tlmins{1.7,-0.2}
\node[tllab,above] at (0.45,0.72){$q$}; \node[tllab] at (1.7,1.1){$l+q$}; \node[tllab] at (2.55,-0.05){$l$};
\node at (1.7,-0.95){(b) $\Pi_{\mu\nu}$, fermion};
\end{scope}
\begin{scope}[xshift=9.3cm]
\draw[tlphoton](0,0.6)--(0.8,0.6); \draw[tlphoton](2.2,0.6)--(3.0,0.6);
\draw[tlscalar](0.8,0.6) arc (180:0:0.7); \draw[tlscalar](2.2,0.6) arc (0:-180:0.7);
\node[tlvtx] at (0.8,0.6){}; \node[tlvtx] at (2.2,0.6){};
\node at (3.3,0.6){$+$};
\draw[tlphoton](3.6,0)--(4.4,0); \draw[tlphoton](4.4,0)--(5.2,0); \node[tlsg] at (4.4,0){};
\draw[tlscalar](4.4,0) arc (-90:270:0.5);
\node at (2.6,-0.95){(c) $\Pi_{\mu\nu}$, scalar};
\end{scope}
\begin{scope}[yshift=-3.0cm,xshift=1.5cm]
\draw[tlscalar](0,0)--(0.9,0); \draw[tlscalar](0.9,0)--(2.9,0); \draw[tlscalar](2.9,0)--(3.8,0);
\draw[tlphoton](0.9,0) arc (180:0:1.0); \node[tlvtx] at (0.9,0){}; \node[tlvtx] at (2.9,0){};
\node[tllab,below] at (1.9,0){$p-q$}; \node[tllab,above] at (1.9,1.05){$q$};
\node at (1.9,-0.95){(d) $=0$: $\ (2p-q)_\alpha E_{\alpha\beta}(2p-q)_\beta=0$};
\end{scope}
\begin{scope}[yshift=-3.0cm,xshift=8.2cm]
\draw[tlscalar](0,0)--(1.4,0); \draw[tlscalar](1.4,0)--(2.8,0); \node[tlsg] at (1.4,0){};
\draw[tlphoton](1.4,0) to[out=135,in=180] (1.4,1.3) to[out=0,in=45] (1.4,0);
\node at (1.4,-0.95){(e) $=0$: $\ \delta_{\mu\nu}E_{\mu\nu}=0$};
\end{scope}
\end{tikzpicture}
\caption{One-loop diagrams. (a) The fermion self-energy, finite and nonanalytic, \eqref{eq:Sigma1}.
(b), (c) The one-loop polarizations, \eqref{eq:PiF} and \eqref{eq:PiB}. The cross in (b) marks the
mass insertion that generates the parity-odd part. (d), (e) The scalar self-energy vanishes identically.}
\label{fig:oneloop}
\end{figure}
 
\begin{figure}[tp]
\centering
\begin{tikzpicture}[scale=0.95]
\begin{scope}
\draw[tlscalar](0,0)--(0.8,0); \draw[tlscalar](0.8,0)--(3.2,0); \draw[tlscalar](3.2,0)--(4,0);
\node[tlvtx] at (0.8,0){}; \node[tlvtx] at (3.2,0){};
\draw[tlphoton](0.8,0) to[out=90,in=180] (1.6,1.35); \draw[tlphoton](2.4,1.35) to[out=0,in=90] (3.2,0);
\draw[fill=gray!25,thick] (2.0,1.35) circle (0.4); \node[font=\scriptsize] at (2.0,1.35){$\Pi$};
\node[tllab,below] at (0.4,0){$p$}; \node[tllab,below] at (2,0){$p-q$}; \node[tllab,left] at (0.95,0.8){$q$};
\node at (2,-1.0){(B1) vacuum polarization};
\end{scope}
\begin{scope}[xshift=5.4cm]
\draw[tlscalar](0,0)--(2,0); \draw[tlscalar](2,0)--(4,0); \node[tlsg] at (2,0){};
\coordinate (L) at ($(2,1.55)+(215:0.55)$); \coordinate (R) at ($(2,1.55)+(-35:0.55)$);
\draw[tlphoton](2,0)--(L); \draw[tlphoton](2,0)--(R);
\draw[tlscalar](L) arc (215:-35:0.55); \draw[tlscalar](R) arc (-35:-145:0.55);
\node[tlvtx] at (L){}; \node[tlvtx] at (R){}; \tlmins{2.0,2.1}
\node[tllab] at (1.35,0.6){$q$}; \node[tllab] at (2.65,0.6){$q$};
\node at (2,-1.0){(B2) mass inside the loop};
\end{scope}
\begin{scope}[xshift=10.8cm]
\draw[tlscalar](0,0)--(0.7,0); \draw[tlscalar](0.7,0)--(3.3,0); \draw[tlscalar](3.3,0)--(4,0);
\node[tlsg] at (0.7,0){}; \node[tlsg] at (3.3,0){};
\draw[tlphoton](0.7,0) arc (180:0:1.3); \draw[tlphoton](0.7,0) to[out=25,in=155] (3.3,0);
\tlmins{2.0,0}
\node[tllab] at (2,1.68){$l_1$}; \node[tllab] at (2,0.72){$l_2$}; \node[tllab] at (2,-0.35){$p-l_1-l_2$};
\node at (2,-1.0){(B3) double-seagull sunset};
\end{scope}
\begin{scope}[yshift=-3.3cm]
\draw[tlscalar](-0.1,0)--(0.5,0); \draw[tlscalar](0.5,0)--(1.9,0); \draw[tlscalar](1.9,0)--(3.3,0);
\draw[tlscalar](3.3,0)--(4.7,0); \draw[tlscalar](4.7,0)--(5.3,0);
\draw[tlphoton](0.5,0) arc (180:0:1.4); \draw[tlphoton](1.9,0) arc (180:0:1.4);
\foreach \x in {0.5,1.9,3.3,4.7}{\node[tlvtx] at (\x,0){};} 
 
\node[tllab,above] at (1.2,1.25){$q$}; \node[tllab,above] at (4.0,1.25){$l$};
\node[tllab] at (1.2,-0.65){$p-q$}; \node[tllab] at (2.6,-0.65){$p-q-l$}; \node[tllab] at (4.0,-0.65){$p-l$};
\node at (2.6,-1.25){(B4) crossed};
\end{scope}
\begin{scope}[yshift=-3.3cm,xshift=6.0cm]
\draw[tlscalar](0,0)--(0.7,0); \draw[tlscalar](0.7,0)--(2,0); \draw[tlscalar](2,0)--(3.3,0); \draw[tlscalar](3.3,0)--(4,0);
\node[tlvtx] at (0.7,0){}; \node[tlsg] at (2,0){}; \node[tlvtx] at (3.3,0){};
\draw[tlphoton](0.7,0) arc (180:0:0.65); \draw[tlphoton](2,0) arc (180:0:0.65);
\node[tllab,above] at (1.35,0.66){$q$}; \node[tllab,above] at (2.65,0.66){$l$};
\node at (2,-1.1){(B5) $=0$};
\end{scope}
\begin{scope}[yshift=-3.3cm,xshift=11.0cm]
\draw[tlscalar](0,0)--(0.5,0); \draw[tlscalar](0.5,0)--(1.25,0); \draw[tlscalar](1.25,0)--(2.75,0);
\draw[tlscalar](2.75,0)--(3.5,0); \draw[tlscalar](3.5,0)--(4,0);
\node[tlvtx] at (0.5,0){}; \node[tlvtx] at (3.5,0){};
\draw[tlphoton](0.5,0) arc (180:0:1.5);
\draw[fill=gray!25,thick] (2.0,0) circle (0.22); \node[tllab] at (2,-0.5){$\Sigma^{(1)}_\phi$};
\node at (2,-1.1){(B6) $=0$};
\end{scope}
\end{tikzpicture}
\caption{Two-loop scalar self-energy. The shaded blob in (B1) is the full one-loop polarization,
bubble plus seagull tadpole (Figure~\ref{fig:oneloop}(c)). In (B2), the cross sits on the closed loop
and corresponds to the $m^{2}$ term of $\Pi_\phi$ in \eqref{eq:PiB}. (B5) and the nested
diagram (B6) vanish, as do the one-loop diagrams of Figure~\ref{fig:oneloop}(d), (e), and all diagrams
with a single photon attached to a closed loop.}
\label{fig:boson2L}
\end{figure}
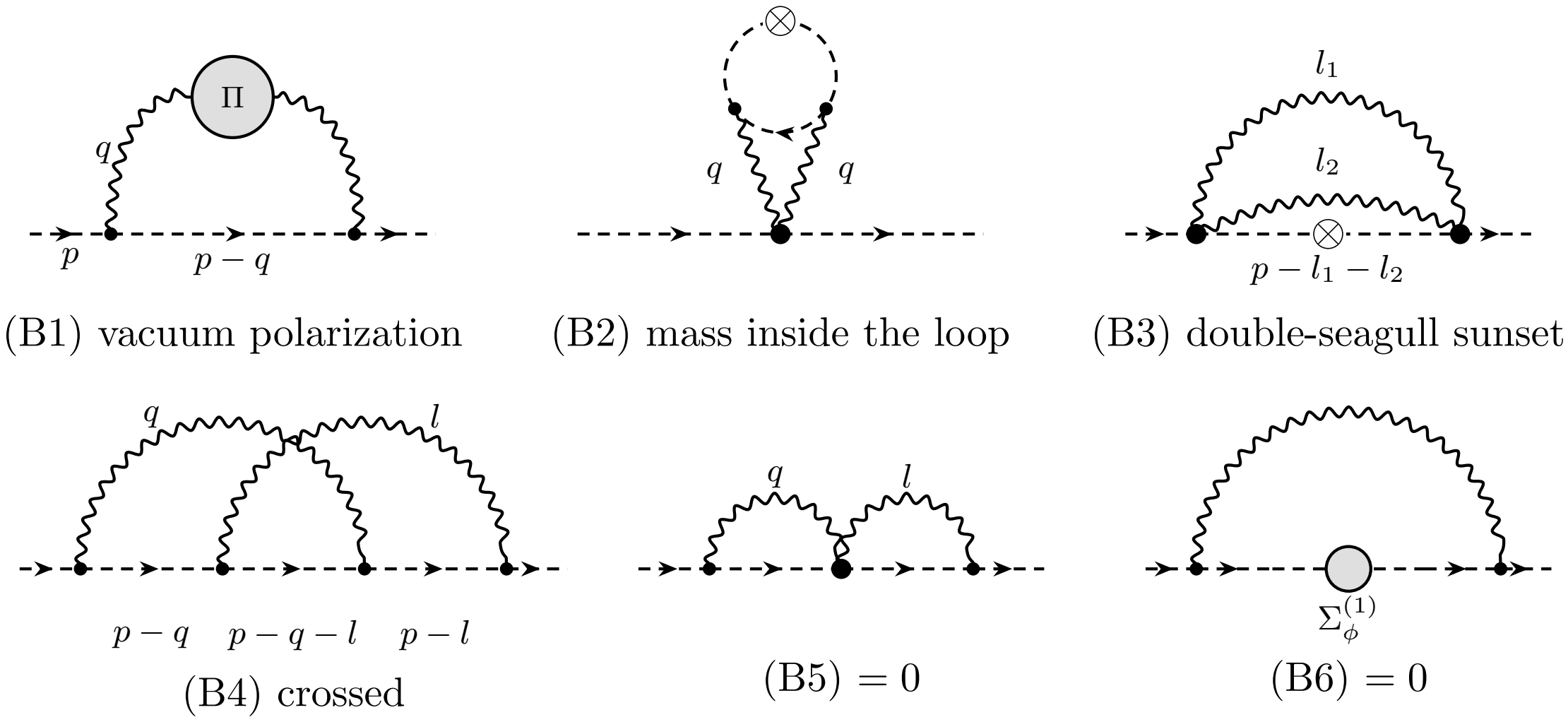

Integrating out the matter produces the quadratic term $\tfrac12\int_q a_\mu(-q)\,\Pi_{\mu\nu}(q)\,a_\nu(q)$.
For the fermions,
\begin{equation}
\Pi_{\mu\nu}(q)=-N_{\rm f}^{\psi}\int_l\operatorname{tr}\big[\gamma_\mu S(l+q)\gamma_\nu S(l)\big].
\end{equation}
Its parity-even part, $N_{\rm f}^{\psi}\Pi_\psi(q,m)P_{\mu\nu}$, is even in $m$, with $\Pi_\psi(q,0)=|q|/16$. The terms linear in $m$ contain a trace of three gamma matrices, giving the odd numerator $-2m\varepsilon_{\mu\nu\rho}q_\rho$. Thus
\begin{equation}\label{eq:PiF}
\begin{aligned}
 \Pi_{\mu\nu}(q)&=N_{\rm f}^{\psi}\left[\Pi_\psi(q,m)P_{\mu\nu}
 +2m\,\mathcal B(q,m)\varepsilon_{\mu\nu\rho}q_\rho\right],\\
 \mathcal B(q,m)&=\frac{1}{4\pi|q|}\arctan\frac{|q|}{2|m|}.
\end{aligned}
\end{equation}
For nonzero $m$, the low-momentum odd part is
$\frac{N_{\rm f}^{\psi}\operatorname{sgn}(m)}{4\pi}\varepsilon_{\mu\nu\rho}q_\rho$,
corresponding to the level shift
$-\frac{N_{\rm f}^{\psi}\operatorname{sgn}(m)}{2}$. At $|q|\gg|m|$ it is
$\frac{N_{\rm f}^{\psi}m}{4}E_{\mu\nu}(q)$ to the order needed for the mass logarithm. For the scalars, the bubble plus the
seagull tadpole, Figure~\ref{fig:oneloop}(c), give a transverse result with
\begin{equation}\label{eq:PiB}
\begin{aligned}
 \Pi_{\mu\nu}&=N_{\rm f}^{\phi}\,\Pi_\phi(q,m)P_{\mu\nu},\\
 \Pi_\phi(q,m)&=\frac{(q^2+4m^2)\arcsin\!\big(\frac{|q|}{\sqrt{q^2+4m^2}}\big)-2m|q|}{8\pi|q|}\\
 &=\frac{|q|}{16}-\frac{m}{2\pi}+\frac{m^2}{4|q|}
 +\bigO\Big(\frac{m^3}{q^2}\Big)\qquad(|q|\gg m).
\end{aligned}
\end{equation}
Here $m=\sqrt{m^2}>0$ is the scalar infrared regulator.
The polarization vanishes as $\frac{q^2}{24\pi m}$ at small momentum
and has no odd part at this one-loop order. In the seagull
mass correction (B2) of Figure~\ref{fig:boson2L}, only $\frac{m^2}{4|q|}$ produces an $m^2$
logarithm. The leading $\frac{|q|}{16}$ term also produces the
wavefunction logarithm in (B1). To the order needed,
the corrected propagator is
\begin{equation}
D^{\rm full}_{\mu\nu}-D_{\mu\nu}=-\big(D\,\Pi\,D\big)_{\mu\nu}=\frac{g^{2}}{q^{2}}\Big(\Pi_{\rm even}\,P_{\mu\nu}+\Pi_{\rm odd}\,E_{\mu\nu}\Big),
\label{eq:Dfull}
\end{equation}
with $\Pi_{\rm even}=N_{\rm f}^{\psi}\Pi_\psi$ or $N_{\rm f}^{\phi}\Pi_\phi$, both $N_{\rm f}|q|/16+\dots$. For fermions $\Pi_{\rm odd}=2N_{\rm f}^{\psi}m|q|\mathcal B(q,m)\to N_{\rm f}^{\psi}m/4$ at $|q|\gg|m|$, and for scalars $\Pi_{\rm odd}=0$. Because this correction is transverse, it is independent of the covariant gauge parameter.
 
The one-loop fermion self-energy is $\Sigma^{(1)}_\psi(p)=-\int_q\gamma_\alpha S(p-q)\gamma_\beta D_{\alpha\beta}(q)$. With $\tilde p=p-q$ and \eqref{eq:gammaids}, $\gamma_\alpha(-i\slashed{\tilde p}+m)\gamma_\beta E_{\alpha\beta}=-2\tilde p\cdot\hat q+2im\,\hat{\slashed q}$, so
\begin{equation}
\begin{aligned}
\Sigma^{(1)}_\psi&=2g\int_q\frac{(p-q)\cdot q}{q^{2}[(p-q)^{2}+m^{2}]}-2igm\int_q\frac{\slashed q}{q^{2}[(p-q)^{2}+m^{2}]}\\
&=\frac g8|p|-\frac{ig\,m}{8}\frac{\slashed p}{|p|}+\bigO(m^{2}),
\end{aligned}
\label{eq:Sigma1}
\end{equation}
where $(p-q)\cdot q=\tfrac12[p^{2}-q^{2}-(p-q)^{2}]$ and \eqref{eq:integrals} were used. The result is finite and nonanalytic, so there is no one-loop anomalous dimension. For the scalar, the rainbow is proportional to $(2p-q)_\alpha E_{\alpha\beta}(q)(2p-q)_\beta=0$ and the seagull tadpole to $\delta_{\mu\nu}E_{\mu\nu}=0$, so that $\Sigma^{(1)}_\phi=0$ identically.

\subsection{Fermions at two loops}\label{app:fermion}
 
\begin{figure}[tp]
\centering
\begin{tikzpicture}[scale=0.95]
\begin{scope}
\draw[tlfermion](0,0)--(0.8,0); \draw[tlfermion](0.8,0)--(3.2,0); \draw[tlfermion](3.2,0)--(4,0);
\node[tlvtx] at (0.8,0){}; \node[tlvtx] at (3.2,0){};
\draw[tlphoton](0.8,0) to[out=90,in=180] (1.6,1.35); \draw[tlphoton](2.4,1.35) to[out=0,in=90] (3.2,0);
\draw[tlfermion](1.6,1.35) arc (180:0:0.4); \draw[tlfermion](2.4,1.35) arc (0:-180:0.4);
\node[tlvtx] at (1.6,1.35){}; \node[tlvtx] at (2.4,1.35){}; \tlmins{2.0,0}
\node[tllab] at (0.3,-0.3){$p$}; \node[tllab] at (1.4,-0.32){$p-q$}; \node[tllab,left] at (0.95,0.8){$q$};
\node[tllab] at (0.8,-0.3){$\beta$}; \node[tllab] at (3.2,-0.3){$\alpha$};
\node at (2,-1.0){(F1) vacuum polarization};
\end{scope}
\begin{scope}[xshift=5.4cm]
\draw[tlfermion](0,0)--(0.8,0); \draw[tlfermion](0.8,0)--(3.2,0); \draw[tlfermion](3.2,0)--(4,0);
\node[tlvtx] at (0.8,0){}; \node[tlvtx] at (3.2,0){};
\draw[tlphoton](0.8,0) to[out=90,in=180] (1.6,1.35); \draw[tlphoton](2.4,1.35) to[out=0,in=90] (3.2,0);
\draw[tlfermion](1.6,1.35) arc (180:0:0.4); \draw[tlfermion](2.4,1.35) arc (0:-180:0.4);
\node[tlvtx] at (1.6,1.35){}; \node[tlvtx] at (2.4,1.35){}; \tlmins{2.0,1.75}
\node[tllab,below] at (2,0){$p-q$}; \node[tllab,left] at (0.95,0.8){$q$}; \node[tllab,right] at (3.05,0.8){$q$};
\node at (2,-1.0){(F2) mass inside the loop};
\end{scope}
\begin{scope}[xshift=10.8cm]
\draw[tlfermion](0,0)--(0.5,0); \draw[tlfermion](0.5,0)--(1.25,0); \draw[tlfermion](1.25,0)--(2.75,0);
\draw[tlfermion](2.75,0)--(3.5,0); \draw[tlfermion](3.5,0)--(4,0);
\draw[tlphoton](0.5,0) arc (180:0:1.5); \draw[tlphoton](1.25,0) arc (180:0:0.75);
\foreach \x in {0.5,1.25,2.75,3.5}{\node[tlvtx] at (\x,0){};} \tlmins{2.0,0}
\node[tllab,above] at (2,1.52){$q$}; \node[tllab,above] at (2,0.78){$l$}; \node[tllab,below] at (0.9,0){$p-q$};
\node at (2,-1.0){(F3) nested};
\end{scope}
\begin{scope}[yshift=-3.3cm,xshift=4.8cm]
\draw[tlfermion](-0.1,0)--(0.5,0); \draw[tlfermion](0.5,0)--(1.9,0); \draw[tlfermion](1.9,0)--(3.3,0);
\draw[tlfermion](3.3,0)--(4.7,0); \draw[tlfermion](4.7,0)--(5.3,0);
\draw[tlphoton](0.5,0) arc (180:0:1.4); \draw[tlphoton](1.9,0) arc (180:0:1.4);
\foreach \x in {0.5,1.9,3.3,4.7}{\node[tlvtx] at (\x,0){};} \tlmins{2.6,0}
\node[tllab] at (0.5,-0.3){$\mu$};\node[tllab] at (1.9,-0.3){$\alpha$};\node[tllab] at (3.3,-0.3){$\nu$};\node[tllab] at (4.7,-0.3){$\beta$};
\node[tllab,above] at (1.2,1.25){$q$}; \node[tllab,above] at (4.0,1.25){$l$};
\node[tllab] at (1.2,-0.65){$p-q$}; \node[tllab] at (2.6,-0.65){$p-q-l$}; \node[tllab] at (4.0,-0.65){$p-l$};
\node at (2.6,-1.25){(F4) crossed};
\end{scope}
\end{tikzpicture}
\caption{Two-loop fermion self-energy. The cross indicates a representative position of the mass
insertion. In (F1), (F3), and (F4), it is summed over the internal lines of the open fermion line. In (F2), it sits on the closed loop and generates $\Pi_{\rm odd}$. The sequential rainbow is one-particle reducible and absent.
Diagrams with a single photon attached to a closed loop vanish by Furry's theorem.}
\label{fig:fermion2L}
\end{figure}
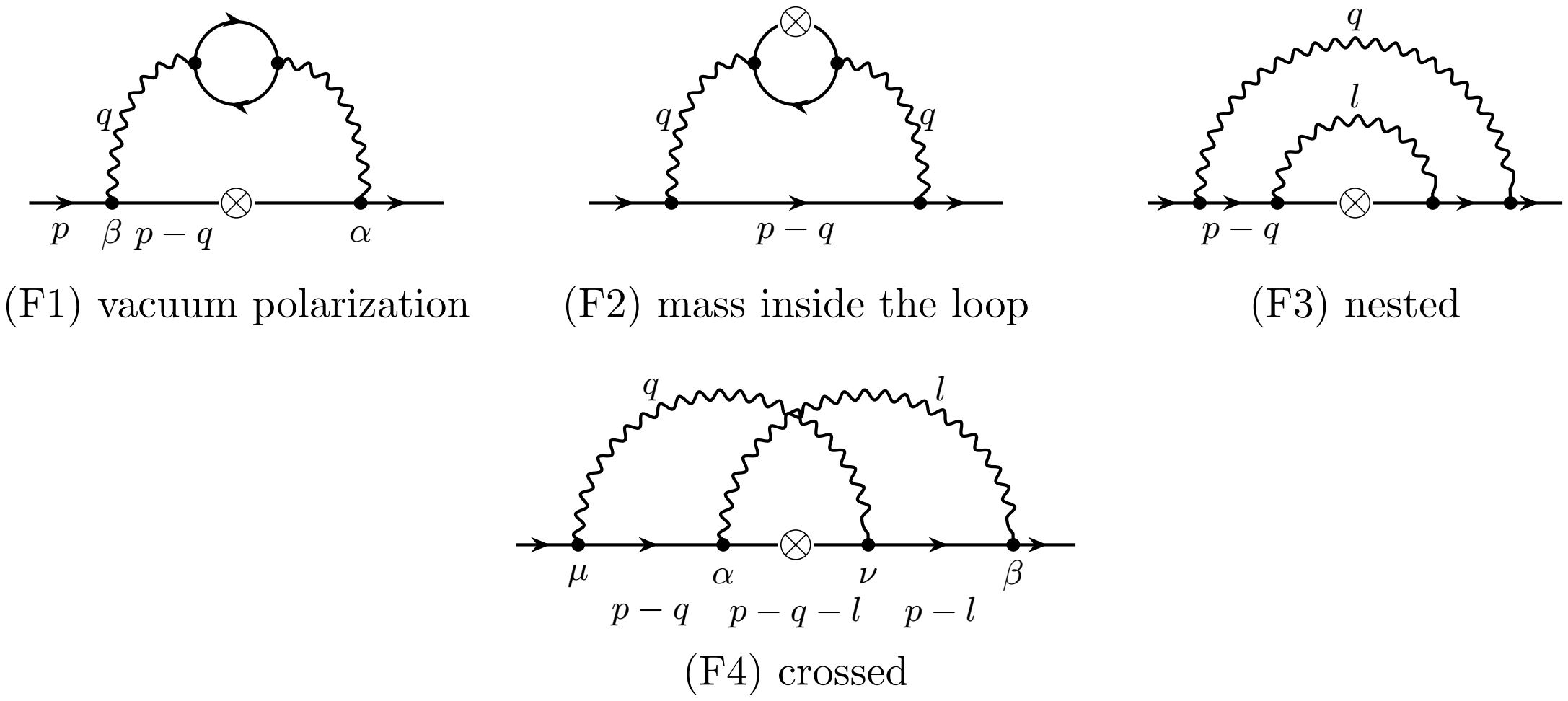
 
Diagram (F1) inserts the even part of \eqref{eq:Dfull} into the rainbow. Using \eqref{eq:gammaids},
\begin{equation}
\begin{aligned}
 \Sigma_{F1}&=-\int_q\gamma_\alpha S(\tilde p)\gamma_\beta\,
 \frac{g^2N_{\rm f}^{\psi}}{16|q|}P_{\alpha\beta}\\
 &=-\frac{g^2N_{\rm f}^{\psi}}{8}\int_q
 \frac{i(\tilde p\cdot\hat q)\hat{\slashed q}+m}{|q|(\tilde p^2+m^2)}.
\end{aligned}
\end{equation}
At $\bigO(p)$, $\frac{(\tilde p\cdot\hat q)\hat{\slashed q}}{\tilde p^{2}}\to-\frac{(p\cdot\hat q)\hat{\slashed q}}{q^{2}}\to-\frac{\slashed p}{3q^{2}}$ after angular
averaging, giving $+\tfrac{i g^{2}N_{\rm f}^{\psi}}{24}\slashed p\int_q|q|^{-3}$. At $\bigO(m)$ and $p=0$, the
integrand is $-\tfrac{g^{2}N_{\rm f}^{\psi}}{8}m\,|q|^{-3}$. Hence
\begin{equation}
z_\psi^{(F1)}=\frac{g^{2}N_{\rm f}^{\psi}}{48\pi^{2}}=\frac{N_{\rm f}^{\psi}}{12k^{2}},\qquad z_m^{(F1)}=-\frac{g^{2}N_{\rm f}^{\psi}}{16\pi^{2}}=-\frac{N_{\rm f}^{\psi}}{4k^{2}} .
\end{equation}
 
Diagram (F2) contains the mass insertion in the closed fermion loop. The odd part of \eqref{eq:Dfull}, $\frac{g^{2}}{q^{2}}\Pi_{\rm odd}E$ with $\Pi_{\rm odd}=\frac{N_{\rm f}^{\psi}m}{4}$, is already linear
in $m$, so the rest of the diagram is evaluated at $m=0$:
\begin{equation}
\begin{aligned}
 \Sigma_{F2}&=-\int_q\gamma_\alpha\frac{-i\slashed{\tilde p}}{\tilde p^2}\gamma_\beta\,
 \frac{g^2N_{\rm f}^{\psi} m}{4q^2}E_{\alpha\beta}\\
 &=\frac{g^2N_{\rm f}^{\psi} m}{2}\int_q\frac{\tilde p\cdot\hat q}{q^2\tilde p^2}
 \ \xrightarrow{\ p=0\ }\
 -\frac{g^2N_{\rm f}^{\psi} m}{2}\int_q\frac1{|q|^3},
\end{aligned}
\end{equation}
so that
\begin{equation}
z_\psi^{(F2)}=0,\qquad z_m^{(F2)}=-\frac{g^{2}N_{\rm f}^{\psi}}{4\pi^{2}}=-\frac{N_{\rm f}^{\psi}}{k^{2}} .
\end{equation}
The singlet insertion in (F2) lies in a closed loop connected to the external line by two photons. This is the Aslamazov--Larkin diagram of the large-flavor expansion. It survives in $d=3$
because $\operatorname{tr}(\gamma_\mu\gamma_\nu\gamma_\rho)\neq0$. Its sign follows from the fermion
determinant, as in \eqref{eq:PiF}. The coefficient agrees with the large-flavor result of~\cite{Hui:2017pwe}, which corrects the closed-loop contribution in~\cite{Gurucharan:2014cva}, and with the $\lambda^{2}$ term of their $\delta Z_{g}$, eq.~(3.13) of~\cite{DiPietro:2023gzi}.
 
The nested rainbow (F3) inserts the one-loop self-energy \eqref{eq:Sigma1} on the internal line:
\begin{equation}
\begin{aligned}
 \Sigma_{F3}&=-\int_q\gamma_\alpha S(\tilde p)\Sigma_\psi^{(1)}(\tilde p)S(\tilde p)
 \gamma_\beta D_{\alpha\beta}(q),\\
 S\Sigma_\psi^{(1)}S&=-\frac{g}{8|\tilde p|}-\frac{ig\,m}{8}
 \frac{\slashed{\tilde p}}{|\tilde p|^3}+\bigO(m^2),
\end{aligned}
\end{equation}
where the $\bigO(m)$ term collects the three sources of $m$ (the two propagators, $-\tfrac{igm}{4}\frac{\slashed{\tilde p}}{|\tilde p|^{3}}$,
and $\Sigma^{(1)}_\psi$ itself, $+\tfrac{igm}{8}\frac{\slashed{\tilde p}}{|\tilde p|^{3}}$). With $\gamma_\alpha\gamma_\beta E_{\alpha\beta}=2i\hat{\slashed q}$ and
$\gamma_\alpha\slashed{\tilde p}\gamma_\beta E_{\alpha\beta}=-2i\tilde p\cdot\hat q$,
\begin{equation}
\Sigma_{F3}=\frac{ig^{2}}{4}\int_q\frac{\hat{\slashed q}}{|q|\,|\tilde p|}+\frac{g^{2}m}{4}\int_q\frac{\tilde p\cdot\hat q}{|q|\,|\tilde p|^{3}}+\dots.
\end{equation}
Expanding $|\tilde p|^{-1}=|p-q|^{-1}$ to first order in $p$ and setting $p=0$ in the mass term gives
\begin{equation}
z_\psi^{(F3)}=\frac{g^{2}}{24\pi^{2}}=\frac{1}{6k^{2}},\qquad z_m^{(F3)}=-\frac{g^{2}}{8\pi^{2}}=-\frac{1}{2k^{2}} .
\end{equation}
 
For the crossed rainbow (F4), the index assignments of Figure~\ref{fig:fermion2L} and four vertex factors $i^{4}=1$ give
\begin{equation}
\Sigma_{F4}(p)=\int_q\int_l\gamma_\beta S(p-l)\gamma_\nu S(p-q-l)\gamma_\alpha S(p-q)\gamma_\mu\,D_{\nu\mu}(q)\,D_{\beta\alpha}(l).
\end{equation}
The logarithmic coefficients are projected out as
\begin{equation}
z_\psi:\ \ \frac{1}{3i}\sum_{j}\tfrac12\operatorname{tr}\Big[\gamma_j\,\partial_{p_j}\Sigma\Big]_{p=0,m=0},\qquad
z_m:\ \ \tfrac12\operatorname{tr}\big[\partial_m\Sigma\big]_{p=0,m=0}.
\label{eq:projection}
\end{equation}
Both projected integrands are homogeneous of degree $-6$ in $(q,l)$. Evaluating the Pauli traces in \eqref{eq:projection} gives
\begin{equation}
z_\psi^{(F4)} = \frac{g^{2}}{8\pi^{4}}\int_{-1}^{1}dx\int_{0}^{\infty}dt\,f_\psi(t,x),\qquad z_m^{(F4)} = \frac{g^{2}}{8\pi^{4}}\int_{-1}^{1}dx\int_{0}^{\infty}dt\,f_m(t,x),
\end{equation}
where these are coefficients of $i\,\slashed{p}\ln(\Lambda/|p|)$ and $m\ln(\Lambda/|m|)$, respectively, $t=|l|/|q|$, $x=\hat q\cdot\hat l$, and
\begin{equation}
\begin{split}
        Q &= t^{2} + 2tx + 1,\\
        f_\psi &= -\frac{2[(5x^{2} -1)(1+t^{2}) + (6x^{3}+2x)t]}{3Q^{2}},\\
        f_m &= -\frac{6(1-x^{2})}{Q}.
    \end{split}
\end{equation}
Define
\begin{equation}
J(x)=\int_0^\infty\frac{dt}{Q}
=\frac{\arccos x}{\sqrt{1-x^2}},\qquad
J'(x)=-2\int_0^\infty\frac{t\,dt}{Q^2}.
\end{equation}
Then
\begin{equation}
\begin{aligned}
\int_{-1}^1dx\int_0^\infty dt\,f_\psi(t,x)
&=-\frac23\int_{-1}^1
\left[(5x^2-1)J-2x(1-x^2)J'\right]dx
=-\frac{\pi^2}{6},\\
\int_{-1}^1dx\int_0^\infty dt\,f_m(t,x)
&=-6\int_{-1}^1(1-x^2)J(x)\,dx
=-\frac{3\pi^2}{2}.
\end{aligned}
\end{equation}
For the first integral, integration by parts has zero endpoint
term and reduces the bracket to $(1-x^2)J$. Both results use
$\int_{-1}^1(1-x^2)J(x)\,dx=\frac{\pi^2}{4}$.
The crossed-rainbow coefficients are therefore
\begin{equation}
z_\psi^{(F4)}=-\frac{g^{2}}{48\pi^{2}} = -\frac{1}{12k^{2}},\qquad z_m^{(F4)}=-\frac{3g^{2}}{16\pi^{2}} = -\frac{3}{4k^{2}}.
\end{equation}

At one flavor, the sum gives $z_\psi=g^2/(24\pi^2)$ and $z_m=-5g^2/(8\pi^2)$. The coupling denoted by $g^2$ in~\cite{Chen:1993cd} equals our $g=2\pi/k$ at leading order. In this normalization, the mass-vertex logarithm in eq.~(44) of the arXiv version of~\cite{Chen:1993cd} agrees with $z_m$, but eqs.~(36)--(38) there give $z_\psi=g^2/(12\pi^2)$. The difference in the wavefunction logarithm accounts for their $\Delta_{\bar\psi\psi}=2-17/(6k^2)$, compared with \eqref{eq:fermion_singlet}.

\subsection{Fermions at four loops}\label{app:fermion_fourloop}
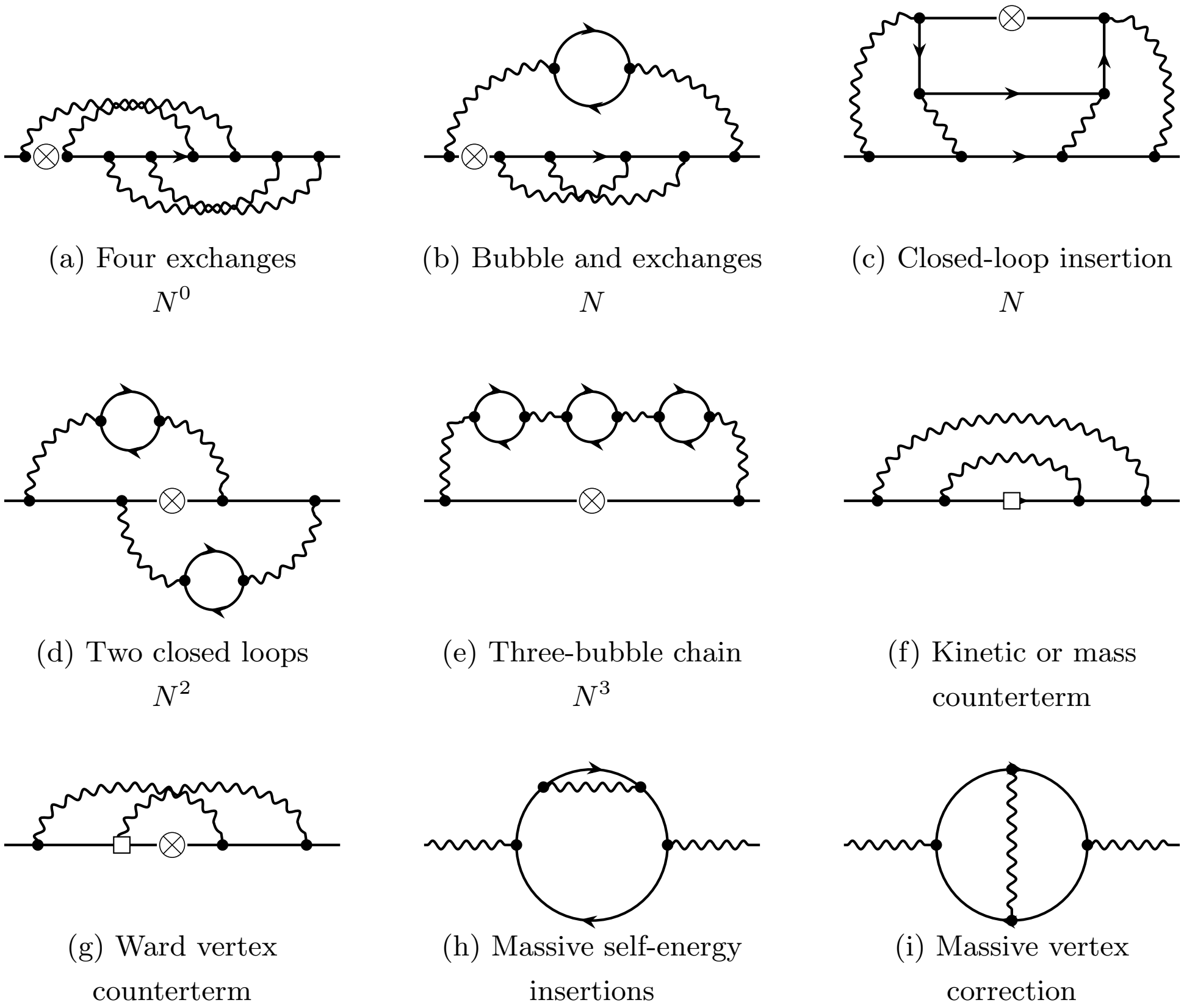
\begin{figure}[tp]
\centering
\begin{tikzpicture}[scale=.91,
 dFourLabel/.style={font=\footnotesize,align=center,text width=3.9cm},
 dFourCT/.style={rectangle,draw,fill=white,minimum size=5pt,inner sep=0pt}]
\begin{scope}
\draw[tlfermion](0,0)--(4,0);
\draw[tlphoton](.25,0) to[out=90,in=90] (2.25,0);
\draw[tlphoton](.75,0) to[out=90,in=90] (2.75,0);
\draw[tlphoton](1.25,0) to[out=-90,in=-90] (3.25,0);
\draw[tlphoton](1.75,0) to[out=-90,in=-90] (3.75,0);
\foreach \x in {.25,.75,1.25,1.75,2.25,2.75,3.25,3.75}
 {\node[tlvtx] at (\x,0){};}
\tlmins{.5,0}
\node[dFourLabel] at (2,-1.45){(a) Four exchanges\\$N^0$};
\end{scope}
\begin{scope}[xshift=5cm]
\draw[tlfermion](0,0)--(4,0);
\draw[tlphoton](.3,0) to[out=90,in=180](1.55,1.05);
\draw[tlphoton](2.45,1.05) to[out=0,in=90](3.7,0);
\draw[tlfermion](1.55,1.05) arc(180:0:.45);
\draw[tlfermion](2.45,1.05) arc(0:-180:.45);
\draw[tlphoton](.9,0) to[out=-90,in=-90](2.4,0);
\draw[tlphoton](1.5,0) to[out=-90,in=-90](3.1,0);
\foreach \x in {.3,.9,1.5,2.4,3.1,3.7}{\node[tlvtx] at (\x,0){};}
\node[tlvtx] at (1.55,1.05){};\node[tlvtx] at (2.45,1.05){};
\tlmins{.6,0}
\node[dFourLabel] at (2,-1.45){(b) Bubble and exchanges\\$N$};
\end{scope}
\begin{scope}[xshift=10cm]
\draw[tlfermion](0,0)--(4,0);
\draw[tlphoton](.3,0) to[out=120,in=180](.9,1.65);
\draw[tlphoton](1.4,0)--(.9,.75);
\draw[tlphoton](2.6,0)--(3.1,.75);
\draw[tlphoton](3.7,0) to[out=60,in=0](3.1,1.65);
\draw[tlfermion](.9,.75)--(3.1,.75);
\draw[tlfermion](3.1,.75)--(3.1,1.65);
\draw[tlfermion](3.1,1.65)--(.9,1.65);
\draw[tlfermion](.9,1.65)--(.9,.75);
\foreach \x in {.3,1.4,2.6,3.7}{\node[tlvtx] at (\x,0){};}
\foreach \p in {{.9,.75},{3.1,.75},{.9,1.65},{3.1,1.65}}
 {\node[tlvtx] at (\p){};}
\tlmins{2,1.65}
\node[dFourLabel] at (2,-1.45){(c) Closed-loop insertion\\$N$};
\end{scope}
\begin{scope}[yshift=-4.1cm]
\draw[tlfermion](0,0)--(4,0);
\draw[tlphoton](.3,0) to[out=90,in=180](1.15,.95);
\draw[tlphoton](1.85,.95) to[out=0,in=90](2.6,0);
\draw[tlfermion](1.15,.95) arc(180:0:.35);
\draw[tlfermion](1.85,.95) arc(0:-180:.35);
\draw[tlphoton](1.4,0) to[out=-90,in=180](2.15,-.95);
\draw[tlphoton](2.85,-.95) to[out=0,in=-90](3.7,0);
\draw[tlfermion](2.15,-.95) arc(180:0:.35);
\draw[tlfermion](2.85,-.95) arc(0:-180:.35);
\foreach \x in {.3,1.4,2.6,3.7}{\node[tlvtx] at (\x,0){};}
\foreach \p in {{1.15,.95},{1.85,.95},{2.15,-.95},{2.85,-.95}}
 {\node[tlvtx] at (\p){};}
\tlmins{2,0}
\node[dFourLabel] at (2,-2.05){(d) Two closed loops\\$N^2$};
\end{scope}
\begin{scope}[xshift=5cm,yshift=-4.1cm]
\draw[tlfermion](0,0)--(4,0);
\draw[tlphoton](.25,0) to[out=90,in=180](.6,1.0);
\draw[tlphoton](1.2,1.0)--(1.7,1.0);
\draw[tlphoton](2.3,1.0)--(2.8,1.0);
\draw[tlphoton](3.4,1.0) to[out=0,in=90](3.75,0);
\foreach \x in {.9,2,3.1}{
 \draw[tlfermion](\x-.3,1.0) arc(180:0:.3);
 \draw[tlfermion](\x+.3,1.0) arc(0:-180:.3);
 \node[tlvtx] at (\x-.3,1.0){};\node[tlvtx] at (\x+.3,1.0){};}
\node[tlvtx] at (.25,0){};\node[tlvtx] at (3.75,0){};
\tlmins{2,0}
\node[dFourLabel] at (2,-2.05){(e) Three-bubble chain\\$N^3$};
\end{scope}
\begin{scope}[xshift=10cm,yshift=-4.1cm]
\draw[tlfermion](0,0)--(4,0);
\draw[tlphoton](.4,0) to[out=90,in=90](3.6,0);
\draw[tlphoton](1.2,0) to[out=90,in=90](2.8,0);
\foreach \x in {.4,1.2,2.8,3.6}{\node[tlvtx] at (\x,0){};}
\node[dFourCT] at (2,0){};
\node[dFourLabel] at (2,-2.05){(f) Kinetic or mass\\counterterm};
\end{scope}
\begin{scope}[yshift=-8.2cm]
\draw[tlfermion](0,0)--(4,0);
\draw[tlphoton](.4,0) to[out=90,in=90](2.6,0);
\draw[tlphoton](1.4,0) to[out=90,in=90](3.6,0);
\foreach \x in {.4,2.6,3.6}{\node[tlvtx] at (\x,0){};}
\node[dFourCT] at (1.4,0){};\tlmins{2,0}
\node[dFourLabel] at (2,-1.45){(g) Ward vertex\\counterterm};
\end{scope}
\begin{scope}[xshift=5cm,yshift=-8.2cm]
\draw[tlphoton](0,0)--(1.1,0);\draw[tlphoton](2.9,0)--(4,0);
\draw[tlfermion](1.1,0) arc(180:0:.9);
\draw[tlfermion](2.9,0) arc(0:-180:.9);
\draw[tlphoton](1.4215,.6894)--(2.5785,.6894);
\foreach \p in {{1.1,0},{2.9,0},{1.4215,.6894},{2.5785,.6894}}
 {\node[tlvtx] at (\p){};}
\node[dFourLabel] at (2,-1.45){(h) Massive self-energy\\insertions};
\end{scope}
\begin{scope}[xshift=10cm,yshift=-8.2cm]
\draw[tlphoton](0,0)--(1.1,0);\draw[tlphoton](2.9,0)--(4,0);
\draw[tlfermion](1.1,0) arc(180:0:.9);
\draw[tlfermion](2.9,0) arc(0:-180:.9);
\draw[tlphoton](2,.9)--(2,-.9);
\foreach \p in {{1.1,0},{2.9,0},{2,.9},{2,-.9}}
 {\node[tlvtx] at (\p){};}
\node[dFourLabel] at (2,-1.45){(i) Massive vertex\\correction};
\end{scope}
\end{tikzpicture}
\caption{Representative graphs for $d_4$. Solid arrows denote fermions, wavy lines Chern--Simons propagators, crosses mass insertions, and squares local two-loop counterterms. Panels (a)--(e) represent four-loop self-energies; the insertion is summed over every internal fermion segment, including each closed loop, and removing it gives the kinetic projection. Panels (f) and (g) illustrate the subdivergence subtractions; their crossed, nested, and polarization-dressed versions are included. Panels (h) and (i), evaluated with nonzero fermion mass, fix the level conversion. Panel (h) includes both self-energy placements.}
\label{fig:d4_representatives}
\end{figure}

We extract $d_4$ from the two-point function at nonzero momentum,
expanded to first order in the common fermion mass. The source is
inserted on each of the seven internal fermion segments, including
those on closed loops. With $N=N_{\rm f}^{\psi}$, there are $74$, $50$,
$12$, and $1$ self-energy topologies at flavor powers $N^0$, $N^1$,
$N^2$, and $N^3$. Figure~\ref{fig:d4_representatives} shows the exchange,
polarization, closed-loop, and subtraction graphs.

These counts follow by organizing the closed fermion cycles, whose
lengths are even by charge conjugation. With no closed cycle, let $m_n$
count irreducible matchings of $2n$ ordered vertices on the open line.
Every reducible matching has a unique first irreducible component, so
\begin{equation}
 m_n=(2n-1)!!-\sum_{j=1}^{n-1}m_j\bigl(2(n-j)-1\bigr)!!.
\end{equation}
This gives $m_1=1$, $m_2=2$, $m_3=10$, and $m_4=74$. For one closed
cycle, lengths two, four, and six give $30$, $11$, and $9$ topologies.
A two-cycle can be inserted on any photon of a three-photon graph,
giving $3m_3=30$. A four-cycle either attaches to four open-line
vertices, with three cyclic orderings, or forms one of the two proper
two-loop polarizations on a photon of a two-photon graph, giving
$3+2m_2\cdot2=11$. For a six-cycle, the external vertices have three
separations up to reflection, and each leaves three photon matchings.
Two closed cycles have lengths $(2,2)$ or $(2,4)$, with six topologies
each. Three cycles form the unique three-bubble chain. The directed Wick
weights are retained when a closed cycle is identified with its reverse;
their sums in the four flavor sectors are $74$, $63$, $15$, and $1$.

We continue momenta to $d=3-2\epsilon$ and retain a physical rank-three
projector $\bar\delta_{\mu\nu}$. The epsilon tensor is supported on this
subspace; its paired contraction is the determinant of the barred metrics.
The common-mass source is represented by
\begin{equation}\label{eq:d4_volume_source}
\begin{gathered}
 T_m=-\frac{i}{6}\bar\varepsilon_{\mu\nu\rho}
       \gamma_\mu\gamma_\nu\gamma_\rho,\qquad T_m^2=1,\\
 T_m\gamma_{\rm phys}T_m=\gamma_{\rm phys},\qquad
 T_m\gamma_{\rm ev}T_m=-\gamma_{\rm ev}.
\end{gathered}
\end{equation}
We normalize cyclic even Clifford traces by $\operatorname{tr}\mathbf1=2$
and include a factor $N$ for each closed loop. At $d=3$, a parity-paired
representation has $\gamma_{\rm phys}=\operatorname{diag}(\sigma,-\sigma)$
and $T_m=\operatorname{diag}(1,-1)$. Changing the sign of $\bar\psi$ in the
second block brings both kinetic terms and both physical masses to the
same convention. Taking $N/2$ such pairs gives $N$ two-component flavors.

The mass insertion follows by differentiation:
\begin{equation}
 \left.\frac{\partial}{\partial m}
       (i\slashed q+mT_m)^{-1}\right|_{m=0}
 =\frac{\slashed qT_m\slashed q}{(q^2)^2}.
\end{equation}
The source projection supplies a second volume matrix, so all traces are even.

Since the barred projector has rank three, the determinant identity is
associative and gives the
same numerator for every order of epsilon contraction.

The massless propagator integrals are reduced with \textsc{Forcer}~\cite{Ruijl:2017cxj}.
We use the master expansions about three dimensions in Appendix~A
of~\cite{Lee:2015eva}, with the normalization $(2\pi)^4(4\pi)^{-2d}$: the four-loop measure $(4\pi)^{-2d}$ times $(gk)^4=(2\pi)^4$ from the four Chern--Simons propagators. Its term linear in $\epsilon$ contributes to the
simple pole. Since the scalar integrals have at most double poles, we
expand numerator coefficients through first order in $\epsilon$ and reduce
exactly in $d$. In graphs with subdivergences, full momentum Gram tensors
and evanescent components are retained through subtraction. An infrared-finite
tensor graph without ultraviolet subdivergences has a residue fixed by its
three-dimensional angular integral, allowing three-dimensional algebra.

Let $A$ and $C$ denote the physical kinetic and common-mass projections,
with tree coefficients $i\slashed p$ and $mT_m$. Write
$A=k^{-2}A_2+k^{-4}A_4+\cdots$, and similarly for $C$. After factoring
$(p^2/\mu^2)^{-2\epsilon}$, define
$A_2=a_p/\epsilon+a_f+\bigO(\epsilon)$ and
$C_2=c_p/\epsilon+c_f+\bigO(\epsilon)$. We minimally subtract the physical
and evanescent kinetic operators and the mass source. At one flavor,
with $L=2\log2+\log\pi-\gamma_E$, the two-loop inputs are
\begin{equation}\label{eq:d4_lower_inputs}
\begin{gathered}
 a_p=\frac1{24},\qquad c_p=-\frac58,\\
 a_f=\frac{L}{12}+\frac16+\frac{\pi^2}{64},\qquad
 c_f=-\frac{5L}{4}-\frac{259}{60}+\frac{9\pi^2}{64}.
\end{gathered}
\end{equation}
The remaining kinetic counterterm is the difference between the
evanescent and physical coefficients, $z/(k^2\epsilon)$. Let $v$ multiply
this extra evanescent covariant kinetic operator. The required insertion
is finite:
\begin{equation}\label{eq:d4_hat_insertion}
\begin{gathered}
 z=-\frac{41}{240}-\frac{7N}{120},\qquad
 h=-\frac{16}{15}-\frac{104N}{105},\\
 \left.\partial_v(C_2-A_2)\right|_{v=0}
 =h+\bigO(\epsilon).
\end{gathered}
\end{equation}
At $N=1$, $zh=33/70$.

The Ward identity fixes the vertex counterterm with the kinetic
counterterm. A two-photon self-energy contains four vertices and three
fermion propagators. Rescaling the covariant kinetic term by $Z$ therefore
multiplies its kinetic projection by $Z$. A mass insertion adds one
propagator and one source vertex, leaving the mass projection multiplied
by its source normalization. The physical counterterm insertions are
thus $a_pA_2/\epsilon$ and $c_pC_2/\epsilon$. Including the evanescent
insertion gives
\begin{equation}\label{eq:d4_outer_terms}
\begin{gathered}
 Q=c_p^2-a_p^2,\qquad P=c_pc_f-a_pa_f,\\
 T_{4,-1}=Q,\qquad T_{40}=P+zh.
\end{gathered}
\end{equation}
Here $T_{4,-1}$ and $T_{40}$ are the pole and finite coefficients of the
outer two-loop integral, including the subtraction signs. In particular,
\begin{equation}\label{eq:d4_evaluated_terms}
\begin{aligned}
 P&=\frac{7L}{9}+\frac{775}{288}-\frac{17\pi^2}{192},\\
 T_{40}&=\frac{7L}{9}+\frac{31877}{10080}-\frac{17\pi^2}{192}.
\end{aligned}
\end{equation}

Let $B_{42}$ and $B_{41}$ be the double and simple poles of the complete
bare difference $C_4-A_4$. Summing the four-loop graphs at $N=1$ gives
\begin{equation}\label{eq:d4_bare_poles}
\begin{aligned}
 B_{42}&=-\frac7{36},\\
 B_{41}&=-\frac{7L}{9}-\frac{14687}{3360}
              +\frac{1283\pi^2}{2304}.
\end{aligned}
\end{equation}
Expanding the subtracted logarithm of the mass-to-kinetic ratio gives
\begin{equation}\label{eq:d4_assembly}
 d_4^{\rm W}=8B_{41}+4T_{40}+4P
            =8B_{41}+8P+4zh.
\end{equation}
The superscript W denotes the Ward-preserving subtraction scheme.
The factors eight and four come from $(p^2)^{-4\epsilon}$ and
$(p^2)^{-2\epsilon}$. Finiteness requires $8B_{42}+4Q=0$; the squared
momentum logarithm vanishes by the same identity. The constant $L$ also
cancels in \eqref{eq:d4_assembly}.

The evanescent term is required for the physical mass dimension. In the
enlarged minimal-subtraction basis, $v_0=v+z/(k^2\epsilon)+\cdots$ gives
$\beta_v=4z/k^2+\cdots$, while
$\partial_v\log[(1-C)/(1-A)]=-h/k^2+\cdots$. Writing
$\Delta_S=2-\gamma_m$, finite matching to the physical source shifts
$\gamma_m$ by $4zh/k^4$.
Together with the local minimal-subtraction simple pole $B_{41}+P+zh$, this gives
\eqref{eq:d4_assembly}. Finite physical field or source normalizations
do not change the momentum logarithm.

To match the level, keep an ordinary paired infrared mass $M\mathbf1$
and a finite Maxwell regulator while evaluating the proper odd photon
response. The self-energy and vertex corrections in panels (h) and (i)
of Figure~\ref{fig:d4_representatives} give, up to their common
Euclidean phase,
\begin{equation}\label{eq:d4_massive_matching}
\begin{aligned}
 \Pi_{\rm odd}^{\rm SE}&=-\frac{4(d-4)(d-2)}d\,gN J_{111},\\
 \Pi_{\rm odd}^{\rm V}&=+\frac{4(d-4)(d-2)}d\,gN J_{111},
\end{aligned}
\end{equation}
where the self-energy term includes both placements and
\begin{equation}
\begin{aligned}
 J_{111}&=\int\frac{d^dq\,d^dh}{(2\pi)^{2d}}
 \frac1{(q^2+M^2)(q-h)^2(h^2+M^2)}\\
 &=\frac1{64\pi^2\epsilon}+\bigO(1).
\end{aligned}
\end{equation}
Their sum vanishes before the master integral is expanded. The Ward
identity also makes the massive four-current vertex quadratic in the
two external momenta, so sewing its other legs produces no linear
parity-odd response, as in the Coleman--Hill argument~\cite{ColemanHill:1985}. Taking $d\to3$ at fixed regulator masses, then
removing the Maxwell regulator and finally the infrared mass, gives
$\eta=0$ in $k_{\rm W}=k+\eta/k+\bigO(k^{-3})$, where $k_{\rm W}$ is the level in the Ward-preserving scheme and $k$ the level fixed by the massive phases. The one-loop anomaly phase is
fixed as in Appendix~\ref{app:oneloop}. Thus $d_4=d_4^{\rm W}$.
The finite two-loop
parity-odd photon response of the massless theory~\cite{Hong:1992qhi} is
included in the bare four-loop diagrams.

Keeping the flavor powers separate gives
\begin{equation}\label{eq:d4_flavor_check}
 d_4(N)=\frac{\pi^2}{288}(352+520N+192N^2+15N^3)
       -\frac{92+153N+67N^2}{27}.
\end{equation}
At $N=1$, this gives \eqref{eq:d4_exact}. The $N^3$ term agrees with the
expansion of the leading large-flavor result, eq.~(29)
of~\cite{DiPietro:2023zqn}.

\suppressfloats[t]
\subsection{Scalars at two loops}\label{app:scalar}
 
The vacuum-polarization diagram (B1) has $V_\mu=(2p-q)_\mu$ at both vertices:
\begin{equation}
\begin{aligned}
 \Sigma_{B1}&=\int_q V_\mu V_\nu G(p-q)
 \frac{g^2N_{\rm f}^{\phi}}{16|q|}P_{\mu\nu}(q),\\
 V_\mu P_{\mu\nu}V_\nu&=4\big[p^2-(p\cdot\hat q)^2\big]
 \ \to\ \frac83p^2.
\end{aligned}
\end{equation}
The numerator is $\bigO(p^2)$, giving $\Sigma_{B1}=\tfrac{g^2N_{\rm f}^{\phi}}{6}p^2\int_q|q|^{-3}$. At $p=0$, the scalar vertex is longitudinal and its contraction with the transverse polarization vanishes. Thus
\begin{equation}
z_\phi^{(B1)}=\frac{g^{2}N_{\rm f}^{\phi}}{12\pi^{2}}=\frac{N_{\rm f}^{\phi}}{3k^{2}},\qquad z_{m^2}^{(B1)}=0 .
\end{equation}
 
The mass insertion in a closed scalar loop enters through the seagull tadpole (B2), since the rainbow vanishes at zero external momentum. Closing both legs of the seagull, with vertex factor $-2\delta_{\mu\nu}$ and symmetry factor $\tfrac12$, gives
\begin{equation}
\Sigma_{B2}=-\delta_{\mu\nu}\int_q(D^{\rm full}-D)_{\mu\nu}
=-2g^2N_{\rm f}^{\phi}\int_q\frac{\Pi_\phi(q,m)}{q^2}
\ \supset\ -\frac{g^2N_{\rm f}^{\phi}m^2}{2}\int_q\frac{1}{|q|^3},
\end{equation}
using the $\frac{m^{2}}{4|q|}$ term of \eqref{eq:PiB}. The $\frac{|q|}{16}$ and $-\frac{m}{2\pi}$ terms give power divergences
only. Hence
\begin{equation}
z_\phi^{(B2)}=0,\qquad z_{m^2}^{(B2)}=-\frac{g^{2}N_{\rm f}^{\phi}}{4\pi^{2}}=-\frac{N_{\rm f}^{\phi}}{k^{2}} .
\end{equation}
 
The sunset (B3) joins two seagull vertices by two Chern--Simons lines. The contraction
\begin{equation*}
E_{\mu\nu}(l_1)E_{\mu\nu}(l_2)=2\hat l_1\cdot\hat l_2
\end{equation*}
and the combinatorial factor $2$ give
\begin{equation}
\begin{aligned}
\Sigma_{B3}&=2\int_{l_1}\!\int_{l_2}D_{\mu\nu}(l_1)D_{\mu\nu}(l_2)\,G(p-l_1-l_2)
=4g^{2}\int_Q\mathcal K(Q)\,G(p-Q),\\
\mathcal K(Q)&=\int_l\frac{l\cdot(Q-l)}{l^{2}(Q-l)^{2}}=\frac{|Q|}{16},
\end{aligned}
\end{equation}
so that $\Sigma_{B3}=\tfrac{g^{2}}{4}\int_Q\frac{|Q|}{(p-Q)^{2}+m^{2}}$. Expanding in $m^{2}$ at $p=0$ and to
second order in $p$ at $m=0$ gives the logarithmic coefficients below. For the latter expansion, the angular average is $(Q-p)^{-2}\to Q^{-2}+\tfrac13p^{2}Q^{-4}$. Thus
\begin{equation}
z_\phi^{(B3)}=\frac{g^{2}}{24\pi^{2}}=\frac{1}{6k^{2}},\qquad z_{m^2}^{(B3)}=-\frac{g^{2}}{8\pi^{2}}=-\frac{1}{2k^{2}} .
\end{equation}
The other Wick contraction of the two seagulls, with a closed scalar loop, is scaleless and vanishes.
 
The crossed rainbow (B4) has vertex factors $V_1=2p-q$, $V_2=2p-2q-l$, $V_3=2p-q-2l$, $V_4=2p-l$ in order along the line, giving
\begin{equation}
\Sigma_{B4}=\int_q\int_l\big(V_3\cdot D(q)\cdot V_1\big)\big(V_4\cdot D(l)\cdot V_2\big)\,G(p-q)G(p-q-l)G(p-l).
\end{equation}
The numerator has no $\bigO(p^{0})$ or $\bigO(p)$ term, and
\begin{equation}
\big(V_3\cdot D(q)\cdot V_1\big)\big(V_4\cdot D(l)\cdot V_2\big)
=\frac{16g^2[p\cdot(q\times l)]^2}{q^2l^2}.
\end{equation}
Therefore $z_{m^2}^{(B4)}=0$. The scalar crossed numerator gives
\begin{equation}
\begin{aligned}
 I_5&=\int_{S^5}d\Omega_5\,\frac{|q\times l|^2}{q^4l^4(q+l)^2}\\
 &=8\pi^2\int_{-1}^1dx\int_0^\infty dt\,
 \frac{1-x^2}{t^2+2tx+1}=2\pi^4.
\end{aligned}
\end{equation}
Here $t=|l|/|q|$ and $x=\hat q\cdot\hat l$, as for (F4). The remaining radial integral gives the ultraviolet logarithm, whose coefficient is
\begin{equation}
z_\phi^{(B4)}=\frac{16g^{2}}{3(2\pi)^{6}}I_{5} = \frac{g^{2}}{6\pi^{2}}{}=\frac{2}{3k^{2}}.
\end{equation}

The remaining diagrams vanish. In (B5), at $p=0$ each cubic vertex is proportional to the momentum of the photon it emits,
$E_{\mu\nu}(q)q_\nu=0$. At $\bigO(p^{2})$, both powers of $p$ must come from the vertices, and the remaining integrand factorizes into $\int_q \frac{E(q)}{|q|^{3}}$ times $\int_l \frac{E(l)}{|l|^{3}}$, each odd and hence zero. Diagram (B6) contains the vanishing one-loop self-energy $\Sigma^{(1)}_\phi$. Diagrams with a single photon attached to a closed loop vanish because $\langle j_\mu\rangle=0$.

Summing the logarithmic coefficients gives
\begin{equation}
\begin{aligned}
z_\psi&=\frac{N_{\rm f}^{\psi}+1}{12k^2},&
 z_m&=-\frac{5(N_{\rm f}^{\psi}+1)}{4k^2},\\
 z_\phi&=\frac{2N_{\rm f}^{\phi}+5}{6k^2},&
 z_{m^2}&=-\frac{2N_{\rm f}^{\phi}+1}{2k^2}.
\end{aligned}
\end{equation}
Equations~\eqref{eq:DeltaF_ab} and~\eqref{eq:DeltaB_AB} then give the singlet results in \eqref{eq:twoloop_F} and~\eqref{eq:twoloop_B}. Omitting (F2) and (B2) gives the corresponding flavor-adjoint results.

\section{Collider amplitudes and stress-tensor perturbation theory}\label{app:fixedflavor}

We derive the current and stress-tensor collider coefficients of Sections~\ref{sec:collider_coordinates} and~\ref{sec:stress_collider}, the stress--scalar interference relation, and the leading correction to the stress-tensor two-point function. Throughout this appendix $k$ denotes the fermionic level $k^\psi$, and $g=2\pi/k$. Integrating out the Abelian gauge field gives the interaction \eqref{eq:bilocal_V}. For a matter operator $X$,
\begin{equation}\label{eq:linked_expansion}
\begin{aligned}
\langle X\rangle_g
 &=\frac{\langle X\,e^{-gV}\rangle_0}{\langle e^{-gV}\rangle_0}\\
 &=\langle X\rangle_0-g\langle XV\rangle_{0,L}
 +\frac{g^2}{2}\langle XVV\rangle_{0,L}+\cdots.
\end{aligned}
\end{equation}
The denominator cancels vacuum factors. The subscript $L$ denotes contractions connected by matter or Chern--Simons lines, including those with several fermion loops. A connected contraction of $n$ bilinears is a single fermion cycle,
\begin{equation}
C_n(1,\ldots,n)=-\sum_{\sigma\in S_{n-1}}
 \operatorname{tr}\!\left[V_1S_{1\sigma_2}V_{\sigma_2}
 S_{\sigma_2\sigma_3}\cdots V_{\sigma_n}S_{\sigma_n1}\right].
\end{equation}
The full free correlator is a sum over partitions of the labels into cycles. Cycles with an odd number of current insertions vanish by charge conjugation.

\subsection{Two-particle amplitudes}
In Lorentzian signature, take the total momentum to be $Q=(1,0,0)$. Summing over outgoing states gives the energy-weighted spectral density
\begin{equation}\label{eq:cut_formula}
\begin{aligned}
 N_{ij}(\vartheta)&=\sum_X\frac1{S_X}\int d\Phi_X(Q)\,
 (A_X^i)^*A_X^j\sum_{a\in X}E_a\delta(\vartheta-\vartheta_a),\\
 A_X^i&=\langle X|j^i(0)|0\rangle.
\end{aligned}
\end{equation}
Omitting the detector insertion gives the spectral density $\rho_{ij}=\rho\delta_{ij}$. With $Q^0=1$, the dimensionless matrix in \eqref{eq:energy_matrix} is $(M_J)_{ij}=2\pi N_{ij}/\rho$. Pure Chern--Simons theory has no propagating photon, so only two- and four-particle states contribute through order $g^2$. Overall phases of the amplitudes cancel in \eqref{eq:cut_formula}. In the free theory the amplitude polarized along the detector, $A_\parallel=n\cdot A$, vanishes, $A^{(0)}_\parallel=0$, and $\rho^{(0)}=1/8$, giving $M_J^{(0)}=\operatorname{diag}(2,0)$ and the Dirac endpoint $(-1,0)$.

\begin{figure}[tp]
\centering
\begin{tikzpicture}[scale=0.9]
\begin{scope}
\node[tlvtx] (j) at (0,0){}; \node[tllab,left] at (-0.1,0){$j^{\parallel}$};
\draw[tlfermion] (j)--(2.2,1.0); \draw[tlfermion] (2.2,-1.0)--(j);
\node[tlvtx] (u) at (1.3,0.59){}; \node[tlvtx] (d) at (1.3,-0.59){};
\draw[tlphoton] (u)--(d);
\node[tllab] at (2.5,1.0){$p$}; \node[tllab] at (2.5,-1.0){$\bar p$};
\node[tllab] at (1.1,-1.6){(a) $t_{\rm vertex} = \tfrac14$};
\end{scope}
\begin{scope}[xshift=5.0cm]
\node[tlvtx] (j) at (0,0){}; \node[tllab,left] at (-0.1,0){$j^{\parallel}$};
\draw[tlfline] (0.5,0) circle (0.5);
\node[tlvtx] (b) at (1.0,0){};
\draw[tlphoton] (b)--(1.9,0);
\node[tlvtx] (v) at (1.9,0){};
\draw[tlfermion] (v)--(3.0,0.9); \draw[tlfermion] (3.0,-0.9)--(v);
\node[tllab] at (3.3,0.9){$p$}; \node[tllab] at (3.3,-0.9){$\bar p$};
\node[tllab] at (1.5,-1.6){(b) $t_{\rm bubble} = \tfrac1{16}$};
\end{scope}
\begin{scope}[xshift=10.3cm]
\node[tlvtx] (j) at (0,0){}; \node[tllab,left] at (-0.1,0){$j^{\mu}$};
\draw[tlfermion] (j)--(1.1,0.75); \draw[tlfermion] (1.1,0.75)--(2.4,1.3);
\draw[tlfermion] (2.4,-1.0)--(j);
\node[tlvtx] (e) at (1.1,0.75){};
\draw[tlphoton] (e)--(2.0,0.0);
\node[tlvtx] (f) at (2.0,0.0){};
\draw[tlfermion] (f)--(2.9,0.5); \draw[tlfermion] (2.9,-0.5)--(f);
\node[tllab] at (2.7,1.3){$1$}; \node[tllab] at (2.7,-1.0){$2$}; \node[tllab] at (3.15,0.5){$3$}; \node[tllab] at (3.15,-0.5){$4$};
\node[tllab] at (1.5,-1.6){(c) one of eight trees in $M^{\mu}$};
\end{scope}
\end{tikzpicture}
\caption{Cut contributions to the collider coordinates at fixed flavor number. The two-particle diagrams (a) and (b) give $t=1/4+1/16=5/16$ and $p_-=2gt$. The Abelian current bubble (b) accounts for the difference between $b=5\pi/4$ and the planar rank-one substitution $\pi$. Diagram (c) is one of eight four-particle trees, from four assignments of the primary pair and two photon attachments. Their antisymmetrized sum $M^\mu$ gives the phase-space integral $r$ in \eqref{eq:r_integral}.}
\label{fig:collider_cuts}
\end{figure}
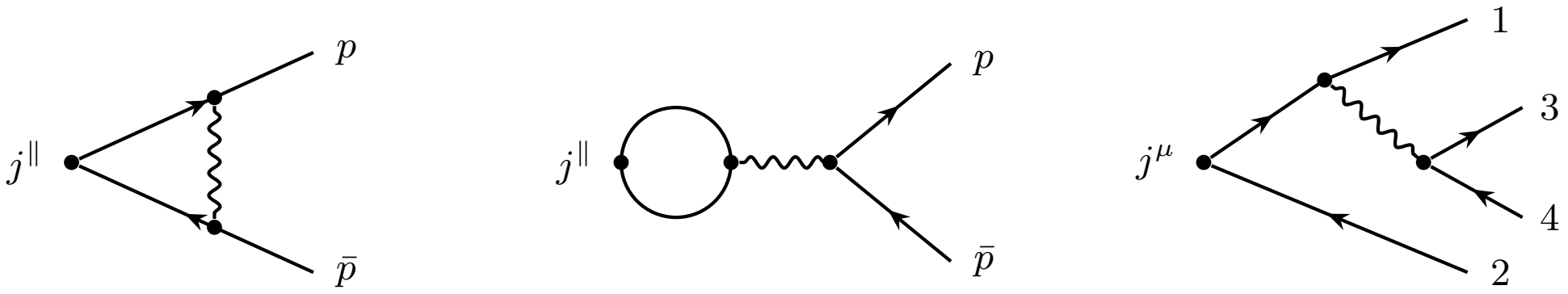

The two diagrams in Figure~\ref{fig:collider_cuts}(a,b) generate the parallel amplitude at order $g$. Let $A_\parallel=n\cdot A$ and $A_\perp=e_1\cdot A$, with $n$ and $e_1$ as in \eqref{eq:energy_matrix}. Writing $A_\parallel=g\,t\,A^{(0)}_\perp+\bigO(g^2)$, the vertex contribution is $t_{\rm vertex}=1/4$. With the fermion momentum $p$ along the first spatial axis and $l^y$ the loop-momentum component along the second, it follows from the dimensionally regulated master integrals
\begin{equation*}
 \int_l\frac{1}{(p-l)^2(\bar p+l)^2}=-\frac18,\qquad
 \int_l\frac{(l^y)^2}{l^2(p-l)^2(\bar p+l)^2}=\frac1{16},
\end{equation*}
evaluated as Lorentzian integrals, with metric $(+,-,-)$ and the Feynman prescription, after analytic continuation to $Q^0=1$. The current bubble gives $t_{\rm bubble}=1/16$ per flavor. Self-energy and state-normalization terms multiply the vanishing Born amplitude, so at one flavor $t=5/16$ and
\begin{equation}
p_{-} = 2g\,t+\bigO(g^{3}) = \frac{5g}{8}+\bigO(g^3) = \frac{5\pi}{4k^{\psi}}+\bigO((k^\psi)^{-3}).
\end{equation}
The two-particle energy matrix is an outer product of the polarization amplitudes. Its parallel entry through order $g^2$ is therefore $2g^2t^2$, giving $a_{2\text{-particle}}=8\pi^2t^2=25\pi^2/32=b^2/2$. This is the displacement along the circle induced by the first-order rotation. The four-particle states supply the inward displacement.

The zero-level large-flavor calculation of~\cite{Guo:2026pbo} uses the same detector direction: the free two-particle amplitude vanishes, so its interference with a virtual correction vanishes as well. There the square of the corrected two-particle amplitude first contributes at relative order $N_{\rm f}^{-2}$, and the four-particle cut alone fixes the order-$1/N_{\rm f}$ flux. The authors check this flux independently against derivatives of the squashed-sphere free energy~\cite{Guo:2026pbo}. At fixed flavor number the corrected amplitude is instead of order $1/k^\psi$. Its square contributes at the same order as the cut below, giving $a=b^2/2+r$.

\subsection{Four-particle phase space}
The four-particle contribution is
\begin{equation}\label{eq:r_integral}
\begin{aligned}
r &= 8\pi^{2}\int d\Phi_{4}\,F,\qquad F = \sum_{a = 1}^{4}E_{a}\,\vert\widehat{p}_{a}\cdot\vec{M}\vert^{2},\\
    d\Phi_{4} &= (2\pi)^{3}\delta^{(3)}\Big(Q-\sum_{a}p_{a}\Big)\prod_{a=1}^{4}\frac{d^{2}p_{a}}{(2\pi)^{2}2E_{a}},\\
    M^{\mu} &= A^{\mu}(12;34)+A^{\mu}(34;12)-A^{\mu}(14;32)-A^{\mu}(32;14),
\end{aligned}
\end{equation}
with $Q=(1,0,0)$, metric $(+,-,-)$, fermions $1,3$, and antifermions $2,4$. The prefactor includes the identical-particle factors. Each $A^\mu(ij;kl)$ contains the two attachments of the photon to the primary pair $(ij)$, with the photon converting into the secondary pair $(kl)$. The relative signs in $M^\mu$ follow from exchanging identical fermions. Choose
\begin{equation}
\gamma^0=\begin{pmatrix}0&-i\\i&0\end{pmatrix},\qquad
 \gamma^1=\begin{pmatrix}i&0\\0&-i\end{pmatrix},\qquad
 \gamma^2=\begin{pmatrix}0&i\\i&0\end{pmatrix}.
\end{equation}
A real spinor $\lambda=(x,y)^{\rm T}$ then gives $\slashed p=\lambda\bar\lambda$, where $\bar\lambda=\lambda^{\rm T}\gamma^0$ and $p=((x^2+y^2)/2,-xy,(x^2-y^2)/2)$. Setting $q=p_k+p_l$, the tree amplitude is
\begin{equation}\label{eq:r_trees}
\begin{split}
    A^{\mu}(ij;kl) &= \bar{\lambda}_{i}\bigg[W_{kl}\frac{\slashed{p}_{i}+\slashed{q}}{(p_{i}+q)^{2}}\gamma^{\mu}-\gamma^{\mu}\frac{\slashed{p}_{j}+\slashed{q}}{(p_{j}+q)^{2}}W_{kl}\bigg]\lambda_{j},\\
    W_{kl} &= -\frac{\slashed{p}_{k}-\slashed{p}_{l}}{[kl]},\qquad [kl] = \det(\lambda_{k},\lambda_{l}).
    \end{split}
\end{equation}
Here $W_{kl}$ is the photon line contracted with the secondary current. Adding a multiple of $\slashed q$ cancels between the two attachments by the on-shell Ward identity. We combine these attachments before taking collinear limits.

The phase-space volumes are $\Phi_2(s)=1/(4\sqrt{s})$, $\Phi_3=1/(16\pi)$, and $\Phi_4(s)=\sqrt{s}/(128\pi^2)$, obtained by successive two-body integrations. Thus $r=\langle F\rangle/16$ in the unit-normalized four-body measure. Momentum conservation gives $LL^{\rm T}=\mathbb1_2$ for $L=(\lambda_1,\ldots,\lambda_4)$, and the normalized measure is the invariant measure on orthonormal two-frames in $\mathbb R^4$. Aligning $p_1$ with the second spatial axis gives
\begin{equation}\label{eq:r_frame}
\begin{gathered}
 \lambda_1=(u,0)^{\rm T},\qquad
 \lambda_{j+1}=\big(\sqrt{1-u^2}\,n_j,h_j\big)^{\rm T},\\
 n^2=h^2=1,\qquad n\cdot h=0,\qquad m=n\times h.
\end{gathered}
\end{equation}
The variable $t=u^2=2E_1$ is uniform on $[0,1]$, since the recoil invariant mass squared is $1-t$ and $\Phi_3$ is constant. It is independent of the rotation $R=(n,h,m)\in\mathrm{SO}(3)$, which has Haar measure $dR$. Exchange symmetry and charge conjugation make the four detector terms equal. With $K\equiv u\,M^2$, where $M^2$ denotes the second spatial component,
\begin{equation}\label{eq:r_reduced}
r = \frac{1}{8}\int dR\int_{0}^{1}dt\,t\,(M^{2})^{2} = \frac{1}{4}\int_{0}^{1}u\,du\int dR\,K^{2}.
\end{equation}
Substituting \eqref{eq:r_frame} into \eqref{eq:r_trees} and using the frame constraints reduces the sum of eight diagrams to three denominators with coefficients depending only on $h$. With $\eta_{i}\equiv h_{i}^{2}$, $\eta_{1}+\eta_{2}+\eta_{3} = 1$, and $\delta_{i}\equiv m_{i}^{2}+u^{2}n_{i}^{2}$,
\begin{equation}\label{eq:r_K}
K = \frac{4u^{2}h_{2}}{h_{1}h_{3}}\bigg[-\frac{\eta_{1}(\eta_{2}+2\eta_{3})}{\delta_{1}}+\frac{\eta_{1}^{2}-\eta_{3}^{2}}{\delta_{2}}+\frac{\eta_{3}(2\eta_{1}+\eta_{2})}{\delta_{3}}\bigg].
\end{equation}
The apparent poles at $h_1h_3=0$ cancel in the sum. To average over $R$ at fixed $h\in S^{2}$, choose $e\times f = h$ and write $n = e\cos\psi+f\sin\psi$, $m = e\sin\psi-f\cos\psi$, so that $dR = \frac{d\Omega_{h}}{4\pi}\frac{d\psi}{2\pi}$. With $e^{i\theta_{i}} = \frac{\bar{a}_{i}}{a_{i}}$, $a_{i} = e_{i}-if_{i}$, and the Poisson kernel
\begin{equation}
\mathsf{P}(\theta) = \frac{1-\varrho^{2}}{1-2\varrho\cos\theta+\varrho^{2}} = \sum_{n\in\mathbb{Z}}\varrho^{\vert n\vert}e^{in\theta},\qquad \varrho = \frac{1-u}{1+u},
\end{equation}
we have $u(1-\eta_i)/\delta_i=\mathsf P(2\psi-\theta_i)$. Hence
\begin{equation}
\begin{aligned}
K&=4u\sum_iw_i\mathsf P_i,&
 w_i&=\frac{h_2v_i}{h_1h_3(1-\eta_i)},\\
 \mathcal S&=\sum_iw_i
 =\frac{h_1h_2h_3(\eta_3-\eta_1)}{(\eta_1+\eta_2)(\eta_2+\eta_3)},
\end{aligned}
\end{equation}
where $(v_1,v_2,v_3)=(-\eta_1(\eta_2+2\eta_3),\eta_1^2-\eta_3^2,\eta_3(2\eta_1+\eta_2))$ and $\mathsf P_i=\mathsf P(2\psi-\theta_i)$. The Fourier series gives the angular average as another Poisson kernel with $\varrho\to\varrho^2$:
\begin{equation}
\begin{aligned}
\langle\mathsf P_i^2\rangle_\psi&=\frac{1+u^2}{2u},
 &\langle\mathsf P_i\mathsf P_j\rangle_\psi
 &=\frac{2u(1+u^2)(\eta_i\eta_j+\eta_k)}{\Xi_{ij}},\\
 \Xi_{ij}&=\eta_k(1+u^2)^2+4\eta_i\eta_j u^2,
 &\{i,j,k\}&=\{1,2,3\}.
\end{aligned}
\end{equation}
Subtracting the diagonal value before combining the pair terms cancels the apparent singularities of the individual $w_i$, giving
\begin{equation}
\langle K^{2}\rangle_{\psi} = 8u(1+u^{2})\bigg[\mathcal{S}^{2}-2(1-u^{2})^{2}\sum_{i<j}\frac{\eta_{k}w_{i}w_{j}}{\Xi_{ij}}\bigg].
\end{equation}
The sphere measure is invariant under permutations of the $\eta_i$. Relabeling the pair terms to use the common denominator $\Xi=\Xi_{12}$ and imposing $\sum_i\eta_i=1$ gives
\begin{equation}
\begin{split}
    &-\frac{\eta_2(\eta_2+2\eta_3)(\eta_1-\eta_3)}{\eta_2+\eta_3}
     -\frac{\eta_1(\eta_1+2\eta_3)(\eta_2-\eta_3)}{\eta_1+\eta_3}\\
    &\hspace{1cm}
     -\frac{\eta_3^2(\eta_3+2\eta_2)(2\eta_1+\eta_3)}{(\eta_1+\eta_3)(\eta_2+\eta_3)}
     =-G(\eta_1\eta_2,\eta_3),\\
    &G(P,c)=2P+4c^2-\frac{c^2(1+2c)}{P+c}.
    \end{split}
\end{equation}
Equation~\eqref{eq:r_reduced} then becomes
\begin{equation}\label{eq:r_split}
\begin{aligned}
 r&=\frac{16}{15}\mathcal W
 +4\int_0^1du\,u^2(1+u^2)(1-u^2)^2
 \left\langle\frac{G(\eta_1\eta_2,\eta_3)}\Xi\right\rangle_h,\\
 \mathcal W&=\langle\mathcal S^2\rangle_h.
\end{aligned}
\end{equation}
To evaluate the sphere average, set
\begin{equation*}
 \eta_3=v^2,\qquad \eta_1=(1-v^2)\cos^2\phi,\qquad
 \eta_2=(1-v^2)\sin^2\phi.
\end{equation*}
Then $\langle\cdot\rangle_h=\int_0^1dv\int_0^{2\pi}\frac{d\phi}{2\pi}(\cdot)$.
Partial fractions in $\eta_1$, together with
\begin{equation*}
 \left\langle\frac{1}{1-\eta_1}\right\rangle_\phi=\frac1v,
 \qquad
 \left\langle\frac{1}{(1-\eta_1)^2}\right\rangle_\phi
 =\frac{1+v^2}{2v^3},
\end{equation*}
give the first term in \eqref{eq:r_split}:
\begin{equation}
 \langle\mathcal S^2\rangle_\phi
 =\frac{v(4v^3+5v^2-11v+4)}{8(v+1)},\qquad
 \mathcal W=\frac{17}{12}-2\log2.
\end{equation}
For the second term, write $P=\eta_1\eta_2=(1-v^2)^2\sin^2(2\phi)/4$.
Using
\begin{equation*}
 \left\langle\frac{1}{a+b\sin^2(2\phi)}\right\rangle_\phi
 =\frac{1}{\sqrt{a(a+b)}},
\end{equation*}
we obtain
\begin{equation}
 \begin{aligned}
 \left\langle\frac1{P+\eta_3}\right\rangle_\phi
 &=\frac{2}{v(1+v^2)},&
 \left\langle\frac1\Xi\right\rangle_\phi
 &=\frac{1}{v(1+u^2)\mathcal R},\\
 \mathcal R&=\sqrt{(u^2+v^2)(1+u^2v^2)}.
 \end{aligned}
\end{equation}
Here we used
\begin{equation*}
 \eta_3(1+u^2)^2+u^2(1-\eta_3)^2
 =(u^2+\eta_3)(1+u^2\eta_3).
\end{equation*}
The remaining terms reduce to these averages through
\begin{equation*}
 \begin{aligned}
 \frac{P}{\Xi}
 &=\frac{1}{4u^2}\left(1-\frac{\eta_3(1+u^2)^2}{\Xi}\right),\\
 \frac{1}{(P+\eta_3)\Xi}
 &=\frac{(P+\eta_3)^{-1}-4u^2\Xi^{-1}}{\eta_3(1-u^2)^2}.
 \end{aligned}
\end{equation*}
Multiplying by the full prefactor before taking any limit,
\begin{equation}
\begin{split}
    4u^{2}(1+u^{2})(1-u^{2})^{2}\Big\langle\frac{G}{\Xi}\Big\rangle_{\phi} = {}& 2(1+u^{2})(1-u^{2})^{2}-\frac{8u^{2}(1+u^{2})\,v(1+2v^{2})}{1+v^{2}}\\
    &+\frac{2v\big[-1+10u^{4}-u^{8}+8u^{2}v^{2}(1+u^{4})\big]}{\mathcal{R}}.
    \end{split}
\end{equation}
The first two terms integrate to $128/105$ and $-64/15+(32/15)\log2$.
Adding $16\mathcal W/15$ cancels the logarithms, leaving
\begin{equation}\label{eq:r_double}
r=-\frac{484}{315}+2\int_0^1du\int_0^1dv\,
 \frac{v[-1+10u^4-u^8+8u^2v^2(1+u^4)]}
 {\sqrt{(u^2+v^2)(1+u^2v^2)}}.
\end{equation}
The integrand is bounded as $(u,v)\to(0,0)$, and the double integral converges.
Setting $x=v^2$ makes the square root quadratic in $x$. Define
\begin{equation*}
 \ell(u)=\log\frac{(1+u)^2}{1+u^2},\qquad
 I_j(u)=\int_0^1\frac{x^j\,dx}{\sqrt{(u^2+x)(1+u^2x)}}.
\end{equation*}
The two required integrals are
\begin{equation}
 \begin{aligned}
 I_0(u)&=\frac{\ell(u)}{u},\\
 I_1(u)&=\frac{1+u^2-u}{u^2}-\frac{1+u^4}{2u^2}I_0(u).
 \end{aligned}
\end{equation}
For $I_0$, an antiderivative is
\begin{equation*}
 \frac1u\log\left[2u\sqrt{(u^2+x)(1+u^2x)}+2u^2x+1+u^4\right].
\end{equation*}
Using these expressions, the $v$ integral in \eqref{eq:r_double}, including its factor of two, becomes
\begin{equation*}
 8(1+u^4)(1+u^2-u)+(-5+2u^4-5u^8)\frac{\ell(u)}{u}.
\end{equation*}
The polynomial integrates to $848/105$, so
\begin{equation}
 r=\frac{412}{63}+\int_0^1du\,
 \left(-\frac5u+2u^3-5u^7\right)\ell(u).
\end{equation}
The remaining moments are
\begin{equation}
 \int_0^1\frac{\ell(u)}u\,du=\frac{\pi^2}{8},\qquad
 \int_0^1u^3\ell(u)\,du=\frac16,\qquad
 \int_0^1u^7\ell(u)\,du=\frac3{35}.
\end{equation}
The first follows from $\int_0^1\log(1+u)\,du/u=\pi^2/12$ and the substitution $x=u^2$ in the second logarithm. For the other two, integration by parts gives
\begin{equation*}
 \int_0^1u^{2m-1}\ell(u)\,du
 =\frac{\log2}{2m}-\frac1m\int_0^1\frac{u^{2m}}{1+u}\,du
 +\frac1m\int_0^1\frac{u^{2m+1}}{1+u^2}\,du.
\end{equation*}
The logarithms cancel for $m=2,4$.
Therefore
\begin{equation}\label{eq:r_exact}
\begin{split}
    r &= \frac{412}{63}-\frac{5\pi^{2}}{8}+\frac{1}{3}-\frac{3}{7} = \frac{58}{9}-\frac{5\pi^{2}}{8} = 0.2759416937635953\ldots,\\
    a &= \frac{25\pi^{2}}{32}+r = \frac{58}{9}+\frac{5\pi^{2}}{32} = 7.9865701321\ldots.
    \end{split}
\end{equation}
This gives the leading radial deficit
$1-p_+^2-p_-^2=2r/k^2+\bigO(k^{-4})$.

\subsection{The cubic parity-odd coefficient}\label{app:cubic_current}
At order $g^3$, the odd energy numerator contains two-particle interference between orders $(0,3)$ and $(1,2)$, together with interference between the four-particle tree and one-loop amplitudes. We compute their sum by matching the hard current OPE onto the stress tensor. The calculation also determines the order-$g^2$ state normalization.

Let $\mathcal G^{\rm amp}_{\mu\nu}(p,K)$ denote the amputated two-current, two-fermion Green function with a common soft fermion momentum $p$, computed with the Euclidean Feynman rules of Appendix~\ref{app:rules} and current insertions $\gamma_\mu$. We remove its common overall Euclidean phase by defining $\mathcal G_{\mu\nu}=i\mathcal G^{\rm amp}_{\mu\nu}$. All projections below use this reduced amplitude. The current $j_\mu(K)=\int d^3x\,e^{iK\cdot x}j_\mu(x)$ carries momentum $K$ into the graph, and $j_\nu$ carries $-K$. Set $K^2=1$ and define
\begin{equation}
F_{\mu\nu;\rho\sigma}
 =\left.\frac{\partial}{\partial p^\sigma}
 \operatorname{tr}\big[\gamma_\rho\mathcal G_{\mu\nu}(p,K)\big]\right|_{p=0}.
\end{equation}
The singlet spin-two bilinear is the only gauge-invariant, charge-conjugation-even operator of dimension three in this channel. The gauge Ward identity completes its derivative into a covariant derivative, giving the stress tensor. Equation-of-motion terms have vanishing symmetric traceless projection. There is also no independent evanescent spin-two bilinear in this source: its odd Clifford grade selects the physical structure $\bar\psi\gamma_{(\rho}D_{\sigma)}\psi$, while an evanescent derivative cannot carry physical spin two. The common stress-tensor matrix element therefore cancels in ratios of the hard tensor coefficients. We omit external soft-fermion self-energies and photon bridges that separate the two currents. The latter are restored by current dressing below.

We regulate the gauge field with a Maxwell term and keep the Levi-Civita tensor in a physical three-dimensional subspace~\cite{Giavarini:1992xz}. Loop momenta and the Clifford algebra are continued to $d=3-2\epsilon$, with $\operatorname{tr}\mathbf1=2$. We take $d\to3$ at fixed Maxwell mass $M$ and a nonzero auxiliary fermion mass, then send $M\to\infty$ before removing the infrared mass. The critical fermion mass is tuned to zero.\footnote{The even traces can equivalently be obtained from parity-paired four-component fermions with $N_{\rm f}^{\psi}/2$ flavors, followed by continuation of the flavor polynomial. The massless nonlocal amplitudes agree, and the parity-anomaly phase is fixed by the stated level convention.}

Let $\bar\delta_{\mu\nu}$ be the physical metric, with $\bar\delta_{\mu\mu}=3$ and $\bar\delta_{\mu\nu}K_\nu=K_\mu$. Epsilon tensors contract with $\bar\delta$, while fermion slash momenta retain their full $d$-dimensional components. With $P_{\mu\nu}=\bar\delta_{\mu\nu}-K_\mu K_\nu$, the physical projections are
\begin{equation}\label{eq:current_ope_projectors}
\begin{aligned}
Q_{\rho\sigma}&=\frac{3K_\rho K_\sigma-\bar\delta_{\rho\sigma}}8,\\
W&=\frac1{16}\left(P_{\mu\rho}P_{\nu\sigma}
 +P_{\mu\sigma}P_{\nu\rho}-P_{\mu\nu}P_{\rho\sigma}\right)F_{\mu\nu;\rho\sigma},\\
S&=W-P_{\mu\nu}Q_{\rho\sigma}F_{\mu\nu;\rho\sigma},\\
D&=\varepsilon_{\mu\nu\lambda}K_\lambda
 Q_{\rho\sigma}F_{\mu\nu;\rho\sigma}.
\end{aligned}
\end{equation}
With this phase convention, the free projections are $W=2$, $S=D=0$. The common phase cancels from the ratios $S/W$ and $D/W$. In the three-dimensional limit, the proper collider coordinates are
\begin{equation}\label{eq:proper_collider_ope}
\widetilde p_+=-1+\frac SW,\qquad \widetilde p_-=\frac DW.
\end{equation}

For $N=N_{\rm f}^{\psi}$, remove a common physical field factor and write
\begin{equation}\label{eq:current_ope_expansion}
\begin{aligned}
W&=2+g^2(w_0+Nw_1)+\bigO(g^4),\\
S&=g^2\left[\frac{22}{9\pi^2}
 +N\left(\frac7{9\pi^2}-\frac1{16}\right)\right]+\bigO(g^4),\\
D&=g+g^3(d_0+Nd_1+N^2d_2)+\bigO(g^5).
\end{aligned}
\end{equation}
The even projections reproduce the two- and four-particle result above. At cubic order, the Wick expansion of \eqref{eq:bilocal_V} gives 296 reversal pairs with no closed fermion loop and 276 orderings with one closed loop, each counted with its Wick multiplicity. This includes the class with three photon connections and one current on each fermion cycle. The terms with two closed loops are a box with a free polarization insertion and a serial pair of free polarizations.

The large-$M$ expansion also generates local matching terms. At fixed $M$, a graph with minimal matter vertices, $L$ loops, and $E_a,E_\psi$ external fields has superficial ultraviolet degree $4-E_a-3E_\psi/2-L$. The candidate one-loop fermion logarithm has an odd leading integrand, and the gauge Ward identity forbids a momentum-independent two-loop gauge counterterm. The evanescent part of the exact Maxwell--Chern--Simons propagator improves the ultraviolet degree by two and vanishes after subtraction at fixed infrared mass. The surviving soft propagator is $\varepsilon_{\mu\nu\rho}\bar q_\rho/q^2$. Local terms of dimension at most three are the critical mass, physical and evanescent kinetic terms, and the Chern--Simons level. The common physical field factor cancels in $D/W$, and the level is fixed by the odd polarization below.

The two-loop fermion self-energy determines the remaining evanescent counterterm. An infrared mass isolates the logarithmic sunset residue $1/(64\pi^2\epsilon)$. Expanding the nested, crossed, and polarization-insertion graphs to first order in the external momentum gives physical and evanescent kinetic pole residues
\begin{equation}
\rho_{\rm phys}=\frac{1+N}{192\pi^2},\qquad
\rho_{\rm ev}=-\frac{3(4+N)}{320\pi^2}.
\end{equation}
The factor $\mu^{4\epsilon}$ converts the physical pole residues to the wavefunction logarithms in Appendix~\ref{app:fermion}. After removing the common physical kinetic term, their difference gives
\begin{equation}\label{eq:current_ev_counterterm}
\begin{aligned}
\delta\mathcal L_{\rm ev}
 &=\frac{g^2}{\epsilon}(z_0+Nz_1)
   \bar\psi\slashed D_{\rm ev}\psi,\\
z_0&=-\frac{41}{960\pi^2},\qquad
z_1=-\frac7{480\pi^2}.
\end{aligned}
\end{equation}
Here $D_{\rm ev}$ acts in the complementary $d-3$ directions. These counterterms must be retained in taking the physical limit~\cite{Anselmi:2004bu}. They have no tree contribution to $W$. Inserting them in the one-photon odd source gives
\begin{equation}\label{eq:current_ev_odd_shift}
\delta d_0=-\frac{4141}{92160\pi^2},\qquad
\delta d_1=-\frac{707}{46080\pi^2}.
\end{equation}
To obtain these shifts, vary the evanescent kinetic coefficient $t_{\rm ev}$ and rescale the evanescent loop momentum. The variation is $\partial_{t_{\rm ev}}D_{[g]}=-(d-3)D_{[g]}+2H_{[g]}$, where $H_{[g]}$ inserts $\ell_{\rm ev}^2/\ell^2$ in the photon integrand. The one-loop reduction gives $\lim_{\epsilon\to0}\partial_{t_{\rm ev}}D_{[g]}/\epsilon=101/96$, and hence $\delta d_i=101z_i/96$.

Integration-by-parts reduction with FORM and \textsc{Forcer}~\cite{Ruijl:2017dtg,Ruijl:2017cxj} gives the six-master basis $A,B,C,D,P,N$ defined in Appendix~\ref{app:TT_setup}. Denoting the master label by $M$, the first two cubic coefficients are
\begin{equation}
d_i=\lim_{\epsilon\to0}\frac{\sum_M u_M^{(i)}M}{(4\pi)^{3d/2}}
 +\delta d_i,\qquad i=0,1.
\end{equation}
Table~\ref{tab:current_cubic_masters} gives the coefficients through the orders needed for the finite limit. The double poles, simple poles, and regulator logarithms cancel in each sum. The resulting projections are
\begin{equation}\label{eq:current_ope_coefficients}
\begin{aligned}
w_0&=-\frac{1193}{1680\pi^2},&w_1&=-\frac{29}{630\pi^2},\\
d_0&=\frac{97}{96}-\frac{111659}{10080\pi^2},&
d_1&=\frac{25}{96}-\frac{4997}{1680\pi^2},\\
d_2&=-\frac{\pi^2+8}{512\pi^2}.
\end{aligned}
\end{equation}
We form the normalized ratio before taking $d\to3$. Since these sums are finite, $\widetilde p_-=g/2+g^3(c_0+Nc_1+N^2c_2)+\bigO(g^5)$, with
\begin{equation}
c_0=\frac{d_0}{2}-\frac{w_0}{4},\qquad
c_1=\frac{d_1}{2}-\frac{w_1}{4},\qquad c_2=\frac{d_2}{2}.
\end{equation}
In particular, $c_0=97/192-193/(36\pi^2)$ and $c_1=25/192-425/(288\pi^2)$.

\begin{table}[tp]
\centering\small
\renewcommand{\arraystretch}{1.6}
\begin{tabular}{ccc}
\toprule
Master & $u_M^{(0)}$ & $u_M^{(1)}$\\
\midrule
$A$ & $32$ & $16$\\
$B$ & $\displaystyle\frac{76}{\epsilon}-\frac{136595}{288}-\frac{14919523}{181440}\epsilon$
    & $\displaystyle\frac{14}{\epsilon}-\frac{9337}{432}+\frac{17144849}{90720}\epsilon$\\
$C$ & $\displaystyle-\frac{68}{3\epsilon}$ & $\displaystyle-\frac5\epsilon$\\
$D$ & $\displaystyle-\frac{19}{3\epsilon^2}+\frac{92819}{3456\epsilon}+\frac{116097913}{311040}$
    & $\displaystyle-\frac7{6\epsilon^2}-\frac{2759}{5184\epsilon}+\frac{14667613}{155520}$\\
$P$ & $416$ & $156$\\
$N$ & $-12$ & $-10$\\
\bottomrule
\end{tabular}
\caption{Bare master coefficients for the cubic odd current OPE, before the counterterms \eqref{eq:current_ev_odd_shift}. The second and third columns give the flavor-independent contribution and the contribution with one additional fermion loop, respectively. Terms that vanish in the finite limit are omitted.}
\label{tab:current_cubic_masters}
\end{table}

To restore the photon bridges, write the transverse inverse gauge propagator, with $K$ flowing in at $\mu$ as for the currents (opposite to Appendix~\ref{app:rules}), as $|K|(A P+B E)$, with $E_{\mu\nu}=\varepsilon_{\mu\nu\rho}K_\rho$ and
\begin{equation}\label{eq:current_polarization_cubic}
\begin{aligned}
A&=\frac N{16}+g^2(Na_1+N^2a_2)+\bigO(g^4),&
B&=\frac1g+N\beta g+\bigO(g^3),\\
a_1&=-\frac1{128}+\frac{29}{576\pi^2},&
a_2&=-\frac1{1024}+\frac{23}{2304\pi^2},\\
\beta&=\frac{4+\pi^2}{64\pi^2}.
\end{aligned}
\end{equation}
The two-photon six-current loop gives the bare part of $a_1$. Inserting a free polarization into the four-current loop gives the bare part of $a_2$. The counterterms \eqref{eq:current_ev_counterterm} shift these current projections by $z_0/8$ and $z_1/8$, respectively, yielding the values above. The latter agrees with the topological-current result of~\cite{Giombi:2016fct} after converting the flavor convention. Both longitudinal sums vanish at arbitrary $d$, and the same prescription reproduces the odd polarization $\beta$ of~\cite{Chen:1993cd}. We use the parity-symmetric level $k^\psi$ without a further coupling redefinition.

Putting $s=-A/B$, the normalized coordinates are
\begin{equation}\label{eq:current_external_rotation}
p_+=\frac{(1-s^2)\widetilde p_+-2s\widetilde p_-}{1+s^2},\qquad
p_-=\frac{(1-s^2)\widetilde p_-+2s\widetilde p_+}{1+s^2}.
\end{equation}
At first order $s=-gN/16$, $\widetilde p_+=-1$ and $\widetilde p_-=g/2$, so $p_-=\widetilde p_--2s+\bigO(g^3)=g/2+gN/8+\bigO(g^3)$. The photon bridges therefore add to the vertex term, in agreement with $t=1/4+N/16$ from Figure~\ref{fig:collider_cuts}. The full state norm relative to its free value is
\begin{equation}\label{eq:current_finite_norm}
\mathcal Z=\frac{16A}{Ng^2(A^2+B^2)}
 =1+g^2\left[16(a_1+Na_2)-\frac{N^2}{256}-2N\beta\right]+\bigO(g^4).
\end{equation}
Expanding the unnormalized energy matrix and dividing by $\mathcal Z$ gives the same result. At one flavor this division subtracts $5\mathcal Z_{[g^2]}/8$ from the cubic numerator in powers of $g$.

For general flavor number the final expansion is
\begin{equation}\label{eq:current_cubic_flavors}
\begin{gathered}
p_-=\frac{\pi(1+N/4)}{k^\psi}
 +\frac{B_0+NB_1+N^2B_2+N^3B_3}{(k^\psi)^3}
 +\bigO((k^\psi)^{-5}),\\
\begin{aligned}
B_0&=\frac{97\pi^3}{24}-\frac{386\pi}{9},&
B_1&=\frac{11\pi^3}{12}-\frac{110\pi}{9},\\
B_2&=-\frac{17\pi}{48}-\frac{5\pi^3}{128},&
B_3&=-\frac{\pi^3}{256}.
\end{aligned}
\end{gathered}
\end{equation}
The two highest flavor powers also follow from the free polarization insertions and their two- and four-particle cuts. Setting $N=1$ gives $b_3$ in \eqref{(p+, p-)_Dirac}.

The same inverse response gives the topological-current normalization,
\begin{equation}
q_J=\frac4{\pi^2}\frac{A}{A^2+B^2}.
\end{equation}
At one flavor its expansion yields $j_4$ in \eqref{eq:top_largek}. A cut representation of $a_4$ would require the order-$g^4$ two- and four-particle terms, the six-particle tree square, and the order-$g^2$ state normalization; Appendix~\ref{app:quartic_current} obtains $a_4$ from the current OPE instead.

\subsection{The quartic even coefficient}\label{app:quartic_current}
We continue the hard current OPE of Appendix~\ref{app:cubic_current} to order $g^4$. Write
\begin{equation}
S=g^2S_2+g^4S_4+\bigO(g^6),\qquad W=2+g^2W_2+\bigO(g^4),
\end{equation}
with $S_2$ and $W_2$ given in \eqref{eq:current_ope_expansion}. Expanding \eqref{eq:proper_collider_ope}, rotated as in \eqref{eq:current_external_rotation}, to order $g^4$ gives, at one flavor,
\begin{equation}\label{eq:a4_from_S4}
a_4=8\pi^4S_4+\frac{6593\pi^4}{6144}+\frac{110519}{11340}-\frac{10879\pi^2}{840}.
\end{equation}
Since $S$ vanishes at tree level, $W_4$ does not enter, and $S_4$ is the only new input.

The Wick expansion of \eqref{eq:bilocal_V} at fourth order, with the projections \eqref{eq:current_ope_projectors} and the regularization of Appendix~\ref{app:cubic_current}, generates the four-loop graphs. Identifying graphs related by charge conjugation of any fermion line, or by interchange of the two currents combined with reversal of all momenta, leaves $1822$, $906$, $137$, and $7$ classes at flavor powers $N^0$, $N^1$, $N^2$, and $N^3$. FORM and \textsc{Forcer}~\cite{Ruijl:2017dtg,Ruijl:2017cxj} reduce each class to massless four-loop propagator masters, whose expansions about three dimensions we take from~\cite{Lee:2015eva}. For the largest classes we expand the reduction coefficients in $\epsilon$, three orders beyond those needed for the finite part. We sum the master coefficients over all classes of a given flavor power before taking $\epsilon\to0$. The double and simple poles and the regulator logarithm then cancel. Inserting the evanescent counterterm \eqref{eq:current_ev_counterterm} in the two-loop graphs gives the finite shift
\begin{equation}
\delta S_4\big|_{N=1}=\frac{114785}{7077888\pi^2}-\frac{12092993}{25401600\pi^4},
\end{equation}
which contributes $-2.528$ to $a_4$. The $N^3$ term, $3/8192-37/(9216\pi^2)$, also follows from the two-loop one-photon chain and current box with photons dressed by the free polarization. The one-flavor sum is
\begin{equation}
\begin{aligned}
S_4\big|_{N=1}={}&\frac{260707}{40960}-\frac{194481971}{3870720\pi^2}
 +\frac{515\ln2}{64\pi^2}-\frac{53090449}{1451520\pi^4}
 -\frac{81\ln^42}{16\pi^4}\\
 &-\frac{243\operatorname{Li}_4(1/2)}{2\pi^4}
 -\frac{10815\zeta_3}{128\pi^4}-\frac{1109M_{21}^{(1)}}{16384\pi^4}
 =-0.05417217737\ldots,
\end{aligned}
\end{equation}
and \eqref{eq:a4_from_S4} gives \eqref{eq:a4_exact}, with $M_{21}^{(1)}$ defined below that equation.

\subsection{Stress-tensor collider cuts}\label{app:stress_cuts}
The same phase-space construction applies to a stress-tensor source. Metric variation gives $T_{\mu\nu}=T^{(0)}_{\mu\nu}+T^{(A)}_{\mu\nu}$, where
\begin{equation}
\begin{aligned}
T^{(0)}_{\mu\nu}
 &=\frac14\bar\psi(\gamma_\mu\overleftrightarrow\partial_\nu
                  +\gamma_\nu\overleftrightarrow\partial_\mu)\psi,
 &T^{(A)}_{\mu\nu}&=-\frac{i}{2}(a_\mu j_\nu+a_\nu j_\mu).
\end{aligned}
\end{equation}
Equation-of-motion and trace terms drop out of the separated transverse-traceless correlator. For $T_H=H_{\mu\nu}T_{\mu\nu}/2$, with $H$ symmetric, the vertices are
\begin{equation}\label{eq:stress_vertices}
V_H^{(0)}=\frac{i}{4}\gamma_iH_{ij}(\ell_j+\ell_j'),
 \qquad V_{H,a}^{(A)}=-\frac{i}{2}H_{ai}\gamma_i,
\end{equation}
where $\ell,\ell'$ are the adjacent fermion momenta. For the cut amplitudes, the Lorentzian bilinear vertex is
\begin{equation}
V_H(d)=\frac14\gamma^\mu H_{\mu\nu}d^\nu.
\end{equation}
Choose $H_0=\operatorname{diag}(0,1,-1)$ and $(H_1)_{12}=(H_1)_{21}=-1$, with all other entries of $H_1$ zero. At $Q=(1,0,0)$, these sources have the same free spectral density $\rho_T^{(0)}=1/128$. For a detector on a spatial coordinate axis, $T_{H_0}$ has zero Born amplitude. Its one-exchange correction is $g/4$ times the nonzero Born amplitude of $T_{H_1}$, with the polarization sign chosen as in \eqref{eq:T_collider}. Thus $p_-^T=g/2+\bigO(g^3)=\pi/k+\bigO(k^{-3})$. There is no counterpart of the current-bubble diagram, since the two-point function $\langle Tj\rangle$ vanishes. The square of the two-particle amplitude gives $a_{T,2}=\pi^2/2$.

For the four-particle states (two fermions and two antifermions), set $q=p_k+p_l$ and write $W_{kl}=\slashed w_{kl}$, with $w_{kl}=-(p_k-p_l)/[kl]$ as in \eqref{eq:r_trees}. Stripping off $g$, the two exchange attachments and the gauge-dependent source give
\begin{equation}\label{eq:stress_four_trees}
\begin{split}
 A_H(ij;kl)=\bar\lambda_i\bigg[&
 W_{kl}\frac{\slashed p_i+\slashed q}{(p_i+q)^2}
            V_H(p_i+q-p_j)\\
 &-V_H(p_i-p_j-q)
       \frac{\slashed p_j+\slashed q}{(p_j+q)^2}W_{kl}
 -2V_H(w_{kl})\bigg]\lambda_j,\\
 M_H={}&A_H(12;34)+A_H(34;12)-A_H(14;32)-A_H(32;14).
 \end{split}
\end{equation}
The last term in $A_H$ is the contact vertex from $T^{(A)}$. Under $w_{kl}\mapsto w_{kl}+c q$, the exchange terms change by $2c\bar\lambda_iV_H(q)\lambda_j$, which this contact term cancels. Writing $M_H=H_{\mu\nu}M^{\mu\nu}/2$, the antisymmetrized amplitude $M^{\mu\nu}$ obeys the stress-tensor Ward identity $Q_\mu M^{\mu\nu}=0$.

For a unit detector direction $\mathbf n$, let $H(\mathbf n)$ have spatial components $2n_in_j-\delta_{ij}$ and zero time components. The four-particle contribution to the free null channel is
\begin{equation}\label{eq:stress_cut_integral}
r_T=128\pi^2\int d\Phi_4\sum_{a=1}^4
 E_a\,|M_{H(\widehat{\mathbf p}_a)}|^2.
\end{equation}
Relative to \eqref{eq:r_integral}, the factor of $16$ comes from $\rho^{(0)}/\rho_T^{(0)}$. In the frame \eqref{eq:r_frame}, the four detector terms have equal integrals, so
\begin{equation}\label{eq:stress_cut_reduced}
r_T=4\int_0^1du\,u^3\int dR\,|M_{H_0}|^2
     =\frac{1576}{45}-\frac{7\pi^2}{2}.
\end{equation}
Here $dR$ is the normalized Haar measure used in \eqref{eq:r_reduced}. With $\eta_i=h_i^2$, $\delta_i=m_i^2+u^2n_i^2$, and the $v_i$ defined below \eqref{eq:r_K}, the amplitude reduces to
\begin{equation}\label{eq:stress_cut_weights}
 M_{H_0}=\frac{2u h_2}{h_1h_3}
 \sum_{i=1}^3\frac{\sigma_i(1-2\eta_i)v_i}{\delta_i},
 \qquad (\sigma_1,\sigma_2,\sigma_3)=(1,-1,1).
\end{equation}
The apparent photon-collinear poles cancel before this reduction. The angular average follows the current calculation, with $\mathcal W$ replaced by $4\mathcal W$. The remaining angular integrals reduce to the moments already given above and
\begin{equation}\label{eq:stress_cut_moments}
\begin{aligned}
 \int_0^1u^{11}\ell(u)\,du&=\frac{239}{4158},\\
 \int_0^1\frac{\ell(u)-2u+2u^2-\frac23u^3}{u^5}\,du&=\frac16.
\end{aligned}
\end{equation}
Both integrals converge and follow by integration by parts. They give \eqref{eq:stress_cut_reduced}. Adding $a_{T,2}$ gives $a_T=1576/45-3\pi^2$ in \eqref{eq:T_trajectory}. Corrections to the source normalization multiply the vanishing free null-channel flux and do not enter this coefficient.

\subsection{Stress--scalar interference}\label{app:TTS_interference}
At $\Delta_S=2$, choose the following tensors for unit-normalized $T$ and $S$ in the frame $(x,0,\infty)$:
\begin{equation}\label{eq:TTS_basis}
\begin{aligned}
 \mathcal T_{\rm e}
 &=|x|^{-4}\left[-\frac12(z\cdot w)^2
 +3(z\cdot n)^2(w\cdot n)^2\right],\\
 \mathcal T_{\rm o}
 &=i|x|^{-4}\epsilon(z,w,n)
 \left[z\cdot w-5(z\cdot n)(w\cdot n)\right].
\end{aligned}
\end{equation}
Here $n=x/|x|$ and $z^2=w^2=0$. The sign of $\mathcal T_{\rm o}$, i.e.\ the continuation of its factor $i$, is fixed so that $\lambda_{\rm o}>0$ gives positive free interference between $S$ and $T_{\epsilon_1}$ of \eqref{eq:T_collider}. In the physical-tensor notation of~\cite{Cordova:2017zej}, with their basis symmetrized in the indices of each stress tensor, the even tensor has coefficients $(\hat a,\hat b,\hat c)=(3,0,-1/4)$ and hence $\hat a+8(\hat b+\hat c)=1$. The odd tensor has $(\hat d,\hat e)=(5/4,-1/4)$ after continuation and hence $\hat d+\hat e=1$. Thus their collider coefficients are $C_{TTS}^{\rm e,o}=C_T\sqrt{C_S}\lambda_{\rm e,o}$, with the overall odd phase absorbed in the stated orientation convention.

At the free-fermion point, the scalar and the nonzero-flux stress-tensor polarization create proportional two-particle states at a fixed detector angle. Their normalized interference is $\sqrt2$. The collider kernels of~\cite{Cordova:2017zej}, evaluated at $\Delta_S=2$ and $C_T=3/(16\pi^2)$, are
\begin{equation}
\sqrt{C_T}\,h_{\rm e}(2)=\frac{3\pi}{8},\qquad
 \sqrt{C_T}\,h_{\rm o}(2)=2.
\end{equation}
Consequently $\lambda_{\rm o}=1/\sqrt2$ at the free point. Writing $\lambda_{\rm e}=\eta_S/k+\bigO(k^{-3})$ and $p_-^T=b_T/k+\bigO(k^{-3})$, the energy matrix in the ordered basis $(T_0,T_1,S)$ is
\begin{equation}\label{eq:TTS_matrix}
\begin{gathered}
 M_{T,S}=M^{(0)}+\frac1kM^{(1)}+\bigO(k^{-2}),\\
 M^{(0)}=\begin{pmatrix}0&0&0\\0&2&\sqrt2\\0&\sqrt2&1\end{pmatrix},\qquad
 M^{(1)}=\begin{pmatrix}0&b_T&3\pi\eta_S/8\\b_T&0&0\\3\pi\eta_S/8&0&0\end{pmatrix}.
\end{gathered}
\end{equation}
The shifts of $C_T$, $\Delta_S$, and $\lambda_{\rm o}$ begin at $k^{-2}$ and do not affect this order. The null space of $M^{(0)}$ is spanned by $(1,0,0)$ and $(0,-1/\sqrt2,1)$. Restricting $M^{(1)}$ to it gives a matrix with zero diagonal and off-diagonal entry
\begin{equation}
-\frac{b_T}{\sqrt2}+\frac{3\pi\eta_S}{8}.
\end{equation}
Positivity requires this entry to vanish. With $b_T=\pi$, one obtains $\eta_S=4\sqrt2/3$, proving \eqref{eq:TTS_couplings}.

\subsection{Stress-tensor two-point function}\label{app:TT_setup}
With external momentum $q=(0,0,Q)$, the nonlocal part of the two-point function is
\begin{equation}
\langle T_{12}(q)T_{12}(-q)\rangle
 =\frac{|Q|^3}{256}\left[1+\frac{c_T}{k^2}+\bigO(k^{-4})\right].
\end{equation}
Polynomial terms in momentum are contact terms. The correction proportional to $|Q|^3$ determines $c_T$.

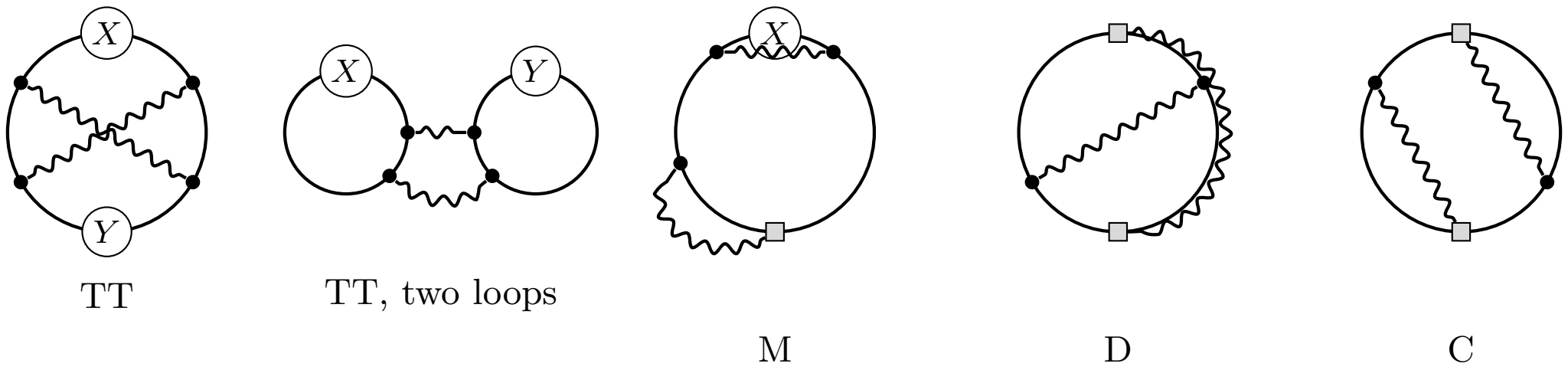
\begin{figure}[tp]
\centering
\begin{tikzpicture}[scale=0.78]
\tikzset{tsrc/.style={circle,draw,fill=white,inner sep=1.2pt,font=\scriptsize},tsrcA/.style={rectangle,draw,fill=black!15,inner sep=2.2pt}}
\begin{scope}
\draw[tlfline] (0,0) circle (1.1);
\node[tsrc] (X) at (0,1.1){$X$}; \node[tsrc] (Y) at (0,-1.1){$Y$};
\node[tlvtx] (a) at (1.1*0.866,0.55){}; \node[tlvtx] (b) at (-1.1*0.866,0.55){};
\node[tlvtx] (c) at (-1.1*0.866,-0.55){}; \node[tlvtx] (d) at (1.1*0.866,-0.55){};
\draw[tlphoton] (a)--(c); \draw[tlphoton] (b)--(d);
\node[tllab] at (0,-1.8){TT};
\end{scope}
\begin{scope}[xshift=3.6cm]
\draw[tlfline] (-0.95,0) circle (0.68); \draw[tlfline] (1.15,0) circle (0.68);
\node[tsrc] (X) at (-0.95,0.68){$X$}; \node[tsrc] (Y) at (1.15,0.68){$Y$};
\node[tlvtx] (a) at (-0.95+0.68*0.707,-0.68*0.707){}; \node[tlvtx] (b) at (1.15-0.68*0.707,-0.68*0.707){};
\node[tlvtx] (c) at (-0.27,0){}; \node[tlvtx] (d) at (0.47,0){};
\draw[tlphoton] (a) to[out=-40,in=-140] (b); \draw[tlphoton] (c)--(d);
\node[tllab] at (0.1,-1.8){TT, two loops};
\end{scope}
\begin{scope}[xshift=7.4cm]
\draw[tlfline] (0,0) circle (1.1);
\node[tsrc] (X) at (0,1.1){$X$};
\node[tsrcA] (Y) at (0,-1.1){};
\node[tlvtx] (a) at (-1.046,-0.340){};
\node[tlvtx] (b) at (0.647,0.890){};
\node[tlvtx] (c) at (-0.647,0.890){};
\draw[tlphoton] (Y) to[out=210,in=230,looseness=1.4] (a);
\draw[tlphoton] (b)--(c);
\node[tllab] at (0,-2.4){M};
\end{scope}
\begin{scope}[xshift=11.2cm]
\draw[tlfline] (0,0) circle (1.1);
\node[tsrcA] (X) at (0,1.1){};
\node[tsrcA] (Y) at (0,-1.1){};
\node[tlvtx] (a) at (1.1*0.866,0.55){};
\node[tlvtx] (b) at (-1.1*0.866,-0.55){};
\draw[tlphoton] (X) to[out=0,in=0,looseness=1.6] (Y);
\draw[tlphoton] (a)--(b);
\node[tllab] at (0,-2.4){D};
\end{scope}
\begin{scope}[xshift=15.0cm]
\draw[tlfline] (0,0) circle (1.1);
\node[tsrcA] (X) at (0,1.1){};
\node[tsrcA] (Y) at (0,-1.1){};
\node[tlvtx] (a) at (1.1*0.866,-0.55){};
\node[tlvtx] (b) at (-1.1*0.866,0.55){};
\draw[tlphoton] (X)--(a);
\draw[tlphoton] (Y)--(b);
\node[tllab] at (0,-2.4){C};
\end{scope}
\end{tikzpicture}
\caption{Representative graphs in the order-$g^2$ stress-tensor two-point function. Circles are fermion loops, dots are current insertions, and wavy lines are Chern--Simons propagators. Open circles denote $T^{(0)}$ and squares denote $T^{(A)}$. The four source and photon-pairing classes contain 28 representatives in total.}
\label{fig:TT_classes}
\end{figure}

Let $S_1=-i\int a\cdot j$. The order-$g^2$ correction contains
\begin{equation}\label{eq:TT_expansion}
\begin{aligned}
\delta\langle TT\rangle={}&
 \frac{1}{4!}\langle T^{(0)}T^{(0)}S_1^4\rangle_{0,c}
 -\frac{1}{3!}\langle(T^{(0)}T^{(A)}+T^{(A)}T^{(0)})S_1^3\rangle_{0,c}
 \\
 &+\frac{1}{2!}\langle T^{(A)}T^{(A)}S_1^2\rangle_{0,c}.
\end{aligned}
\end{equation}
The Wick contractions fall into four classes, illustrated in Figure~\ref{fig:TT_classes}. We identify contractions related by relabeling the ordinary current insertions or reversing a fermion cycle, while keeping the external source labels fixed. With two ordinary sources (TT), there are 12 representatives, nine with one fermion loop and three with two. The mixed-source class (M) has eight representatives for either external assignment, whose equal contributions are combined in the weights below. With two gauge-dependent sources, the direct (D) and crossed (C) photon pairings have three and five, respectively. Each fermion cycle contains an even number of current insertions, including the current in a $T^{(A)}$ source. One-vertex tadpoles and disconnected vacuum factors are omitted.

Let $m_i$ be the number of labeled Wick contractions in a representative's orbit, including the photon pairings. Retaining the vertex factors in \eqref{eq:stress_vertices} and the factor $-i\gamma_\mu$ at each ordinary $S_1$ insertion, the remaining combinatorial weight is
\begin{equation}\label{eq:TT_weights}
w_i=(-1)^{L_f+n_A}m_i f_i,
 \qquad (f_{\rm TT},f_{\rm M},f_{\rm D},f_{\rm C})
 =\left(\frac1{4!},\frac2{3!},\frac1{2!},\frac1{2!}\right).
\end{equation}
Here $L_f$ counts closed fermion cycles and $n_A$ counts gauge-dependent sources. The multiplicities are 24 or 48 for TT, 12 for M, and 2 or 4 for D and C. The factor of two in $f_{\rm M}$ includes the second external assignment. Both one- and two-fermion-loop contractions contribute at one flavor.

We use the physical-epsilon prescription and kinetic subtraction of Appendix~\ref{app:cubic_current}. The epsilon tensors and external stress polarizations are physical, while slash momenta and the Clifford algebra are continued to $d=3-2\epsilon$. These vertices define the stress-tensor built with covariant derivatives, whose finite Ward normalization is fixed below. Integration-by-parts reduction with FORM~\cite{Ruijl:2017dtg} and \textsc{Forcer}~\cite{Ruijl:2017cxj} expresses the sum in six master integrals. Set $q^2=1$ and use the measure $\int_k=\int d^dk/\pi^{d/2}$. The bubble integrals are
\begin{equation}
\begin{aligned}
B_d(a,b)&=\frac{\Gamma(a+b-d/2)\Gamma(d/2-a)\Gamma(d/2-b)}
 {\Gamma(a)\Gamma(b)\Gamma(d-a-b)},\\
 G_n&=(n+1)B_d(1+n\zeta,1),\qquad \zeta=\frac12+\epsilon,\\
 A&=G_0^3,\qquad B=G_0^2G_1,\qquad C=G_0^2G_2,\qquad D=G_0G_1G_2.
\end{aligned}
\end{equation}
The remaining two masters are
\begin{equation}\label{eq:TT_primitive_masters}
\begin{aligned}
P(d)&=\int_k\int_l\int_r
 \frac{1}{k^2(q-k)^2l^2(q-l)^2r^2(k-l-r)^2},\\
 N(d)&=\int_k\int_l\int_r
 \frac{1}{k^2(q-k)^2l^2(k-l)^2r^2(l-r)^2(q-k+l-r)^2(q-r)^2}.
\end{aligned}
\end{equation}
Integrating the central bubble of $P$ and then the remaining Feynman parameters gives $P(3)=\pi^{9/2}$. The nonplanar integral was evaluated in~\cite{Young:2014lka,Bianchi:2017ujp}. In our measure,
\begin{equation}
N(3)=\frac83\pi^{5/2}(2\pi^2-39),
 \qquad \frac{N(3)}{P(3)}=\frac{16}{3}-\frac{104}{\pi^2}.
\end{equation}
For example, the value $1/96-13/(64\pi^2)$ in~\cite{Young:2014lka} uses $d^dk/(2\pi)^d$ per loop and is multiplied by $(8\pi^{3/2})^3$ in our convention. The nonplanar integral diverges in three dimensions, and $N(3)$ denotes its dimensionally continued value.

The sum of the weighted graphs is
\begin{equation}\label{eq:Itot}
I_{\rm tot}=a_AA+a_BB+a_CC+a_DD+a_PP+a_NN,
\end{equation}
with coefficients, to the orders needed for the finite limit,
\begin{equation}\label{eq:TT_master_coefficients}
\begin{aligned}
 a_A&=-\frac18,&
 a_B&=\frac{1}{32\epsilon}+\frac{77}{1152}-\frac{240461\epsilon}{241920},\\
 a_C&=-\frac{1}{48\epsilon},&
 a_D&=-\frac{1}{384\epsilon^2}-\frac{149}{13824\epsilon}-\frac{49609}{414720},\\
 a_P&=-\frac5{32},& a_N&=\frac1{64}.
\end{aligned}
\end{equation}
Writing $L=2\log2-3\gamma_E$, the pole terms are
\begin{equation*}
\begin{aligned}
\frac{a_BB}{\pi^{5/2}}
 &=-\frac1{16\epsilon^2}-\frac1\epsilon\left(\frac{L}{16}+\frac5{576}\right)+\bigO(1),\\
\frac{a_DD}{\pi^{5/2}}
 &=\frac1{16\epsilon^2}+\frac1\epsilon\left(\frac{L}{16}+\frac5{576}\right)+\bigO(1).
\end{aligned}
\end{equation*}
Both poles cancel. Keeping $B$ through order $\epsilon$ and $D$ through order $\epsilon^2$ gives
\begin{equation}\label{eq:cT_sum}
\begin{aligned}
\lim_{\epsilon\to0}\frac{a_BB+a_DD}{\pi^{5/2}}
 &=\frac{23141}{5040}+\frac{\pi^2}{6},\\
\lim_{\epsilon\to0}\frac{I_{\rm tot}}{\pi^{5/2}}
 &=\frac{14951}{5040}-\frac{9\pi^2}{32}.
\end{aligned}
\end{equation}
The loop measure supplies $(8\pi^{3/2})^{-3}$. At $N=N_{\rm f}^{\psi}$ flavors, dividing by the overall free flavor factor, the separate fermion-cycle contributions to the order-$g^2$ coefficient are
\begin{equation}\label{eq:TT_bare_sectors}
\begin{aligned}
 F_0&=-\frac1{2048}+\frac{12779}{2580480\pi^2},\\
 F_1&=-\frac1{16384}+\frac{181}{215040\pi^2}.
\end{aligned}
\end{equation}
Thus the bare correction relative to the free coefficient is $256g^2(F_0+NF_1)$. The evanescent kinetic counterterm \eqref{eq:current_ev_counterterm} adds $2g^2(z_0+Nz_1)$ to this ratio. This follows by rescaling the evanescent loop-momentum components in the free stress correlator, as in the current two-point function.

We fix the finite stress normalization using a scalar Ward identity~\cite{Giombi:2016fct}. Take $S^a=\bar\psi T_m t^a\psi$, with the mass insertion prescribed in Appendix~\ref{app:fermion_fourloop} and $\operatorname{tr}(t^at^b)=\delta^{ab}$. The traceless flavor source places both scalar insertions on the same fermion cycle. Set $K^2=1$ and choose a physical traceless shear with $K\cdot H\cdot K=1$. Suppressing $\delta^{ab}$, define
\begin{equation}
\begin{aligned}
 F_N&=\langle S^a(K)S^b(-K)\rangle
       =F^{(0)}+g^2F_N^{(2)}+\bigO(g^4),\\
 D_N&=-2\langle T_H(0)S^a(K)S^b(-K)\rangle
       =D^{(0)}+g^2D_N^{(2)}+\bigO(g^4).
\end{aligned}
\end{equation}
The stress insertion varies every fermion propagator and covariant current vertex. At zero coupling, $D^{(0)}=(d-2)F^{(0)}$ and $F^{(0)}\to-1/8$. The three-loop scalar correlator has momentum degree $3d-8$. Comparing its shear derivative with the stress insertion gives the finite difference
\begin{equation}\label{eq:stress_Ward_difference}
 \lim_{\epsilon\to0}\left[(3d-8)F_N^{(2)}-D_N^{(2)}\right]
 =\frac{73}{26880\pi^2}+\frac{N}{2240\pi^2}.
\end{equation}
The factor $3d-8$ must be retained until after the scalar renormalization pole is subtracted. Scalar and kinetic counterterms obey the free Ward identity and do not change the finite stress matching. The physical stress-tensor is therefore $T^{\rm W}=Z_TT$, with
\begin{equation}\label{eq:stress_finite_matching}
\begin{aligned}
 Z_T&=1+g^2(\zeta_0+N\zeta_1)+\bigO(g^4),\\
 \zeta_0&=-\frac{73}{3360\pi^2},\qquad
 \zeta_1=-\frac{1}{280\pi^2}.
\end{aligned}
\end{equation}
In a background current source $B_\mu$, we use $T^{\rm W}[B]=Z_TT[B]$. The terms linear in $B_\mu$ carry the same factor and generate the contact contributions to stress--current Ward identities~\cite{Bzowski:2013sza}. The current OPE and current two-point function give the same finite normalization. The common stress factor cancels from the collider ratios in Appendix~\ref{app:cubic_current}.

Combining the bare correlator, kinetic subtraction, and Ward normalization gives, at one flavor,
\begin{equation}\label{eq:cT_matched}
\begin{aligned}
 c_T&=4\pi^2\left[256(F_0+F_1)
       +2(z_0+z_1)+2(\zeta_0+\zeta_1)\right]\\
 &=\frac{949}{180}-\frac{9\pi^2}{16}.
\end{aligned}
\end{equation}
The one- and two-fermion-loop contributions are $41/9-\pi^2/2$ and $43/60-\pi^2/16$, respectively.

\allowdisplaybreaks[0]
\bibliographystyle{JHEP}

\bibliography{main}

\end{document}